\pdfoutput=1   %
\documentclass[11pt]{article}

\usepackage[margin=1in,marginparwidth=0.8in,marginparsep=0.08in]{geometry}
\usepackage[T1]{fontenc}
\usepackage{lmodern}
\usepackage{amsmath,amssymb}
\usepackage{listings}
\usepackage{xcolor}
\usepackage{colortbl}  %
\usepackage{needspace}
\newcommand{\marginnote}[1]{\marginpar{\raggedright\sffamily\scriptsize\color{gray}#1}}
\usepackage{float}
\newcommand{\playgroundlink}[1]{\par\needspace{4\baselineskip}\noindent\hfill{\hypersetup{pdfborder={0 0 0}}\sffamily\scriptsize\href{#1}{\textcolor{blue}{open in the playground}}}\par\nopagebreak\vspace{-0.4\baselineskip}}
\usepackage{enumitem}
\usepackage{booktabs}
\usepackage{longtable}
\usepackage{array}
\usepackage{tikz}
\usetikzlibrary{arrows.meta,positioning}
\usepackage{hyperref}   %

\DeclareUnicodeCharacter{2200}{\ensuremath{\forall}}
\DeclareUnicodeCharacter{2203}{\ensuremath{\exists}}
\DeclareUnicodeCharacter{21D2}{\ensuremath{\Rightarrow}}
\DeclareUnicodeCharacter{2208}{\ensuremath{\in}}
\DeclareUnicodeCharacter{2223}{\ensuremath{\mid}}
\DeclareUnicodeCharacter{22A5}{\ensuremath{\bot}}
\DeclareUnicodeCharacter{2209}{\ensuremath{\notin}}
\DeclareUnicodeCharacter{2260}{\ensuremath{\neq}}
\DeclareUnicodeCharacter{00B7}{\ensuremath{\cdot}}
\DeclareUnicodeCharacter{2282}{\ensuremath{\subset}}
\DeclareUnicodeCharacter{2227}{\ensuremath{\wedge}}
\DeclareUnicodeCharacter{2228}{\ensuremath{\vee}}
\DeclareUnicodeCharacter{00AC}{\ensuremath{\neg}}
\DeclareUnicodeCharacter{21D4}{\ensuremath{\Leftrightarrow}}
\DeclareUnicodeCharacter{2192}{\ensuremath{\to}}
\DeclareUnicodeCharacter{2218}{\ensuremath{\circ}}
\DeclareUnicodeCharacter{22C6}{\ensuremath{\star}}
\renewcommand{\emptyset}{\varnothing}   %
\DeclareUnicodeCharacter{2216}{\ensuremath{\setminus}}
\DeclareUnicodeCharacter{221E}{\ensuremath{\infty}}
\DeclareUnicodeCharacter{2205}{\ensuremath{\emptyset}}
\DeclareUnicodeCharacter{222A}{\ensuremath{\cup}}
\DeclareUnicodeCharacter{25A1}{\ensuremath{\square}}
\DeclareUnicodeCharacter{22A2}{\ensuremath{\vdash}}
\DeclareUnicodeCharacter{2261}{\ensuremath{\equiv}}
\DeclareUnicodeCharacter{03B9}{\ensuremath{\iota}}

\definecolor{kurtbackground}{RGB}{246,248,250}
\definecolor{kurtcomment}{RGB}{47,112,67}
\definecolor{kurtkeyword}{RGB}{36,88,150}
\definecolor{lsphint}{RGB}{150,150,150}
\newcommand{\lsp}[1]{\mbox{\color{lsphint}\itshape ; #1}}
\newcommand{\hoverbox}[1]{%
  \begin{center}
  \fcolorbox{black!35}{yellow!8}{\begin{minipage}{0.92\linewidth}\small #1\end{minipage}}
  \end{center}%
}
\DeclareRobustCommand{\texttt}[1]{{\setlength{\fboxsep}{1pt}\colorbox{kurtbackground}{\vphantom{Ay}\ttfamily #1}}}

\newcommand{\rowrule}{\specialrule{0.2pt}{1.5pt}{1.5pt}}
\newcommand{\kurtcommit}{5e803f9}
\DeclareRobustCommand{\kurtlink}[2]{{\hypersetup{pdfborder={0 0 0}}\href{#1}{\textcolor{blue!55!black}{\texttt{#2}}}}}
\newcommand{\theoryfile}[1]{\kurtlink{https://www.kurt-lang.org/\#file=theories/#1}{\detokenize{#1}}}
\newcommand{\theoryline}[3]{{\hypersetup{pdfborder={0 0 0}}\href{https://www.kurt-lang.org/\#file=theories/#1\&line=#2}{\textcolor{blue!55!black}{#3}}}}
\newcommand{\playfile}[1]{\kurtlink{https://www.kurt-lang.org/\#file=#1}{\detokenize{#1}}}
\newcommand{\repofile}[1]{\kurtlink{https://github.com/harmeling/kurt-lang/blob/\kurtcommit/#1}{\detokenize{#1}}}
\newcommand{\repofileas}[2]{\kurtlink{https://github.com/harmeling/kurt-lang/blob/\kurtcommit/#1}{#2}}
\newcommand{\repodir}[1]{\kurtlink{https://github.com/harmeling/kurt-lang/tree/\kurtcommit/#1}{\detokenize{#1}}}

\lstdefinelanguage{kurt}{
  morekeywords={load,prop,use,show,proof,qed,assume,case,let,pick,def,todo,implies,not,and,or,forall,exists,iff,in,const,var,sort,default,calc,cert,expect,breakpoint,sandbox,with,notation,infix,prefix,alias,builtin,flat,sym,chain,brackets,arity,binder,postfix,real,set,info},
  morecomment=[l]{;},
  sensitive=true
}
\newcommand{\kc}[2]{{\setbox0\hbox{\ttfamily x}\makebox[#1\wd0][c]{#2}}}
\title{Kurt Proof Language: Made for Human Understanding\\ and Automated Checking, with Ten Open Problems}
\author{Stefan Harmeling \\ \small TU Dortmund University / Lamarr Institute for Machine Learning and AI \\ \small \texttt{stefan.harmeling@cs.tu-dortmund.de}}
\date{}

\begin{document}
\relpenalty=10000 \binoppenalty=10000   %
\maketitle

\noindent\textbf{TL;DR:} Kurt is a proof language that checks one step at a time and tells
you why a step fails or succeeds. It is built for learning and understanding and is a single Python
file, \repofileas{src/kurt/kurt.py}{kurt.py}, without dependencies. Just install it with \texttt{pip install kurt-lang}, try it in your browser at
\url{https://www.kurt-lang.org}, or go to
\url{https://github.com/harmeling/kurt-lang} for the code. Section~\ref{sec:open} poses ten open problems for you.

\begin{abstract}
People who write proofs, or learn to write them, rarely get feedback on each step. Proof
assistants give it, but the proofs they check are often hard to read. Kurt is a proof language in
which a proof is readable, structured and checked at the same time. Each line states one claim.
Blocks for assumptions, cases, arbitrary objects and witnesses are indented, so the structure of
the argument is visible on the page. Kurt checks every line and reports why it holds. The author of the proof does not have to write these reasons, but may add them as comments. When a line does not
follow, Kurt says which premise is missing. The rules of logic and
mathematics are plain-text theory files written in Kurt. Even the grammar is declared there. The
logic is classical, order-sorted first-order natural deduction with schematic rules and a few
extensions. A search finds each step and records a certificate, which a separate kernel checks
again. The implementation is tested with adversarial regression files, a differential run of
search against kernel, a semantic oracle in random order-sorted models and an export of whole
proofs to Lean~4. In Lean with Mathlib, 380 of the 381 axioms of Kurt's standard theories are
proved (the missing one is about Riemann integrals). We argue that as machines get better at finding proofs, it matters more that people can
read and understand them, one step at a time. Kurt is made for this reader, whether the proof
comes from a person or a machine. The author
has developed Kurt since 2016, up to a working checker with the proof blocks, the search and some of the
theory files. Since September 2026, AI coding agents have extended it together with the author,
adding the kernel, the sorts and the editor support, among other things. We close with ten open
problems for readers, from Zorn's lemma to algebraic geometry.
\end{abstract}

\section{Introduction}
\label{sec:intro}

People who write programs get a particular kind of feedback that people who write proofs usually
do not: they can run their code and find out automatically whether it does what they intended. A
failing test points at the assertion that broke. A proof on paper lacks this loop. It is
checked by a reader, often days later. A test answers within seconds.

Proof assistants give this immediate feedback, but the proofs they check are often hard to read. A proof
can be written in different ways. In Lean~\cite{lean4}, a proof of contraposition,
$(A\to B)\to(\lnot B\to\lnot A)$, fits in one line, as a prover or a language model might write it:
\begin{lstlisting}[numbers=none,language={}]
theorem contraposition (A B : Prop) : (A (*$\to$*) B) (*$\to$*) ((*$\lnot$*)B (*$\to$*) (*$\lnot$*)A) :=
  fun h hnb ha => hnb (h ha)
\end{lstlisting}
To read it, one has to know that a proof of an implication is a function and what the term
\texttt{hnb (h ha)} means. A person would rather write it in Lean's structured style, which states
the intermediate claims with \texttt{show} and \texttt{have}:
\begin{lstlisting}[numbers=none,language={}]
theorem contraposition (A B : Prop) : (A (*$\to$*) B) (*$\to$*) ((*$\lnot$*)B (*$\to$*) (*$\lnot$*)A) := by
  intro (h : A (*$\to$*) B)
  intro (hnb : (*$\lnot$*)B)
  show (*$\lnot$*)A
  intro (ha : A)
  have hb : B := h ha
  show False
  exact hnb hb
\end{lstlisting}
This proof states every claim, but it still consists of tactics and names for the hypotheses. The statement
\texttt{¬A} also has to be read as the implication \texttt{A → False}. Kurt is a proof language that makes the proof readable. It is meant for everyone who wants to read
and understand a proof, whether a person or a machine wrote it. Here is the same theorem in Kurt:

\playgroundlink{https://www.kurt-lang.org/\#proof=bG9hZCBwcm9wb3NpdGlvbmFsCgpzaG93IChBIOKHkiBCKSDih5IgKMKsQiDih5IgwqxBKQpwcm9vZgogICAgYXNzdW1lIEEg4oeSIEIKICAgICAgICBhc3N1bWUgwqxCCiAgICAgICAgICAgIGFzc3VtZSBBCiAgICAgICAgICAgICAgICBCCiAgICAgICAgICAgICAgICDiiqUKcWVkCg}
\begin{lstlisting}
load propositional           (*\lsp{loaded}*)

show (A (*\kc{2}{$\Rightarrow$}*) B) (*\kc{2}{$\Rightarrow$}*) ((*\kc{1}{\textlnot}*)B (*\kc{2}{$\Rightarrow$}*) (*\kc{1}{\textlnot}*)A)  (*\lsp{claim}*)
proof
    assume A (*\kc{2}{$\Rightarrow$}*) B            (*\lsp{open block with assumption}*)
        assume (*\kc{1}{\textlnot}*)B            (*\lsp{open block with assumption}*)
            assume A         (*\lsp{open block with assumption}*)
                B            (*\lsp{by 5(7)}*)
                (*\kc{2}{$\bot$}*)           (*\lsp{by bottom-intro(6, 8)}*)
qed                          (*\lsp{by 5-9}*)
\end{lstlisting}

The \texttt{show} on line~3 states the theorem. The lines between \texttt{proof} and
\texttt{qed} prove it. Each line states a claim. An \texttt{assume} opens a block. The indentation
shows which assumptions are in force. The gray annotations, which Kurt
generated, are not part of the file. They give for each line the rule and the lines that justify it. Line~8 applies the
implication of line~5 to line~7 (\texttt{by 5(7)}), line~9 derives the contradiction \texttt{⊥}
(false) from lines 6 and~8. A closed block yields what it proved: the three blocks give
\texttt{¬A}, then \texttt{¬B ⇒ ¬A} and finally the claim, which the \texttt{qed} accepts
(\texttt{by 5-9}). There is no tactic language to learn. The author of the Kurt file names no
rule: Kurt finds the rules in the theories the proof loads and reports them.

When a line does not follow, Kurt says so at that line. A beginner's mistake might be to conclude
\texttt{¬B} from \texttt{A ⇒ B} and \texttt{¬A}:

\playgroundlink{https://www.kurt-lang.org/\#proof=bG9hZCBwcm9wb3NpdGlvbmFsCgpzaG93IChBIOKHkiBCKSDih5IgKMKsQSDih5IgwqxCKQpwcm9vZgogICAgYXNzdW1lIEEg4oeSIEIKICAgICAgICBhc3N1bWUgwqxBCiAgICAgICAgICAgIMKsQgpxZWQK}
\begin{lstlisting}
load propositional

show (A (*\kc{2}{$\Rightarrow$}*) B) (*\kc{2}{$\Rightarrow$}*) ((*\kc{1}{\textlnot}*)A (*\kc{2}{$\Rightarrow$}*) (*\kc{1}{\textlnot}*)B)
proof
    assume A (*\kc{2}{$\Rightarrow$}*) B
        assume (*\kc{1}{\textlnot}*)A
            (*\kc{1}{\textlnot}*)B
qed
\end{lstlisting}

\noindent Kurt stops at line~7:

\begin{lstlisting}[basicstyle=\ttfamily\scriptsize, commentstyle=\color{lsphint}, numbers=none]
(*File\ \textasciigrave{}00-denying-the-antecedent.kurt\textasciigrave{},\ line\ 7:*)
(*\ \ \ \ \ \ \ \ \ \ \ \ $\lnot$B*)
(*\ \ \ \ \ \ \ \ \ \ \ \ \textasciicircum{}*)
(*ProofError:\ can\ not\ derive\ \textasciigrave{}$\lnot$\ B\textasciigrave{}*)
(*no\ one-step\ derivation\ was\ found;\ relevant\ rules\ with\ missing\ premises:*)
(*-\ \textasciigrave{}bottom-elim\textasciigrave{}\ (propositional.kurt:142):\ missing\ \textasciigrave{}false\textasciigrave{}*)
(*-\ \textasciigrave{}not-intro\textasciigrave{}\ (propositional.kurt:144):\ missing\ \textasciigrave{}B\ implies\ false\textasciigrave{}*)
(*-\ \textasciigrave{}iff-true-elim\textasciigrave{}\ (propositional.kurt:125):\ missing\ \textasciigrave{}($\lnot$\ B)\ iff\ true\textasciigrave{}*)
(*a\ counterexample:\ with\ \textasciigrave{}A\textasciigrave{}\ false\ and\ \textasciigrave{}B\textasciigrave{}\ true,\ every\ fact\ holds\ but\ the\ claim\ doesn't\ --\ it\ does\ not*)
(*\ \ \ \ follow\ from\ these\ facts*)
\end{lstlisting}

Here Kurt says more than that it found no step: for a propositional claim it may find a
counterexample, which shows that the line does not follow at all. A line for which Kurt finds no
step need not be false. Often a step in between is missing (Section~\ref{sec:accepted}).

A proof in Kurt need not go down to the axioms. Here is Euclid's proof that there are infinitely
many primes, at the length of the proof on paper. It is in \repodir{proofs/classics/}, in the file
\repofileas{proofs/classics/infinitely-many-primes-short.kurt}{infinitely-many-primes-short.kurt}:

\playgroundlink{https://www.kurt-lang.org/\#file=proofs/classics/infinitely-many-primes-short.kurt}
\begin{lstlisting}[basicstyle=\ttfamily\scriptsize]
load natural, divisibility                        (*\lsp{loaded}*)

var n, N, p, a, b
use n (*\kc{2}{$\in$}*) Nat  (*\kc{2}{$\Rightarrow$}*)  n! + 1 (*\kc{2}{$\in$}*) Nat (*\kc{2}{$\land$}*) 2 <= n! + 1  "factorial-plus-one"  (*\lsp{without proof}*)
use N (*\kc{2}{$\in$}*) Nat (*\kc{2}{$\land$}*) 2 <= N  (*\kc{2}{$\Rightarrow$}*)  (*\kc{1}{$\exists$}*) p (p (*\kc{2}{$\in$}*) Nat (*\kc{2}{$\land$}*) prime p (*\kc{2}{$\land$}*) p divides N)  "prime-divisor"  (*\lsp{without proof}*)
use n (*\kc{2}{$\in$}*) Nat (*\kc{2}{$\land$}*) p (*\kc{2}{$\in$}*) Nat (*\kc{2}{$\land$}*) prime p (*\kc{2}{$\land$}*) p <= n  (*\kc{2}{$\Rightarrow$}*)  p divides n!  "factorial-divisors"  (*\lsp{without proof}*)
use n (*\kc{2}{$\in$}*) Nat (*\kc{2}{$\land$}*) prime p (*\kc{2}{$\land$}*) p divides n!  (*\kc{2}{$\Rightarrow$}*)  (*\kc{1}{\textlnot}*)(p divides n! + 1)  "no-common-divisor"  (*\lsp{without proof}*)
use (*\kc{1}{\textlnot}*)(a <= b)  (*\kc{2}{$\Rightarrow$}*)  b < a  "not-le"                (*\lsp{without proof}*)

show (*\kc{1}{$\forall$}*) n (*\kc{2}{$\in$}*) Nat (*\kc{1}{$\exists$}*) p (p (*\kc{2}{$\in$}*) Nat (*\kc{2}{$\land$}*) prime p (*\kc{2}{$\land$}*) n < p)  (*\lsp{claim}*)
proof
    let n (*\kc{2}{$\in$}*) Nat  (*\lsp{open local scope with (possibly constrained) new constants}*)
        n! + 1 (*\kc{2}{$\in$}*) Nat (*\kc{2}{$\land$}*) 2 <= n! + 1              (*\lsp{by factorial-plus-one(let)}*)
        (*\kc{1}{$\exists$}*) p (p (*\kc{2}{$\in$}*) Nat (*\kc{2}{$\land$}*) prime p (*\kc{2}{$\land$}*) p divides n! + 1)  (*\lsp{by prime-divisor(13)}*)
        pick p with p (*\kc{2}{$\in$}*) Nat (*\kc{2}{$\land$}*) prime p (*\kc{2}{$\land$}*) p divides n! + 1  (*\lsp{open local scope with new constant `p`, by 14}*)
            assume p <= n                         (*\lsp{open block with assumption}*)
                p divides n!                      (*\lsp{by factorial-divisors(16, let, 15b, 15c)}*)
                (*\kc{1}{\textlnot}*)(p divides n! + 1)               (*\lsp{by no-common-divisor(17, let, 15c)}*)
                false                             (*\lsp{by bottom-intro(18, 15a)}*)
            n < p                                 (*\lsp{by not-le(16-19)}*)
            (*\kc{1}{$\exists$}*) q (q (*\kc{2}{$\in$}*) Nat (*\kc{2}{$\land$}*) prime q (*\kc{2}{$\land$}*) n < q)    (*\lsp{by exists-intro(20, 15b, 15c)}*)
qed                                               (*\lsp{by 12-21}*)
\end{lstlisting}

\noindent Line~3 declares \texttt{n}, \texttt{N}, \texttt{p}, \texttt{a} and \texttt{b} as
variables, so the facts after it hold for all their values. The facts that a
textbook would cite are stated with \texttt{use} on lines 4--8: $n!+1$ is a natural number of at
least~$2$, such a number has a prime divisor, a prime $p \le n$ divides $n!$ but not $n!+1$, and
the order of the numbers is total. Kurt checks the argument that combines them, as the gray reasons
show: a prime divisor $p$ of $n!+1$ cannot be at most $n$ (lines 16--19), so it is larger than
$n$. Kurt runs in an editor, in the browser or on the command line. There, \texttt{kurt -{}-foundation}
lists what the proof rests on: the five facts of lines 4--8 and the rules of logic it used. Each of
the five might be replaced by a proof without changing the argument (Appendix~\ref{app:full}).

Four ideas shape the language:
\begin{enumerate}[leftmargin=2em]
\item \emph{One step per line, each one explained by Kurt.} A Kurt proof is a plain text file, e.g.,
\texttt{proof.kurt}. Each line of it states a claim.
Kurt accepts a line if it follows from the facts before it in \emph{one} step by one rule.
It then prints the reason for the step next to the line: the rule and the lines it used. (Closing a block is a
step too, which may complete the claim that opened it.) Kurt's output explains
the proof: whoever reads it can see, for every line, why it holds. One step need not be a small
step. A lemma, proved earlier or stated with \texttt{use}, makes a long argument a single step. So
the writer chooses how much detail a proof shows, as in Euclid's proof above
(Section~\ref{sec:detail}).
\item \emph{The layout shows what may be used.} A Kurt proof follows Fitch's natural
deduction~\cite{fitch1952,lpl2011}: an assumption, an arbitrary object or a witness opens an indented block. The block
ends where the indentation does. The layout thus shows, at every line, which facts are in scope. A
fact \texttt{B} derived inside an \texttt{assume A} block depends on \texttt{A} and cannot be used after the
block. What leaves the block is only what the block proves, such as \texttt{A implies B}. Kurt enforces the same scopes that the layout
shows.
\item \emph{The theories and the grammar are Kurt files.} The checker itself knows only a core,
kept as small as possible: \texttt{true}, modus ponens, the introduction of \texttt{and}, what
closing a block gives (Table~\ref{tab:blocks}), the calculator and the rules that some declarations generate, such as
transitivity. The rules of logic, equality, sets and numbers are \texttt{.kurt} files that a proof
loads, written in the same language and readable by everyone. Also the grammar is declared in
those files, so a theory defines its own notation: which symbol is infix with which binding power,
which operator is associative or commutative, which relations combine by transitivity, which
brackets and binders there are. The set-builder notation $\{z \in A \mid P(z)\}$ of
\theoryfile{set.kurt} and the $\lambda$-terms of \theoryfile{lambda.kurt} are declared this way. These standard theories are only a default.
A user can change them or replace them completely, for another theory of sets or another logic
(Section~\ref{sec:core}).
\item \emph{A search finds a step, a kernel checks it.} The part of Kurt that \emph{finds} a
step is a search, which is heuristic and complex. When the search finds a step, it writes down the
details: a certificate naming the rule, the facts used and how the rule's variables are filled in.
A separate kernel, which does no search, checks the step again from that certificate and the facts
in scope (Section~\ref{sec:trust}). So a bug in the search cannot make Kurt accept a wrong step:
the kernel would reject it. Around both there are tests that try to break them, a semantic oracle,
a differential run of the two against each other and a translation into Lean
(Section~\ref{sec:verification}). The certificates are stored next to the proof and checked
again by the kernel on the next run (Section~\ref{sec:trust}). Kurt can also translate a proof into other formats (\LaTeX, Markdown, Lean), but it
never reads them back.
\end{enumerate}

Section~\ref{sec:example} shows Kurt by example: logic, substitution, sets, numbers,
algebraic structures, linear algebra from a lecture and what Kurt reports when a step fails.
Sections~\ref{sec:logic}--\ref{sec:tooling} describe Kurt in detail: the logic
(Section~\ref{sec:logic}), the language (Section~\ref{sec:language}), the sorts
(Section~\ref{sec:sorts}), why Kurt is not higher-order (Section~\ref{sec:hol}), the search and the
kernel (Section~\ref{sec:trust}), the verification around them (Section~\ref{sec:verification}),
the theory files with their axioms and the export to Lean (Section~\ref{sec:theories}) and the
tooling (Section~\ref{sec:tooling}). Section~\ref{sec:vision} argues for proofs that people can
read. Section~\ref{sec:related} compares Kurt with related systems.
Section~\ref{sec:availability} says where to find it. Section~\ref{sec:open} poses ten open problems for readers. Appendix~\ref{sec:built} describes how Kurt
was built, by the author since 2016 and with AI coding agents since September 2026. Appendix~\ref{app:full} gives
the lemmas of some proofs of the main text in full, down to the rules of the standard theories.

Every Kurt listing in this paper is generated from a file that Kurt checks. The link ``open in the playground'' above a listing opens its file in the
playground at \url{https://www.kurt-lang.org}, where the reader can check it, change it and see
Kurt's answer in the browser, without installing anything locally. Paths such as \repodir{proofs/logic-encodings/} or \repofile{doc/kurt-ref.md}
name directories and files of the public repository, \url{https://github.com/harmeling/kurt-lang},
as of commit \texttt{\kurtcommit} (Section~\ref{sec:availability} describes its directories).

\section{Kurt by Example}
\label{sec:example}

This section introduces Kurt through checked examples. It starts with a first proof, the
blocks of natural deduction, the constants, variables and labels of a proof and substitution. It
continues with sets, numbers, induction, algebraic structures, linear algebra from a lecture and
classic theorems. It ends with what Kurt reports when a step fails.

\subsection{A First Proof}
\label{sec:first-proof}

\marginnote{\texttt{use}}A minimal Kurt file states facts with \texttt{use} and a conclusion as the last line. The
\texttt{show}, \texttt{proof} and \texttt{qed} of the theorem in the introduction are optional
(Section~\ref{sec:blocks}): without them, the lines follow one another. The last one then states
what the file proves. A comment
starts with \texttt{;} (green in the listings if it is part of the Kurt file, gray when Kurt
generated it). Here is the application of modus ponens, in a file
\texttt{modus-ponens.kurt}:

\playgroundlink{https://www.kurt-lang.org/\#proof=OyBzaW1wbGUgbW9kdXMgcG9uZW5zIHByb29mCnVzZSBBIGltcGxpZXMgQgp1c2UgQQpCCg}
\begin{lstlisting}
; simple modus ponens proof
use A implies B
use A
B
\end{lstlisting}

Running \texttt{kurt modus-ponens.kurt} on the command line checks it and prints an annotated
version that explains every line with the reason Kurt found for it:

\begin{lstlisting}[basicstyle=\ttfamily\scriptsize, commentstyle=\color{lsphint}, numbers=none]
This is Kurt, v0.14.1 (made by Stefan Harmeling, 2016-2026), 14764e12cfc6 (SHA-256 of kurt.py)
      const A                                   ; added constant
      const B                                   ; added constant
      prop A 0                                  ; added statement places
      prop B 0                                  ; added statement places
   2  use A implies B                           ; without proof
   3  use A                                     ; without proof
   4  B                                         ; by 2(3)
Proof checked
\end{lstlisting}

\marginnote{reasons}Line 4 is a single implication-elimination step. Kurt cites it by the lines it combines
(\texttt{2(3)}, i.e.\ the rule of line~2 applied to the fact of line~3). The four indented
lines above line~2 are not in the file: \texttt{A} and \texttt{B} were not declared, so Kurt
infers their declarations from their first use, \texttt{use A implies B}. It prints them as the
Kurt declarations they are. Each is a constant (\texttt{const A}) and a statement, since
\texttt{implies} connects statements. A statement is also called a proposition, hence the keyword
\texttt{prop}. It lists the places of a symbol that are statements. Place~0 is the value of the symbol,
places 1, 2,~\dots\ are its arguments. So \texttt{prop A 0} says that \texttt{A} itself is a statement. Written into the file in their place, these lines declare the same. Section~\ref{sec:grammar} says
more about \texttt{prop}.
Section~\ref{sec:sorts} explains why statements are not objects.
The first line names the exact \repofileas{src/kurt/kurt.py}{kurt.py} that ran, by the beginning of its SHA-256 hash, so
that two people comparing unexpected behavior can see whether they run the same code.

\marginnote{the editor}The same information is available in an editor: the language server (\texttt{kurt -{}-lsp},
Section~\ref{sec:tooling}) reports the reason for each checked line directly in VS~Code, Emacs or
(Neo)Vim. Here is the same file as it appears there, with each line's reason as the gray
annotation that Kurt generates and the editor shows:

\begin{lstlisting}
; simple modus ponens proof
use A implies B  (*\lsp{without proof}*)
use A            (*\lsp{without proof}*)
B                (*\lsp{by 2(3)}*)
\end{lstlisting}

Hovering over a line shows the reason in more detail than fits in the gray annotation at the end of the line: the goal it
proved, the rule it used (as a link to the line that states the rule), how that rule was read, the
premise it was applied to and that the kernel (Section~\ref{sec:trust}) checked the step, independently
of the search that found it.
Hovering over line 4 shows:

\begin{lstlisting}[commentstyle=\color{lsphint}, numbers=none]
B   ; by 2(3)
\end{lstlisting}
\hoverbox{%
\textbf{rests on:} 2 axioms of \underline{modus-ponens.kurt}, no todo\par\smallskip
\textbf{goal:} \texttt{B}\\
\textbf{rule:} \texttt{A implies B} (\underline{line 2})\\
\textbf{read as:} premise $\Rightarrow$ conclusion\\
\textbf{premise:} \texttt{A} (\underline{line 3})\\
\textbf{kernel:} checked%
}

Not every line is a derivation step, but the hover still has something to say about those: line 2
is an axiom, stated without proof, so hovering over it explains the \texttt{use} keyword itself and lists the declarations
Kurt inferred there:

\begin{lstlisting}[commentstyle=\color{lsphint}, numbers=none]
use A implies B   ; without proof
\end{lstlisting}
\hoverbox{%
\textbf{axiom:} stated without proof, it holds from here on (with \texttt{--strict}, only in a theory)\par\smallskip
\textbf{inferred:} \texttt{const A}, \texttt{const B}, \texttt{prop A 0}, \texttt{prop B 0} -- declared at their first use%
}

Most further examples are shown as in the editor above, without the hover. The Kurt source is in black, blue and green, as
the author wrote it, with its own comments. In gray italics, as the editor shows it, Kurt
annotates each checked line with the rule and the lines that justify it. A few examples show
Kurt's command-line output instead, with these annotations in plain gray.

\subsection{Natural Deduction in Blocks}
\label{sec:blocks}

Here is another theorem of propositional logic, written with words instead of signs: if
\texttt{A} implies that \texttt{B} implies \texttt{C}, then \texttt{A} and \texttt{B} together
imply \texttt{C}. It loads the theory of propositional logic that ships with Kurt:

\playgroundlink{https://www.kurt-lang.org/\#proof=OyBpZiBBIGltcGxpZXMgdGhhdCBCIGltcGxpZXMgQywgdGhlbiBBIGFuZCBCIHRvZ2V0aGVyIGltcGx5IEMKbG9hZCBwcm9wb3NpdGlvbmFsCgpzaG93IChBIGltcGxpZXMgKEIgaW1wbGllcyBDKSkgaW1wbGllcyAoQSBhbmQgQiBpbXBsaWVzIEMpCnByb29mCiAgICBhc3N1bWUgQSBpbXBsaWVzIChCIGltcGxpZXMgQykKICAgICAgICBhc3N1bWUgQSBhbmQgQgogICAgICAgICAgICBCIGltcGxpZXMgQwogICAgICAgICAgICBDCnFlZAo}
\begin{lstlisting}
; if A implies that B implies C, then A and B together imply C
load propositional                                (*\lsp{loaded}*)

show (A implies (B implies C)) implies (A and B implies C)  (*\lsp{claim}*)
proof
    assume A implies (B implies C)                (*\lsp{open block with assumption}*)
        assume A and B                            (*\lsp{open block with assumption}*)
            B implies C                           (*\lsp{by 6(7a)}*)
            C                                     (*\lsp{by 8(7b)}*)
qed                                               (*\lsp{by 6-9}*)
\end{lstlisting}

\marginnote{\texttt{show}, \texttt{proof}}\texttt{show} states a claim before it is proved. The indented block after \texttt{proof}
proves it. When the block closes, Kurt checks that the claim follows from what the block
established. Only then is the claim a fact. \texttt{qed} marks the end of the proof. It is
optional, since dedenting alone closes the block, but it documents where the proof ends and
checks that it is a \texttt{proof} block that closes. A claim that follows in one step needs no
\texttt{show}: the line itself is the claim, as \texttt{B} in Section~\ref{sec:first-proof}.

\marginnote{\texttt{assume}}Each \texttt{assume} opens a hypothetical scope. The one on line~7 assumes a conjunction.
Kurt splits it into its parts. A letter after a line number names such a part: \texttt{7a} is
\texttt{A} and \texttt{7b} is \texttt{B}. Line~8 applies the assumption of line~6 to \texttt{7a}.
Line~9 applies line~8 to \texttt{7b}. When the inner block closes, it gives what it proved under
its assumption, the implication \texttt{A and B implies C}. When the outer block closes, it gives
\texttt{(A implies (B implies C)) implies (A and B implies C)}. This is the claim of the
\texttt{show}. The \texttt{qed} proves it (\texttt{by 6-9}, citing the closed blocks). A
block assuming \texttt{A} whose last line is \texttt{false}, the statement that never holds, gives
\texttt{not A} instead, as the innermost block of the proof in the introduction does (lines 7--9).

What a block gives when it closes needs no line of its own. A proof may still write it after the
block, indented like the block's first line. Kurt then cites the block for it. Here is the same
proof with both results written out, marked as optional in their comments:

\playgroundlink{https://www.kurt-lang.org/\#proof=OyB0aGUgc2FtZSBwcm9vZiB3aXRoIHRoZSByZXN1bHRzIG9mIHRoZSBibG9ja3Mgd3JpdHRlbiBvdXQKbG9hZCBwcm9wb3NpdGlvbmFsCgpzaG93IChBIGltcGxpZXMgKEIgaW1wbGllcyBDKSkgaW1wbGllcyAoQSBhbmQgQiBpbXBsaWVzIEMpCnByb29mCiAgICBhc3N1bWUgQSBpbXBsaWVzIChCIGltcGxpZXMgQykKICAgICAgICBhc3N1bWUgQSBhbmQgQgogICAgICAgICAgICBCIGltcGxpZXMgQwogICAgICAgICAgICBDCiAgICAgICAgQSBhbmQgQiBpbXBsaWVzIEMgICAgICAgICAgICAgICAgICAgICAgICAgOyBvcHRpb25hbAogICAgKEEgaW1wbGllcyAoQiBpbXBsaWVzIEMpKSBpbXBsaWVzIChBIGFuZCBCIGltcGxpZXMgQykgICA7IG9wdGlvbmFsCnFlZAo}
\begin{lstlisting}
; the same proof with the results of the blocks written out
load propositional                                (*\lsp{loaded}*)

show (A implies (B implies C)) implies (A and B implies C)  (*\lsp{claim}*)
proof
    assume A implies (B implies C)                (*\lsp{open block with assumption}*)
        assume A and B                            (*\lsp{open block with assumption}*)
            B implies C                           (*\lsp{by 6(7a)}*)
            C                                     (*\lsp{by 8(7b)}*)
        A and B implies C  ; optional             (*\lsp{by 7-9}*)
    (A implies (B implies C)) implies (A and B implies C)  ; optional  (*\lsp{by 6-10}*)
qed                                               (*\lsp{by 6-10}*)
\end{lstlisting}

\noindent Line~10 follows from the inner block (\texttt{by 7-9}), line~11 from the outer one
(\texttt{by 6-10}). Such a line adds no new fact. It only confirms the fact that the block gave
when it closed. So the \texttt{qed} on line~12 cites the block as well, not line~11. Such lines
can make a long proof easier to read.

The theory gives the connectives their usual signs as aliases, such as \texttt{⇒} for
\texttt{implies}, \texttt{¬} for \texttt{not} and \texttt{⊥} for \texttt{false}. The theory \theoryfile{logic.kurt}
does the same for the quantifiers (\texttt{∀}, \texttt{∃}, Section~\ref{sec:grammar}). With the signs, the claim above reads \texttt{(A ⇒ (B ⇒ C)) ⇒ (A ∧ B ⇒ C)}.

\marginnote{equality}A few more short examples show other common proof steps. Equality is symmetric and substitutive, so a single \texttt{use} fact is enough to rewrite
with:

\playgroundlink{https://www.kurt-lang.org/\#proof=bG9hZCBlcXVhbGl0eQp1c2UgYSA9IGIKdXNlIGYoYSkgPSBhCmYoYikgPSBhCg}
\begin{lstlisting}
load equality  (*\lsp{loaded}*)
use a = b      (*\lsp{without proof}*)
use f(a) = a   (*\lsp{without proof}*)
f(b) = a       (*\lsp{by equal-elim(2, 3)}*)
\end{lstlisting}

Here the equation rewrites the first \texttt{a} into \texttt{b}. In one step, \texttt{equal-elim} may rewrite
any of the occurrences of one term, some or all: the claim shows which. It rewrites with \texttt{a = b} or \texttt{b = a} alike, since equality is declared
symmetric in the theory \theoryfile{equality.kurt}.

\marginnote{\texttt{let}}A universal statement is proved by introducing a fresh, arbitrary object with \texttt{let} and
proving the body for it. Closing the block applies universal introduction. A universal fact
works like a rule with variables (a schema, Section~\ref{sec:names}), so many claims about all objects follow in one step without a block. The
contraposition of a universal implication does not follow in one step. It needs a \texttt{let} block:

\playgroundlink{https://www.kurt-lang.org/\#proof=bG9hZCBsb2dpYwp1c2UgZm9yYWxsIHggKFAgeCBpbXBsaWVzIFEgeCkKCnNob3cgZm9yYWxsIHggKG5vdCBRIHggaW1wbGllcyBub3QgUCB4KQpwcm9vZgogICAgbGV0IGEKICAgICAgICBhc3N1bWUgbm90IFEgYQogICAgICAgICAgICBhc3N1bWUgUCBhCiAgICAgICAgICAgICAgICBRIGEKICAgICAgICAgICAgICAgIGZhbHNlCnFlZAo}
\begin{lstlisting}[basicstyle=\ttfamily\scriptsize]
load logic                               (*\lsp{loaded}*)
use forall x (P x implies Q x)           (*\lsp{without proof}*)

show forall x (not Q x implies not P x)  (*\lsp{claim}*)
proof
    let a                                (*\lsp{open local scope with (possibly constrained) new constants}*)
        assume not Q a                   (*\lsp{open block with assumption}*)
            assume P a                   (*\lsp{open block with assumption}*)
                Q a                      (*\lsp{by 2(8)}*)
                false                    (*\lsp{by bottom-intro(7, 9)}*)
qed                                      (*\lsp{by 6-10}*)
\end{lstlisting}

\noindent The \texttt{qed} on line~11 closes three blocks at once. From the inside out, they give
\texttt{not P a} for the block that ends in \texttt{false}, then the implication \texttt{not Q a
implies not P a}, then the universal statement that the \texttt{show} claims. None of them needs a
line of its own.

\marginnote{\texttt{pick}}Dually, \texttt{pick} opens a block around a fresh witness obtained from an existential fact.
Closing the block applies existential elimination, as long as the conclusion leaving the block
does not mention the witness. Here is a proof that one $y$ for all $x$ is a $y$ for each $x$:

\playgroundlink{https://www.kurt-lang.org/\#proof=bG9hZCBsb2dpYwp1c2UgZXhpc3RzIHkgZm9yYWxsIHggUih4LCB5KQoKc2hvdyBmb3JhbGwgeCBleGlzdHMgeSBSKHgsIHkpCnByb29mCiAgICBwaWNrIGIgd2l0aCBmb3JhbGwgeCBSKHgsIGIpCiAgICAgICAgbGV0IGEKICAgICAgICAgICAgUihhLCBiKQogICAgICAgICAgICBleGlzdHMgeSBSKGEsIHkpCnFlZAo}
\begin{lstlisting}[basicstyle=\ttfamily\scriptsize]
load logic                        (*\lsp{loaded}*)
use exists y forall x R(x, y)     (*\lsp{without proof}*)

show forall x exists y R(x, y)    (*\lsp{claim}*)
proof
    pick b with forall x R(x, b)  (*\lsp{open local scope with new constant `b`, by 2}*)
        let a                     (*\lsp{open local scope with (possibly constrained) new constants}*)
            R(a, b)               (*\lsp{by 6}*)
            exists y R(a, y)      (*\lsp{by exists-intro(8)}*)
qed                               (*\lsp{by 6-9}*)
\end{lstlisting}

\noindent The witness \texttt{b} of line~6 serves every \texttt{a} of the \texttt{let} block
inside it. The converse, from \texttt{forall x exists y R(x, y)} to \texttt{exists y forall x
R(x, y)}, does not hold, since the $y$ may differ from one $x$ to the next. Kurt rejects it.

\marginnote{\texttt{case}}A disjunction is eliminated by a \texttt{case} block per alternative. Closing all of them
produces the conclusion as a single step, however many cases there are:

\playgroundlink{https://www.kurt-lang.org/\#proof=bG9hZCBwcm9wb3NpdGlvbmFsCnVzZSBBIG9yIEIKdXNlIEEgaW1wbGllcyBDCnVzZSBCIGltcGxpZXMgQwoKc2hvdyBDCnByb29mCiAgICBjYXNlIEEKICAgICAgICBDCiAgICBjYXNlIEIKICAgICAgICBDCiAgICBDCnFlZAo}
\begin{lstlisting}
load propositional  (*\lsp{loaded}*)
use A or B          (*\lsp{without proof}*)
use A implies C     (*\lsp{without proof}*)
use B implies C     (*\lsp{without proof}*)

show C              (*\lsp{claim}*)
proof
    case A          (*\lsp{open block with assumption}*)
        C           (*\lsp{by 3(8)}*)
    case B          (*\lsp{open block with assumption}*)
        C           (*\lsp{by 4(10)}*)
    C               (*\lsp{by case-elim(2, 8-9, 10-11)}*)
qed                 (*\lsp{by 12}*)
\end{lstlisting}

Table~\ref{tab:blocks} lists what closing each kind of block gives. The first four rows are
rules of the core. The last two rows depend on the symbols \texttt{false}, \texttt{not} and
\texttt{or}, which the core does not know. \theoryfile{propositional.kurt} declares them and tells the
checker their roles with \texttt{builtin}: \texttt{false} is the falsum, \texttt{not} the negation
and \texttt{or} the disjunction (Section~\ref{sec:grammar}).

\begin{table}[htbp]
\centering\small
\begin{tabular}{@{}ll@{}}
\toprule
block & closing it gives \\
\midrule
\texttt{assume A}, last line \texttt{L} & the implication \texttt{A ⇒ L} \\
\texttt{let x}, last line \texttt{L} & the universal statement \texttt{∀ x L} \\
\texttt{pick c with P(c)}, last line \texttt{L} & \texttt{L}, if it does not mention the witness \texttt{c} \\
\texttt{proof} after \texttt{show G} & the claim \texttt{G} \\
\midrule
\texttt{assume A}, last line \texttt{false} & \texttt{¬A} \\
\texttt{case} blocks of \texttt{A ∨ B}, each ending in \texttt{C} & \texttt{C} \\
\bottomrule
\end{tabular}
\caption{What closing a block gives.}
\label{tab:blocks}
\end{table}

\noindent A block sees the facts of the blocks around it, but the facts proved inside it stay
there. Only the conclusion that closing the block gives is visible after it. So a proof can be read
block by block. An assumption or a witness never leaks into a part of the proof that did not
make it.

\subsection{Constants, Variables and Labels}
\label{sec:names}

\marginnote{constants}Most symbols of the examples so far are \emph{constants}: \texttt{A}, \texttt{B} and \texttt{C}
are fixed statements, \texttt{a} and \texttt{b} fixed objects (in the \texttt{let} and
\texttt{pick} blocks, of that block), \texttt{f} a fixed function and \texttt{P}, \texttt{Q} and
\texttt{R} fixed properties. None of them had to be declared: Kurt declared each at its first use.
They can also be declared explicitly with \texttt{const}.

\marginnote{variables and schemas}Besides constants, Kurt has \emph{variables}. A name written with one of the sigils \texttt{\$} and \texttt{\%} is a variable and needs
no declaration: \texttt{\$x} stands for any object, \texttt{\%A} for any statement. A fact with
variables is a \emph{schema}. The checker uses it by matching, filling in its variables, so a
fact \texttt{\$x = \$x} covers every term, while \texttt{x = x}, with a constant \texttt{x}, is a fact
about that one object only. A plain name becomes a variable too when it is declared with
\texttt{var}, as in \texttt{var A}. The theories write the variables of their rules with \texttt{\$},
so that each rule shows its variables by itself, also when it is quoted alone. A proof usually
reads better without sigils, but with \texttt{var} for its free variables. A variable bound by a
quantifier needs neither, as \texttt{x} in \texttt{∀ x P(x)} or the \texttt{x} and \texttt{y}
after \texttt{forall} and \texttt{exists} in the examples above. (The theories write
their bound variables with \texttt{\$} too, as \texttt{\$n} in the induction rule below, for
uniformity.) Section~\ref{sec:symbols} says more about constants, free variables and bound variables,
and about the variables that an \texttt{assume} block fixes.

\subsection{Substitution}
\label{sec:subst}

\marginnote{\texttt{sub}}Many rules speak about a property of a term: if all objects have a property, then each object
has it ($\forall x\, P(x)$ gives $P(a)$), equal objects have the same properties ($a = b$ and
$P(a)$ give $P(b)$), and the set $\{x \mid P(x)\}$ contains the objects with the property~$P$ (in \theoryfile{set.kurt} taken from an existing set, see also Russell's paradox, Section~\ref{sec:audit}). To write such rules,
Kurt has \emph{substitution}. Writing \texttt{sub \$x \$a \%A} is the
statement \texttt{\%A} with the term \texttt{\$a} put in for every free occurrence of the
variable \texttt{\$x} in \texttt{\%A}, without capturing a bound variable. A plain \texttt{\%A} could not say
this: to speak of a property of \texttt{\$a}, a rule must say which variable of the property is
replaced. \texttt{sub \$x} names it. The two quantifier rules of \theoryfile{logic.kurt} are
written this way, lines 32--33:

\playgroundlink{https://www.kurt-lang.org/\#file=theories/logic.kurt\&line=32}
\begin{lstlisting}[firstnumber=32]
use forall $$x %A                        implies  sub $$x $a %A      "forall-elim"
use sub $$x $a %A                        implies  exists $$x %A      "exists-intro"
\end{lstlisting}

\noindent The rules write the variable bound by the quantifier as \texttt{\$\$x}, with a doubled
dollar sign. Such a variable may have any sort, so that each rule applies to quantifiers over every
sort, numbers and sets alike, one sort per use (Section~\ref{sec:sort-rules}).

\marginnote{labels}A fact may carry a \emph{label}, a quoted name at the end of its line, as
\texttt{"forall-elim"} and \texttt{"exists-intro"} above. Kurt cites a labeled fact by its label
instead of its line number, as \texttt{by exists-intro(2)} in the next file. The labeled facts
are also the ones that a file exports to a file that loads it, unless they are marked as
\texttt{local} (Section~\ref{sec:files}).

In the following file, line~3 follows from line~2 by \texttt{exists-intro}: the statement \texttt{Q(b)} is
\texttt{Q(y)} with \texttt{b} put in for \texttt{y}, the variable bound by \texttt{∃} in line~3,
so \texttt{\%A := Q(y)}, \texttt{\$\$x := y} and \texttt{\$a := b}. Being bound, \texttt{y}
needs no \texttt{var}:

\playgroundlink{https://www.kurt-lang.org/\#proof=bG9hZCBsb2dpYwp1c2UgUShiKQriiIMgeSBRKHkpCg}
\begin{lstlisting}
load logic  (*\lsp{loaded}*)
use Q(b)    (*\lsp{without proof}*)
(*\kc{1}{$\exists$}*) y Q(y)    (*\lsp{by exists-intro(2)}*)
\end{lstlisting}

The rule \texttt{equal-elim} of Section~\ref{sec:blocks} is written with \texttt{sub} as well.
Its variable \texttt{\$x} marks the places of \texttt{\$a} that are rewritten, so the rule
rewrites some or all occurrences. No quantifier binds \texttt{\$x} here, so it has a single
dollar sign. It is line~24 of \theoryfile{equality.kurt}:

\playgroundlink{https://www.kurt-lang.org/\#file=theories/equality.kurt\&line=24}
\begin{lstlisting}[firstnumber=24]
use (sub $x $a %A) and ($a = $b)  implies  (sub $x $b %A) "equal-elim"
\end{lstlisting}

\noindent A proof that uses \texttt{equal-elim} does not name the places that are rewritten. Kurt
finds \texttt{\%A} and \texttt{\$x} by comparing the fact before the step with the claim after it,
so the rule rewrites exactly the occurrences of \texttt{\$a} that the claim has replaced.

\subsection{Sets}
\label{sec:sets}

The standard theory of sets, \theoryfile{set.kurt}, follows Zermelo--Fraenkel set theory in a small
version. It is a file like any other. Kurt's logic does not depend on it. A different theory of
sets would be a file of its own.

A set is given by a property of its elements. The empty set \texttt{∅} has no elements, line~176
of \theoryfile{set.kurt}:

\playgroundlink{https://www.kurt-lang.org/\#file=theories/set.kurt\&line=176}
\begin{lstlisting}[firstnumber=176]
use not ($a (*\kc{2}{$\in$}*) (*\kc{2}{$\emptyset$}*))                                                 "empty-set"
\end{lstlisting}

The union and the power set are axioms too, by what their elements are, lines 207--208:

\playgroundlink{https://www.kurt-lang.org/\#file=theories/set.kurt\&line=207}
\begin{lstlisting}[firstnumber=207]
use $c (*\kc{2}{$\in$}*) $a (*\kc{2}{$\cup$}*) $b  (*\kc{2}{$\equiv$}*)  $c (*\kc{2}{$\in$}*) $a (*\kc{2}{$\lor$}*) $c (*\kc{2}{$\in$}*) $b                           "union"
use $b (*\kc{2}{$\in$}*) Pow($a)  (*\kc{2}{$\equiv$}*)  $b (*\kc{2}{$\subset$}*) $a                                     "power-set"
\end{lstlisting}

\noindent Here \texttt{≡} is another spelling of \texttt{iff}, the equivalence. An element is in
$A \cup B$ exactly when it is in $A$ or in $B$.

\marginnote{set-builder notation}The \emph{set-builder} notation $\{z \in A \mid P(z)\}$ generalizes this to any property $P$.
It is the subset of $A$ of the elements that satisfy $P$, given by the axiom of \emph{separation}. Most sets of a proof are formed
this way. It is the only comprehension
principle of \theoryfile{set.kurt}, since an unrestricted $\{z \mid P(z)\}$ would allow Russell's paradox
(Section~\ref{sec:audit} derives it from such an inconsistent axiom).

Separation is one line of \theoryfile{set.kurt}, with \texttt{sub} (Section~\ref{sec:subst}), line~113:

\playgroundlink{https://www.kurt-lang.org/\#file=theories/set.kurt\&line=113}
\begin{lstlisting}[firstnumber=113]
use $a (*\kc{2}{$\in$}*) { $$z (*\kc{2}{$\in$}*) $A | %F }  (*\kc{2}{$\equiv$}*)  $a (*\kc{2}{$\in$}*) $A (*\kc{2}{$\land$}*) sub $$z $a %F               "separation"
\end{lstlisting}

Here \texttt{\%F} is the property and \texttt{\$\$z} its variable. So the rule says: \texttt{\$a} is
an element of \texttt{\{\$\$z ∈ \$A | \%F\}} exactly when it is an element of \texttt{\$A} with the
property. Kurt's parser has no built-in rule for the braces or the bar. It knows them once
\theoryfile{set.kurt} declares them, like any other notation, lines 52--56:

\playgroundlink{https://www.kurt-lang.org/\#file=theories/set.kurt\&line=52}
\begin{lstlisting}[firstnumber=52, basicstyle=\ttfamily\scriptsize]
notation {_}, {_|_}      ; curly brackets, and the set-builder
binder   {_|_}           ; sets written with braces: `{a, b, c}` by its elements, `{x (*\kc{2}{$\in$}*) A | P}` by a property (the
; set-builder), `{}` the empty set -- three different kinds of terms, so that the rule for `{$y}`
; ("singleton") reads neither a set-builder nor a list as one element
builtin { } setbrackets, {_|_} setbuilder
\end{lstlisting}

\noindent Line~52 declares two shapes: the braces around one argument, and the set-builder
\texttt{\{\_|\_\}}, braces with a bar between two holes. The bar is no symbol of its own, only a part
of this shape. Line~53 makes the set-builder a binder: its first hole binds the variable, as
\texttt{∀ \$z ∈ \$A} does. Line~56 gives both shapes their roles with \texttt{builtin}: sets are written with braces, by their
elements or with the bar by a property. A theory of sets of its own could write them differently.

Separation only takes a subset of a set that already exists. The union and the power set are not
such subsets, so they need axioms. The intersection is such a subset: \theoryfile{set.kurt} defines it
by separation rather than taking it as an axiom, with $A \cap B$ literally reading as
$\{c \in A \mid c \in B\}$. A definition only gives a name to a set that separation already
provides. So the intersection adds nothing to what the theory assumes. Its membership rule is
proved, not assumed. Here are lines 211--217:

\playgroundlink{https://www.kurt-lang.org/\#file=theories/set.kurt\&line=211}
\begin{lstlisting}[firstnumber=211]
def $a (*\kc{2}{$\cap$}*) $b = { $c (*\kc{2}{$\in$}*) $a | $c (*\kc{2}{$\in$}*) $b }  "intersection"  (*\lsp{defining `$\cap$`}*)
show $x (*\kc{2}{$\in$}*) $A (*\kc{2}{$\cap$}*) $B  (*\kc{2}{$\equiv$}*)  $x (*\kc{2}{$\in$}*) $A (*\kc{2}{$\land$}*) $x (*\kc{2}{$\in$}*) $B  "in-intersection"  (*\lsp{claim}*)
proof
    $x (*\kc{2}{$\in$}*) { $c (*\kc{2}{$\in$}*) $A | $c (*\kc{2}{$\in$}*) $B }  (*\kc{2}{$\equiv$}*)  $x (*\kc{2}{$\in$}*) $A (*\kc{2}{$\land$}*) $x (*\kc{2}{$\in$}*) $B  (*\lsp{by separation}*)
    $A (*\kc{2}{$\cap$}*) $B = { $c (*\kc{2}{$\in$}*) $A | $c (*\kc{2}{$\in$}*) $B }            (*\lsp{by intersection}*)
    $x (*\kc{2}{$\in$}*) $A (*\kc{2}{$\cap$}*) $B  (*\kc{2}{$\equiv$}*)  $x (*\kc{2}{$\in$}*) $A (*\kc{2}{$\land$}*) $x (*\kc{2}{$\in$}*) $B      (*\lsp{by equal-elim(215, 214)}*)
qed                                               (*\lsp{by 216}*)
\end{lstlisting}

The proof needs nothing but
the definition of $\cap$ and one instance of separation. Its three lines cite them by their labels:
\texttt{intersection} is the label of the definition and \texttt{separation} is that of the
separation schema. Both are in \theoryfile{set.kurt}. The difference is defined
in the same way, as \texttt{\$a ∖ \$b = \{\$c ∈ \$a | ¬(\$c ∈ \$b)\}}, with the same proof of its
membership rule.

\marginnote{sets by their elements}A set may also be given by its elements, $\{a, b, c\}$. Such a list may have any
length, so no single rule of \theoryfile{set.kurt} can say what its elements are. Kurt writes these
rules itself, as lines of Kurt for each length of list that a file uses. It does so for the
brackets that a theory marks as set brackets with \texttt{builtin}, here the braces of line~56.
The rules use the symbols that have the roles of membership, equality and disjunction. The kernel checks the steps
with them as with any rule. One kind says that each of $a$, $b$, $c$ is an element of $\{a, b, c\}$
(\texttt{element-3-of-3} for $c$). The other, \texttt{enumeration}, says that membership is
equivalent to the disjunction of the equations. Each gives a single step. So does rewriting with an equation (line~8). A set of numbers may also
be a progression, $\{a, \dots, c\}$ (Section~\ref{sec:numbers}).

\playgroundlink{https://www.kurt-lang.org/\#proof=bG9hZCBzZXQKY29uc3QgYSwgYiwgYywgeCwgeQoKYyDiiIgge2EsIGIsIGN9CnVzZSB4IOKIiCB7YSwgYiwgY30KeCA9IGEg4oioIHggPSBiIOKIqCB4ID0gYwp1c2UgeSA9IGIKeSDiiIgge2EsIGJ9Cg}
\begin{lstlisting}
load set                 (*\lsp{loaded}*)
const a, b, c, x, y

c (*\kc{2}{$\in$}*) {a, b, c}           (*\lsp{by element-3-of-3}*)
use x (*\kc{2}{$\in$}*) {a, b, c}       (*\lsp{without proof}*)
x = a (*\kc{2}{$\lor$}*) x = b (*\kc{2}{$\lor$}*) x = c  (*\lsp{by enumeration(5)}*)
use y = b                (*\lsp{without proof}*)
y (*\kc{2}{$\in$}*) {a, b}              (*\lsp{by equal-elim(7, element-2-of-2)}*)
\end{lstlisting}

\marginnote{pairs}Ordered pairs $(a, b)$, written \texttt{(a, b)} in Kurt, are equal when their components are
(the rule \texttt{pair-eq} on \theoryline{set.kurt}{235}{line~235} of \theoryfile{set.kurt}). The components are \texttt{fst} and \texttt{snd}. The product $A \times B$ is the set of the pairs
with components in $A$ and $B$ (lines 245--250):

\playgroundlink{https://www.kurt-lang.org/\#file=theories/set.kurt\&line=245}
\begin{lstlisting}[firstnumber=245]
use fst($a, $b) = $a                                              "fst"
use snd($a, $b) = $b                                              "snd"

; the Cartesian product: the pairs with components in `$A` and `$B`
use ($a, $b) (*\kc{2}{$\in$}*) $A (*\kc{2}{$\times$}*) $B  (*\kc{2}{$\equiv$}*)  $a (*\kc{2}{$\in$}*) $A (*\kc{2}{$\land$}*) $b (*\kc{2}{$\in$}*) $B                      "product"
use $p (*\kc{2}{$\in$}*) $A (*\kc{2}{$\times$}*) $B  implies  $p = (fst $p, snd $p)                  "product-pairs"
\end{lstlisting}

\marginnote{mappings}A mapping \texttt{f : A → B} is a set of pairs, a
subset of $A \times B$ with exactly one pair for each element of $A$, applied as \texttt{f(a)}.
The set of all mappings from $A$ to $B$ is \texttt{map A B}, in mathematical notation $B^A$. The colon
and the arrow occur only together, as one mixfix symbol \texttt{\_:\_→\_} written around its three
arguments (\theoryline{set.kurt}{62}{line~62} of \theoryfile{set.kurt}). Its
\theoryline{set.kurt}{123}{line~123} reads \texttt{f : A → B} as the statement that \texttt{f} is an
element of \texttt{map A B}. Lines 258--259 say what such a mapping is and how it is applied:

\playgroundlink{https://www.kurt-lang.org/\#file=theories/set.kurt\&line=258}
\begin{lstlisting}[firstnumber=258, basicstyle=\ttfamily\scriptsize]
use $f : $A (*\kc{2}{$\to$}*) $B  (*\kc{2}{$\equiv$}*)  $f (*\kc{2}{$\subset$}*) $A (*\kc{2}{$\times$}*) $B (*\kc{2}{$\land$}*) ((*\kc{1}{$\forall$}*) $a (*\kc{2}{$\in$}*) $A (*\kc{1}{$\exists$}*) $b (($a, $b) (*\kc{2}{$\in$}*) $f)) (*\kc{2}{$\land$}*) (*\kc{1}{$\forall$}*) $a (*\kc{1}{$\forall$}*) $b (*\kc{1}{$\forall$}*) $c (($a, $b) (*\kc{2}{$\in$}*) $f (*\kc{2}{$\land$}*) ($a, $c) (*\kc{2}{$\in$}*) $f  implies  $b = $c)   "function-space"
use $f : $A (*\kc{2}{$\to$}*) $B (*\kc{2}{$\land$}*) ($a, $b) (*\kc{2}{$\in$}*) $f  implies  $f($a) = $b              "apply"
\end{lstlisting}

\marginnote{axiom of choice}The axiom of choice is in \theoryfile{set.kurt} too, but only as a definition. It names the statement
that every set of nonempty sets has a mapping that chooses an element from each, without assuming it.
A file that wants the axiom of choice says \texttt{use AC}. Running \texttt{kurt -{}-foundation}
then shows which results rest on it (Section~\ref{sec:audit}). Any theory can offer an axiom this
way, to be opted into. Here are lines 436--440:

\playgroundlink{https://www.kurt-lang.org/\#file=theories/set.kurt\&line=436}
\begin{lstlisting}[firstnumber=436, basicstyle=\ttfamily\scriptsize]
; the axiom of choice, defined but not assumed: a file that wants it says `use AC`, and
; `kurt --foundation` then names that line for every result that rests on it (doc/kurt-ref.md,
; "an axiom to opt into"). For every set F of nonempty sets there is a mapping h on F that picks an
; element of each A (*\kc{2}{$\in$}*) F.
def AC  (*\kc{2}{$\Leftrightarrow$}*)  (*\kc{1}{$\forall$}*) $F (((*\kc{1}{$\forall$}*) $A (*\kc{2}{$\in$}*) $F (*\kc{1}{$\exists$}*) $x ($x (*\kc{2}{$\in$}*) $A))  (*\kc{2}{$\Rightarrow$}*)  (*\kc{1}{$\exists$}*) $B (*\kc{1}{$\exists$}*) $h ($h : $F (*\kc{2}{$\to$}*) $B (*\kc{2}{$\land$}*) (*\kc{1}{$\forall$}*) $A (*\kc{2}{$\in$}*) $F ($h($A) (*\kc{2}{$\in$}*) $A)))   "axiom-of-choice"
\end{lstlisting}

\noindent A proof can also use the axiom of choice without assuming it. Inside \texttt{assume AC},
the definition gives the choice mapping. Closing the block gives the implication \texttt{AC ⇒ L}.
It holds in every model of \theoryfile{set.kurt}, whether the axiom holds there or not.

\subsection{Numbers: Exact Arithmetic, Chains, Limits}
\label{sec:numbers}

\marginnote{numerals}Numbers are constants too: \texttt{2}, \texttt{3} and \texttt{0.1}
are names of objects that mean nothing by themselves. Even with the number theory loaded,
\texttt{2 + 3 = 5} follows from no rule. A line \texttt{use 2 = 3} is accepted, as an axiom like
any other.
With \texttt{calc on} (next paragraph), \texttt{2 + 3 = 5} is a step \texttt{by calc}. But
\texttt{use 2 = 3} is still accepted. However, the calculator can
prove \texttt{¬(2 = 3)}, so \texttt{false} follows immediately. Kurt checks steps. It does
not check axioms (Section~\ref{sec:audit}).

\marginnote{\texttt{calc on}}With \texttt{calc on}, Kurt computes exactly with integers, decimals and fractions (and with the
vectors and matrices of \theoryfile{matrix.kurt}): \texttt{0.1 + 0.2 = 0.3} holds. \texttt{7 / 2}
is exactly the number \texttt{3.5}, without floating-point rounding. A comparison of numbers that
holds when computed is a step of its own (Kurt reports it, again in gray, as \texttt{by calc}):

\playgroundlink{https://www.kurt-lang.org/\#file=tutorial/10-use-exact-arithmetic-with-calc.kurt\&line=9}
\begin{lstlisting}[firstnumber=9]

load number      (*\lsp{loaded}*)
calc on

2 + 3 = 5        (*\lsp{by calc}*)
0.1 + 0.2 = 0.3  (*\lsp{by calc}*)
2 ^ 10 = 1024    (*\lsp{by calc}*)
\end{lstlisting}

With \texttt{calc on}, too, a line is just a claim. Kurt checks whether it holds. It does not print the value
of \texttt{2 * 3} (the line \texttt{2 * 3} alone is an error, since it is not a statement), but it checks
\texttt{2 * 3 = 6}. The value appears only when a claim fails: for \texttt{2 * 3 = 7}, the
message ends with ``calc is on: \texttt{2 * 3} is 6''.

The calculator computes but it does not solve. It never infers \texttt{b = 0} from \texttt{b / 3
= 0}. Such steps are written out, one rule each, as in this example. Line~7
multiplies back with the rule \texttt{div-mul} of \theoryfile{number.kurt}, \texttt{\$c ≠ 0 ⇒ (\$a /
\$c) * \$c = \$a}, read as an equation from right to left. Its condition is line~6, which the
calculator computes:

\playgroundlink{https://www.kurt-lang.org/\#proof=OyBmcm9tIGIgLyAzID0gMCB0byBiID0gMDogbXVsdGlwbHkgYmFjawpsb2FkIG51bWJlcgpjYWxjIG9uCnJlYWwgYgp1c2UgYiAvIDMgPSAwCjMg4omgIDAKYiA9IChiIC8gMykgKiAzCiAgPSAwICogMwogID0gMAo}
\begin{lstlisting}
; from b / 3 = 0 to b = 0: multiply back
load number      (*\lsp{loaded}*)
calc on
real b
use b / 3 = 0    (*\lsp{without proof}*)
3 (*\kc{2}{$\neq$}*) 0           (*\lsp{by calc}*)
b = (b / 3) * 3  (*\lsp{by div-mul-pos(calc)}*)
  = 0 * 3        (*\lsp{by equal-elim(5, 7)}*)
  = 0            (*\lsp{by calc(8)}*)
\end{lstlisting}

\marginnote{chains}Lines 7--9 form a \emph{chain}. Line~7 starts it. Lines 8 and~9 begin with an indented relation sign. So each continues
the chain: it claims that the first term of the chain, \texttt{b}, equals its new term. Line~8
rewrites with the fact of line~4. Line~9 is computed. Kurt reports the step that links a line to the
one before. Chains are a feature of Kurt's syntax. Which relations may form a chain is declared
in a theory, with a \texttt{chain} line. It also generates the transitivity rules, such as
\texttt{chain-trans-=/=} (Section~\ref{sec:grammar}). A chain may also mix the relations of one
\texttt{chain} line. \theoryfile{number.kurt} declares \texttt{chain = <= <}, so this chain proves
\texttt{a < d}:

\playgroundlink{https://www.kurt-lang.org/\#proof=OyBhIGNoYWluIG9mID0sIDw9IGFuZCA8CmxvYWQgbnVtYmVyCmNvbnN0IGEsIGIsIGMsIGQKdXNlIGEgPSBiCnVzZSBiIDw9IGMKdXNlIGMgPCBkCgphID0gIGIKICA8PSBjCiAgPCAgZAo}
\begin{lstlisting}
; a chain of =, <= and <
load number  (*\lsp{loaded}*)
const a, b, c, d
use a = b    (*\lsp{without proof}*)
use b <= c   (*\lsp{without proof}*)
use c < d    (*\lsp{without proof}*)

a =  b       (*\lsp{by 4}*)
  <= c       (*\lsp{by chain-trans->=/=(5, 8)}*)
  <  d       (*\lsp{by chain-trans->/>=(6, 9)}*)
\end{lstlisting}

\noindent Line~9 claims \texttt{a <= c}, line~10 \texttt{a < d}. Each is one step, by a
transitivity rule of the \texttt{chain} line. Section~4.6 of the reference
(\repofile{doc/kurt-ref.md}) says more about chains.

The calculator computes a fixed set of operations (Table~\ref{tab:calc}). A theory only chooses
the symbols for them, with \texttt{builtin}, as \theoryfile{number.kurt} does. A file cannot add an
operation: what the calculator computes is accepted without a proof, so its rules stay in the
small part of Kurt that must be trusted. A function that a file defines by axioms is not computed
but unfolded, one step per axiom.

\marginnote{calc and soundness}The calculator gives facts that the axioms alone do not give:
\theoryfile{number.kurt} has no rule that derives \texttt{123 * 456 = 56088}. So \texttt{calc on} works like
a \texttt{use} of every true equation and comparison of numerals. It is written like a declaration of
the file, as \texttt{load} is: once, at the top level, from its line to the end of the file. There is
no \texttt{calc off}, since axioms are not taken back. A file that loads another one gets its theorems
but not its calculator. This is sound across files too. The facts of the calculator hold in the
numbers. So do the axioms of the theories (Lean proves them, Section~\ref{sec:lean}). A file that
uses a theorem proved by calc therefore cannot derive its negation from the shared axioms. Otherwise
the file that proved the theorem would be inconsistent already.

\begin{table}[htbp]
\centering\small
\begin{tabular}{@{}>{\raggedright\arraybackslash}p{0.47\linewidth}>{\raggedright\arraybackslash}p{0.2\linewidth}>{\raggedright\arraybackslash}p{0.25\linewidth}@{}}
\toprule
operation (role) & symbol & theory \\
\midrule
addition, subtraction, negation (\texttt{add}, \texttt{subtract}, \texttt{negate}) & \texttt{+}, \texttt{-} & \theoryfile{number.kurt} \\
multiplication, division (\texttt{multiply}, \texttt{divide}) & \texttt{*}, \repodir{/} & \theoryfile{number.kurt} \\
power with an integer exponent (\texttt{power}) & \texttt{\^{}} & \theoryfile{number.kurt} \\
comparisons (\texttt{eq}, \texttt{lt}, \texttt{le}) & \texttt{=}, \texttt{<}, \texttt{<=} & \theoryfile{number.kurt} \\
membership in $\mathbb{N}$, $\mathbb{Z}$, $\mathbb{Q}$ (\texttt{naturals}, \texttt{integers}, \texttt{rationals}) & \texttt{Nat}, \texttt{Int}, \texttt{Rat} & \theoryfile{natural.kurt}, \theoryfile{number.kurt} \\
the imaginary unit (\texttt{imaginary}) & \texttt{i} & \theoryfile{complex.kurt} \\
vectors and matrices (\texttt{transpose}, \texttt{determinant}) & \texttt{[ ]}, \texttt{transpose}, \texttt{det} & \theoryfile{matrix.kurt} \\
\bottomrule
\end{tabular}
\caption{The operations of the calculator, the symbols the theories bind to them with \texttt{builtin}.
The numbers are exact fractions. \theoryfile{matrix.kurt} binds \texttt{+}, \texttt{-}, \repodir{/} and its
product \texttt{·} to the same operations, for matrices.}
\label{tab:calc}
\end{table} \marginnote{recursive functions}Some functions are meant to be
talked about, not computed. An example is the Ackermann
function $A$ (see~\cite{ackermann1928}), here in the two-argument form of P\'eter and
Robinson~\cite{peter1935,robinson1948}. Its value $A(4, 2)$ has 19\,729 digits. The function is defined by
recursion over two natural numbers by three \texttt{use} axioms (see \repofile{proofs/natural-numbers/ackermann.kurt}):

\playgroundlink{https://www.kurt-lang.org/\#file=proofs/natural-numbers/ackermann.kurt\&line=4}
\begin{lstlisting}[firstnumber=4, basicstyle=\ttfamily\scriptsize]
load number                                       (*\lsp{loaded}*)
calc on

var m, n
use A(0, n) = n + 1  "A-zero"                     (*\lsp{without proof}*)
use m > 0  (*\kc{2}{$\Rightarrow$}*)  A(m, 0) = A(m - 1, 1)  "A-succ-zero"  (*\lsp{without proof}*)
use m > 0 (*\kc{2}{$\land$}*) n > 0  (*\kc{2}{$\Rightarrow$}*)  A(m, n) = A(m - 1, A(m, n - 1))  "A-succ-succ"  (*\lsp{without proof}*)

; each unfolding is one step; the calculator computes the numbers (also the conditions m > 0
; and n > 0, here 1 > 0), never `A` itself
A(1, 1) = A(0, A(1, 0))                           (*\lsp{by A-succ-succ(calc)}*)
        = A(0, A(0, 1))                           (*\lsp{by equal-elim(A-succ-zero, 14)}*)
        = A(0, 1 + 1)                             (*\lsp{by equal-elim(A-zero, 15)}*)
        = A(0, 2)                                 (*\lsp{by calc(16)}*)
        = 2 + 1                                   (*\lsp{by equal-elim(A-zero, 17)}*)
        = 3                                       (*\lsp{by calc(18)}*)
\end{lstlisting}

Each unfolding is one step, which Kurt finds and
reports: line~14 by the third axiom, line~15 by the second, lines 16 and~18 by the first. The
calculator computes the conditions \texttt{1 > 0} of the axioms (\texttt{by A-succ-succ(calc)}),
\texttt{1 - 1}, \texttt{1 + 1} and \texttt{2 + 1}, but never \texttt{A} itself.

\marginnote{conditioned quantifiers}Besides numbers, proofs speak about sets of numbers. \theoryfile{number.kurt} introduces the sets
\texttt{Real}, \texttt{Int} and \texttt{Rat}, \theoryfile{natural.kurt} the set \texttt{Nat} of the
natural numbers. Each is declared as a constant and described by axioms. The statement \texttt{n ∈ Nat} says that
\texttt{n} is a natural number (\texttt{in} is the ASCII name of \texttt{∈}). A quantifier may
carry such a condition. Then \texttt{∀ (n ∈ Nat) P(n)} says that every natural number has the
property~$P$. It is short for \texttt{∀ n (n ∈ Nat ⇒ P(n))}. In the same way,
\texttt{∃ (n ∈ Nat) P(n)} says that some natural number has it, short for
\texttt{∃ n (n ∈ Nat ∧ P(n))}. The rules \texttt{forall-cond-def} and \texttt{exists-cond-def} of
\theoryfile{logic.kurt} state these equivalences, so Kurt passes between the short and the long
form in one step. The brackets around the condition are optional: \texttt{∀ n ∈ Nat P(n)} is the
same statement. This paper writes them for readability.

\marginnote{progressions}A set of numbers may also be given with an ellipsis,
\texttt{...}, as in a textbook. \theoryfile{interval.kurt} reads \texttt{\{a, ..., c\}} as the numbers from \texttt{a} to
\texttt{c} in steps of one. \texttt{\{a, b, ..., c\}} has steps of \texttt{b - a}. Without the end,
as in \texttt{\{0, 2, ...\}}, the progression is infinite. Kurt refuses a list with an ellipsis whose
pattern would be a guess, such as \texttt{\{2, 3, 5, 7, 11, ...\}}. Such a set is written with the
set-builder notation. Membership is an existential statement
about a natural number \texttt{k}, given by the rules \texttt{range} and \texttt{progression-intro}:

\playgroundlink{https://www.kurt-lang.org/\#file=proofs/natural-numbers/progressions.kurt\&line=5}
\begin{lstlisting}[firstnumber=5]
load natural, interval                       (*\lsp{loaded}*)
calc on

; 7 is one of 1, ..., 10: 7 = 1 + 6
6 (*\kc{2}{$\in$}*) Nat                                     (*\lsp{by calc}*)
7 = 1 + 6                                    (*\lsp{by calc}*)
7 <= 10                                      (*\lsp{by calc}*)
6 (*\kc{2}{$\in$}*) Nat (*\kc{2}{$\land$}*) 7 = 1 + 6 (*\kc{2}{$\land$}*) 7 <= 10             (*\lsp{by and-intro(11, 10, 9)}*)
(*\kc{1}{$\exists$}*) k (*\kc{2}{$\in$}*) Nat (7 = 1 + k (*\kc{2}{$\land$}*) 7 <= 10)            (*\lsp{by exists-cond-intro(12)}*)
7 (*\kc{2}{$\in$}*) {1, ..., 10}                            (*\lsp{by range(13)}*)

; 9 is one of 1, 3, ..., 99: 9 = 1 + 4 (*\kc{1}{$\cdot$}*) (3 - 1)
4 (*\kc{2}{$\in$}*) Nat                                     (*\lsp{by calc}*)
9 = 1 + 4 * (3 - 1)                          (*\lsp{by calc}*)
9 <= 99                                      (*\lsp{by calc}*)
1 < 3                                        (*\lsp{by calc}*)
4 (*\kc{2}{$\in$}*) Nat (*\kc{2}{$\land$}*) 9 = 1 + 4 * (3 - 1) (*\kc{2}{$\land$}*) 9 <= 99   (*\lsp{by and-intro(19, 18, 17)}*)
(*\kc{1}{$\exists$}*) k (*\kc{2}{$\in$}*) Nat (9 = 1 + k * (3 - 1) (*\kc{2}{$\land$}*) 9 <= 99)  (*\lsp{by exists-cond-intro(21)}*)
9 (*\kc{2}{$\in$}*) {1, 3, ..., 99}                         (*\lsp{by progression-intro(20, 22)}*)
\end{lstlisting}

\noindent Line~14 is not a step \texttt{by calc}, since the calculator does not decide membership
in a progression. Nor does \texttt{\{1, ..., 10\}} list its elements as \texttt{\{1, 2\}} does. So
the proof gives the witness \texttt{k = 6}, as a reader would check membership by hand.

\subsection{Induction}
\label{sec:induction}

\marginnote{induction}The induction principle of \theoryfile{natural.kurt} is a schema, one line of the theory file:

\playgroundlink{https://www.kurt-lang.org/\#file=theories/natural.kurt\&line=47}
\begin{lstlisting}[firstnumber=47, basicstyle=\ttfamily\scriptsize]
; A(0)  and  forall n (A(n) -> A(n+1))   implies   forall n A(n)
use ((sub $x 0 %A) (*\kc{2}{$\land$}*) ((*\kc{1}{$\forall$}*) $n (*\kc{2}{$\in$}*) Nat  (sub $x $n %A  (*\kc{2}{$\Rightarrow$}*)  sub $x ($n+1) %A)))   (*\kc{2}{$\Rightarrow$}*) (*\kc{1}{$\forall$}*) $n in Nat  (sub $x $n %A)   "induction"
\end{lstlisting}

The expression \texttt{sub \$x \$t \%A} is the statement \texttt{\%A} with the term \texttt{\$t} put in for
the variable \texttt{\$x} (Section~\ref{sec:subst}). So the rule says: if \texttt{\%A}
holds for \texttt{0} and carries over from \texttt{\$n} to \texttt{\$n+1} for every natural number
\texttt{\$n}, then it holds for every natural number.
Nothing in the checker knows that the rule is about the natural numbers. It is a fact like any
other. To use it, state the base case and the induction step. The conclusion then follows in one step.
Kurt finds the rule by itself and fills in the property \texttt{\%A} by matching. Section~\ref{sec:trust}
shows such a step together with its certificate, the record of the rule and of the values of its
variables that the kernel checks again.

A classic use of the rule is Gauss's summation formula, $0 + 1 + \dots + n = n(n+1)/2$. Its
statement needs finite sums. \theoryfile{analysis.kurt} introduces them like any other symbol,
by a declaration (line~53) and three axioms (lines 60--62):

\playgroundlink{https://www.kurt-lang.org/\#file=theories/analysis.kurt\&line=52}
\begin{lstlisting}[firstnumber=52, basicstyle=\ttfamily\scriptsize]
;; finite sums: `sum i (a, b) T` is T(a) + T(a+1) + ... + T(b); the empty sum, for `a > b`, is 0
const sum
notation sum_(_,_)_ 65   ; the variable, the range `(a, b)`, the body
binder sum
tex sum \sum_{$1=$2}^{$3} $4
; in Lean: `$1`, `$2` the range, `$3` the body (a function) -- for `a <= b` the sum of `T(b), T(b - 1), ...,
; T(b - k)` for the `k + 1 = (*\kc{1}{$\lfloor$}*)b - a(*\kc{1}{$\rfloor$}*) + 1` terms that are at least `a`, and `0` for `a > b`
lean sum (if $1 (*\kc{2}{$\leq$}*) $2 then (*\kc{2}{$\sum$}*) n_ (*\kc{2}{$\in$}*) Finset.range ((*\kc{1}{$\lfloor$}*)$2 - $1(*\kc{1}{$\rfloor$}*)(*\kc{1}{${}_+$}*) + 1), $3 ($2 - (n_ : (*\kc{2}{$\mathbb{R}$}*))) else 0)
use (sum $i ($a, $a) $T) = sub $i $a $T                                                     "sum-one"
use $a <= $b + 1  (*\kc{2}{$\Rightarrow$}*)  (sum $i ($a, $b + 1) $T) = (sub $i ($b + 1) $T) + (sum $i ($a, $b) $T)   "sum-last"
use $a > $b  (*\kc{2}{$\Rightarrow$}*)  (sum $i ($a, $b) $T) = 0                                                    "sum-empty"
\end{lstlisting}

Line~54 says how \texttt{sum} is written. A \texttt{notation} declares the \emph{shape} of a symbol: its
fixed tokens, with an underscore at the place of each argument. Here the token \texttt{sum} is followed by
the variable, the range in round brackets and the body.
\marginnote{\texttt{binder}}Line~55 declares \texttt{sum} a binder: \texttt{sum i (a, b) T} binds \texttt{i} in \texttt{T}, as
$\sum_{i=a}^{b} T$ does. The shape ends with the body. For a binder, a number after the shape
may say how far the body reaches, here the~65 of line~54. It binds more tightly than \texttt{+} (60), so
\texttt{sum i (a, b) i + 1} is read as \texttt{(sum i (a, b) i) + 1}. Without the number, the body
would be one tight argument, as in \texttt{f x}. Only a binder reads such a number. For another
function symbol it is an error (Section~\ref{sec:grammar}). The \texttt{tex} line says how it is typeset in an exported \LaTeX{} document.
The \texttt{lean} line says how it is translated for Lean (Section~\ref{sec:theories}). Its meaning
is in the three rules, which use \texttt{sub} as the induction rule does: a sum over one index is
the body at that index, a sum up to \texttt{b + 1} adds the last term and an empty sum is
\texttt{0}. The \texttt{show} inside the proof states the induction step. The algebra of the
step is a lemma, \texttt{gauss-algebra}, proved in a file of its own that line~6 loads
(\repofileas{proofs/natural-numbers/gauss-lemmas.kurt}{gauss-lemmas.kurt}, Appendix~\ref{app:full}). The closing \texttt{qed} finds the
induction rule by itself (\repofile{proofs/natural-numbers/gauss.kurt}):

\playgroundlink{https://www.kurt-lang.org/\#file=proofs/natural-numbers/gauss.kurt\&line=3}
\begin{lstlisting}[firstnumber=3, basicstyle=\ttfamily\scriptsize]
load analysis  ; natural numbers, and sums `sum i (a, b) T` = T(a) + ... + T(b)  (*\lsp{loaded}*)

load gauss-lemmas  ; the algebra of the induction step, "gauss-algebra"  (*\lsp{loaded}*)
calc on

show (*\kc{1}{$\forall$}*) n (*\kc{2}{$\in$}*) Nat  ((sum x (0, n) x) = n * (n + 1) / 2)  (*\lsp{claim}*)
proof
    ; base case
    (sum x (0, 0) x) = 0 * (0 + 1) / 2            (*\lsp{by sum-one}*)
    ; induction step
    show (*\kc{1}{$\forall$}*) k (*\kc{2}{$\in$}*) Nat ((sum x (0, k) x) = k * (k + 1) / 2 (*\kc{2}{$\Rightarrow$}*) (sum x (0, k + 1) x) = (k + 1) * (k + 2) / 2)  (*\lsp{claim}*)
    proof
        let k (*\kc{2}{$\in$}*) Nat  (*\lsp{open local scope with (possibly constrained) new constants}*)
            assume (sum x (0, k) x) = k * (k + 1) / 2  (*\lsp{open block with assumption}*)
                k + 1 (*\kc{2}{$\in$}*) Nat                      (*\lsp{by nat-add(nat-one, let)}*)
                0 <= k + 1  ; "sum-last" needs `0 <= k + 1`  (*\lsp{by nat-nonneg(17)}*)
                (sum x (0, k + 1) x) = (k + 1) + (sum x (0, k) x)  ; by sum-last  (*\lsp{by sum-last(18)}*)
                    = (k + 1) + k * (k + 1) / 2  ; by the assumption  (*\lsp{by equal-elim(16, 19)}*)
                    = (k + 1) * (k + 2) / 2  ; by gauss-algebra  (*\lsp{by chain-trans-=/=(20, gauss-algebra)}*)
    ; by induction (natural.kurt)
qed                                               (*\lsp{by 15-21; by induction(13, 11)}*)
\end{lstlisting}

Lines 19--21 are a chain (Section~\ref{sec:numbers}). A \texttt{show} may stand inside the
proof of another one, as the induction step of line~13 does. Closing a block gives a fact, so a
line that ends several blocks at once can stand for several steps. The \texttt{qed} on line~23
ends four blocks: the \texttt{assume} block, the \texttt{let} block and the proofs of both
\texttt{show}s. It stands for four steps, in this order:
\begin{enumerate}[leftmargin=2em]
\item Closing the \texttt{assume} block of line~16 gives the implication from the assumption to line~21.
\item Closing the \texttt{let} block of line~15 gives that implication for every \texttt{k ∈ Nat}.
\item This proves the claim of the inner \texttt{show}, up to arithmetic, which \texttt{calc} computes.
\item The claim of the outer \texttt{show} follows by the rule \texttt{induction} of
\theoryfile{natural.kurt} from the base case of line~11 and the induction step of line~13.
\end{enumerate}
The comment after line~23 names only the last two steps, which prove the claims of the two
\texttt{show}s. The first two give facts that no line of the file states. On the command line,
Kurt prints them as lines of their own (\texttt{16-21 by impl-intro} and
\texttt{15-21 by forall-intro}). An editor shows all four.

\subsection{Checking the Idea of a Proof}
\label{sec:detail}

\marginnote{proof sketches}Two proofs so far have left facts to elsewhere. Euclid's proof in the
introduction states them with \texttt{use}, the Gauss proof above loads its lemma from a file of
its own. In this way a proof can give only its main idea. Kurt checks the argument that combines
the facts, step by step. The command \texttt{kurt -{}-foundation} lists the facts the proof
rests on. Which facts
are taken as given is the choice of the author: e.g., details that are not the point of the proof, or
results a textbook would cite. Each of them can be replaced by a proof of its own, but need not
be. For the checker, a fact taken as given is a fact like any other. Kurt makes sure that each
step uses the facts correctly.

Here are three proofs about sequences written this way (also in \repodir{proofs/analysis/}). The
file \theoryfile{sequences.kurt} introduces the statement \texttt{converges \$n \$L \$T}. It says that the sequence of the terms $T(n)$,
for the natural numbers $n$ going to infinity, converges to the limit $L$, written $T(n)
\xrightarrow{n\to\infty} L$. The symbol \texttt{converges} is a binder
like \texttt{sum}. It binds \texttt{\$n} in \texttt{\$T}, so \texttt{converges n 0 (1 / n)} says that $1/n$
tends to $0$. Unlike a sum, which is a number, \texttt{converges \$n \$L \$T} is a statement with true or false. Its
definition, the rule \texttt{converges-def}, says that the terms come close to
the limit from some index on: for every $\varepsilon > 0$ there is an $N$ with
$|T(n) - L| < \varepsilon$ for all natural numbers $n > N$.

\marginnote{\texttt{converges}, \texttt{lim}}A proof may also need the value of a limit, as a term to compute with. The
value $\lim_{n\to\infty} T(n)$ is written \mbox{\texttt{lim \$n ∈ Nat ∞ \$T}}. It is the limit of
\theoryfile{analysis.kurt} for $n$ going to $\infty$, under the condition $n \in \mathbb{N}$, so
that only the natural numbers count. The rule \texttt{converges-lim} gives
\mbox{\texttt{(lim \$n ∈ Nat ∞ \$T) = \$L}} from \mbox{\texttt{converges \$n \$L \$T}}. The
converse does not hold, since the limit has a value for every sequence, also for one without a
finite limit. So the following statements about limits use \texttt{converges}. A limit may also
be $\infty$ or $-\infty$, the two values of the extended reals $\overline{\mathbb{R}}$ (the sort
\texttt{ereal} of \theoryfile{sequences.kurt}). They are not of the sort \texttt{real} of the numbers, so \texttt{∞ + 1} is a type
error. The statement \mbox{\texttt{converges \$n ∞ \$T}} says that the terms grow beyond every
bound from some index on (\texttt{converges-infinity}). The first and the third proof load the
lemmas they use from the file \repofileas{proofs/analysis/sequence-lemmas.kurt}{sequence-lemmas.kurt}
(Appendix~\ref{app:full}), such as \mbox{\texttt{e > 0 ∧ m > 1 / e ⇒ abs(1 / m) < e}}. The green
comments in the proofs say what each step does. The listings leave out Kurt's reasons. The link
``open in the playground'' above each one shows them, with the proof checked in the browser. The sequence $1/n$ converges to~$0$, since the
Archimedean property gives a natural number \texttt{N} beyond $1/\varepsilon$:

\playgroundlink{https://www.kurt-lang.org/\#file=proofs/analysis/one-over-n.kurt}
\begin{lstlisting}[basicstyle=\ttfamily\scriptsize]
; the sequence 1/n tends to 0
load sequence-lemmas      ; the theory of sequences, and the lemma of this proof
calc on

; proved in sequence-lemmas.kurt: if m is beyond 1/(*\kc{1}{$\varepsilon$}*), then 1/m is below (*\kc{1}{$\varepsilon$}*) ("recip-small")

show converges n 0 (1 / n)
proof
    let (*\kc{1}{$\varepsilon$}*) > 0                                       ; for every (*\kc{1}{$\varepsilon$}*) > 0 ...
        pick N (*\kc{2}{$\in$}*) Nat (*\kc{2}{$\land$}*) N > 1 / (*\kc{1}{$\varepsilon$}*)                    ; ... Archimedes gives a natural number beyond 1/(*\kc{1}{$\varepsilon$}*)
            let m (*\kc{2}{$\in$}*) Nat
                assume m > N                        ; every m beyond N ...
                    m > 1 / (*\kc{1}{$\varepsilon$}*)                       ; ... is also beyond 1/(*\kc{1}{$\varepsilon$}*),
                    abs(1 / m) < (*\kc{1}{$\varepsilon$}*)                  ; so 1/m is below (*\kc{1}{$\varepsilon$}*)
                    abs(1 / m - 0) < (*\kc{1}{$\varepsilon$}*)              ; (the distance of 1/m to the limit 0)
            (*\kc{1}{$\exists$}*) K (*\kc{1}{$\forall$}*) m (*\kc{2}{$\in$}*) Nat (m > K  (*\kc{2}{$\Rightarrow$}*)  abs(1 / m - 0) < (*\kc{1}{$\varepsilon$}*))   ; N is the bound the definition asks for
qed

(lim n (*\kc{2}{$\in$}*) Nat (*\kc{2}{$\infty$}*) (1 / n)) = 0                         ; so the limit of 1/n is 0 ("converges-lim")
\end{lstlisting}

\noindent The sequence $0, 1, 2, \dots$ tends to $\infty$. For every bound \texttt{B}, the
Archimedean property gives a natural number \texttt{N} beyond \texttt{B}. Every later term is
then beyond \texttt{B} too. A sequence that tends to $\infty$ has no limit among the numbers
(\texttt{infinity-no-limit}), which the last line states:

\playgroundlink{https://www.kurt-lang.org/\#file=proofs/analysis/n-to-infinity.kurt}
\begin{lstlisting}[basicstyle=\ttfamily\scriptsize]
; the sequence 0, 1, 2, ... tends to (*\kc{2}{$\infty$}*) (so it has no limit among the numbers)
load sequences

show converges n (*\kc{2}{$\infty$}*) n
proof
    let B                                       ; for every bound B ...
        (*\kc{1}{$\exists$}*) N (*\kc{2}{$\in$}*) Nat (N > B)                       ; ... Archimedes gives a natural number N beyond B
        pick N (*\kc{2}{$\in$}*) Nat (*\kc{2}{$\land$}*) N > B
            let m (*\kc{2}{$\in$}*) Nat
                assume m > N                    ; every m beyond N ...
                    m > B                       ; ... is beyond B too
            (*\kc{1}{$\exists$}*) K (*\kc{1}{$\forall$}*) m (*\kc{2}{$\in$}*) Nat (m > K  (*\kc{2}{$\Rightarrow$}*)  m > B)     ; N is the index the definition asks for
qed

(*\kc{1}{$\forall$}*) L (*\kc{1}{\textlnot}*) converges n L n                           ; so it has no limit L ("infinity-no-limit")
\end{lstlisting}

\noindent The harmonic series $1 + 1/2 + 1/3 + \dots$ tends to $\infty$ as well. Doubling the
number of terms adds at least $1/2$, since each of the $m$ terms from $1/(m+1)$ to
$1/(2m)$ is at least $1/(2m)$. So $k$ doublings reach $k/2$, which the nested \texttt{show}
proves by induction on~$k$. For a bound \texttt{B}, some partial sum is beyond
\texttt{B}. The partial sums only grow, so every later one is beyond \texttt{B} too:

\playgroundlink{https://www.kurt-lang.org/\#file=proofs/analysis/harmonic-to-infinity.kurt}
\begin{lstlisting}[basicstyle=\ttfamily\scriptsize]
; the harmonic series 1 + 1/2 + 1/3 + ... tends to (*\kc{2}{$\infty$}*): doubling the number of terms adds at least 1/2,
; so k doublings reach k/2, which passes every bound, and the partial sums only grow
load sequence-lemmas      ; the theory of sequences, and the lemmas of this proof
calc on

; proved in sequence-lemmas.kurt: the m terms 1/(m+1), ..., 1/(2m) are each at least 1/(2m), so
; their sum is at least m * 1/(2m) = 1/2 ("harmonic-block"); the partial sums grow, every term is
; positive ("harmonic-grows"); two facts of arithmetic ("add-bounds", "halve")

show converges n (*\kc{2}{$\infty$}*) (sum i (1, n) (1 / i))
proof
    ; doubling k times: some partial sum is at least k/2 (by induction on k)
    show (*\kc{1}{$\forall$}*) k (*\kc{2}{$\in$}*) Nat (*\kc{1}{$\exists$}*) M (*\kc{2}{$\in$}*) Nat (M > 0 (*\kc{2}{$\land$}*) (sum i (1, M) (1 / i)) >= k / 2)
    proof
        1 / 1 >= 0 / 2                          ; (calc on)
        (sum i (1, 1) (1 / i)) >= 0 / 2         ; no doubling: one term, 1, is at least 0/2
        1 > 0
        (*\kc{1}{$\exists$}*) M (*\kc{2}{$\in$}*) Nat (M > 0 (*\kc{2}{$\land$}*) (sum i (1, M) (1 / i)) >= 0 / 2)   ; the case k = 0, with M = 1
        let k (*\kc{2}{$\in$}*) Nat
            assume (*\kc{1}{$\exists$}*) M (*\kc{2}{$\in$}*) Nat (M > 0 (*\kc{2}{$\land$}*) (sum i (1, M) (1 / i)) >= k / 2)   ; k doublings reach k/2
                pick M with M (*\kc{2}{$\in$}*) Nat (*\kc{2}{$\land$}*) M > 0 (*\kc{2}{$\land$}*) (sum i (1, M) (1 / i)) >= k / 2
                    2 * M (*\kc{2}{$\in$}*) Nat                 ; double the number of terms:
                    2 * M > 0
                    (sum i (1, 2 * M) (1 / i)) - (sum i (1, M) (1 / i)) >= 1 / 2   ; at least 1/2 more
                    (sum i (1, 2 * M) (1 / i)) >= k / 2 + 1 / 2   ; so 2M terms reach (k + 1)/2
                    2 (*\kc{2}{$\neq$}*) 0
                    (sum i (1, 2 * M) (1 / i)) >= (k + 1) / 2
                    (*\kc{1}{$\exists$}*) K (*\kc{2}{$\in$}*) Nat (K > 0 (*\kc{2}{$\land$}*) (sum i (1, K) (1 / i)) >= (k + 1) / 2)   ; the case k + 1
    let B                                       ; for every bound B ...
        pick k (*\kc{2}{$\in$}*) Nat (*\kc{2}{$\land$}*) k > 2 * B                ; ... take k doublings with k/2 beyond B
            pick N with N (*\kc{2}{$\in$}*) Nat (*\kc{2}{$\land$}*) N > 0 (*\kc{2}{$\land$}*) (sum i (1, N) (1 / i)) >= k / 2   ; N terms reach k/2
                k / 2 > B
                (sum i (1, N) (1 / i)) > B      ; the N-th partial sum is beyond B,
                let m (*\kc{2}{$\in$}*) Nat
                    assume m > N                ; and so is every later one
                        (sum i (1, m) (1 / i)) >= (sum i (1, N) (1 / i))
                        (sum i (1, m) (1 / i)) > B
                (*\kc{1}{$\exists$}*) K (*\kc{1}{$\forall$}*) m (*\kc{2}{$\in$}*) Nat (m > K  (*\kc{2}{$\Rightarrow$}*)  (sum i (1, m) (1 / i)) > B)   ; N is the index the definition asks for
qed
\end{lstlisting}

\noindent The estimate of the terms from $1/(m+1)$ to $1/(2m)$ is the lemma \texttt{harmonic-block},
proved in \repofileas{proofs/analysis/sequence-lemmas.kurt}{sequence-lemmas.kurt} with the other
lemmas of the three proofs. Here it is a single line. What the proof above shows in full is the
argument a textbook gives in words: the induction on the number of doublings and the choice of
\texttt{k} for the bound \texttt{B}.

\subsection{Algebraic Structures: Groups}

\marginnote{parametrized theories}As a larger example that also shows reusable, parametrized theories, consider groups.
\theoryfile{group.kurt} defines what it means for a set $G$ with an operation $\star$, an identity
$e$ and an inverse $\iota$ to form a group, with $\star$ and $\iota$ \emph{operator variables},
so that the same theory applies to $(\mathbb{Z}, +, 0, -)$ as well as to an abstract,
possibly non-abelian group. The theory has no axioms at all: \texttt{group} is a definition, a
conjunction of four defined parts (closure, associativity, identity, inverse). The parts ask
only for a \emph{left} identity and a \emph{left} inverse:

\playgroundlink{https://www.kurt-lang.org/\#file=theories/group.kurt\&line=30}
\begin{lstlisting}[firstnumber=30, basicstyle=\ttfamily\scriptsize]
notation group(_,_,_,_)
notation closed(_,_)
notation associative(_,_)
notation abelian(_,_)
notation identity(_,_,_)
notation inverse(_,_,_,_)
notation abeliangroup(_,_,_,_)
def closed($G, _(*\kc{1}{$\star$}*)_)  (*\kc{2}{$\Leftrightarrow$}*)  (*\kc{1}{$\forall$}*) $a (*\kc{2}{$\in$}*) $G (*\kc{1}{$\forall$}*) $b (*\kc{2}{$\in$}*) $G ($a (*\kc{1}{$\star$}*) $b (*\kc{2}{$\in$}*) $G)  "closed"  (*\lsp{defining}*)
def associative($G, _(*\kc{1}{$\star$}*)_)  (*\kc{2}{$\Leftrightarrow$}*)  (*\kc{1}{$\forall$}*) $a (*\kc{2}{$\in$}*) $G (*\kc{1}{$\forall$}*) $b (*\kc{2}{$\in$}*) $G (*\kc{1}{$\forall$}*) $c (*\kc{2}{$\in$}*) $G (($a (*\kc{1}{$\star$}*) $b) (*\kc{1}{$\star$}*) $c = $a (*\kc{1}{$\star$}*) ($b (*\kc{1}{$\star$}*) $c))  "associative"  (*\lsp{defining}*)
def abelian($G, _(*\kc{1}{$\star$}*)_)  (*\kc{2}{$\Leftrightarrow$}*)  (*\kc{1}{$\forall$}*) $a (*\kc{2}{$\in$}*) $G (*\kc{1}{$\forall$}*) $b (*\kc{2}{$\in$}*) $G ($a (*\kc{1}{$\star$}*) $b = $b (*\kc{1}{$\star$}*) $a)  "abelian"  (*\lsp{defining}*)
def identity($G, _(*\kc{1}{$\star$}*)_, $e)  (*\kc{2}{$\Leftrightarrow$}*)  $e (*\kc{2}{$\in$}*) $G (*\kc{2}{$\land$}*) ((*\kc{1}{$\forall$}*) $a (*\kc{2}{$\in$}*) $G ($e (*\kc{1}{$\star$}*) $a = $a))  "identity"  (*\lsp{defining}*)
def inverse($G, _(*\kc{1}{$\star$}*)_, $e, (*\kc{1}{$\iota$}*)_)  (*\kc{2}{$\Leftrightarrow$}*)  (*\kc{1}{$\forall$}*) $a (*\kc{2}{$\in$}*) $G ((*\kc{1}{$\iota$}*) $a (*\kc{2}{$\in$}*) $G (*\kc{2}{$\land$}*) ((*\kc{1}{$\iota$}*) $a) (*\kc{1}{$\star$}*) $a = $e)  "inverse"  (*\lsp{defining}*)
def group($G, _(*\kc{1}{$\star$}*)_, $e, (*\kc{1}{$\iota$}*)_)  (*\kc{2}{$\Leftrightarrow$}*)  closed($G, _(*\kc{1}{$\star$}*)_) (*\kc{2}{$\land$}*) associative($G, _(*\kc{1}{$\star$}*)_) (*\kc{2}{$\land$}*) identity($G, _(*\kc{1}{$\star$}*)_, $e) (*\kc{2}{$\land$}*) inverse($G, _(*\kc{1}{$\star$}*)_, $e, (*\kc{1}{$\iota$}*)_)  "group"  (*\lsp{defining}*)
\end{lstlisting}

Before these lines, \theoryfile{group.kurt} declares the two parameters. The operation \texttt{⋆}
is an infix operator, which gives it two arguments. The inverse \texttt{ι} is a function symbol
of one argument. \texttt{var} makes each a variable that stands for any operation of its shape.
In Kurt, an operator such as \texttt{⋆} or a function symbol such as \texttt{ι} can be a variable,
not only a name.
As an argument, an operator is written with a \texttt{\_} for each of its arguments, its holes:
\texttt{\_⋆\_} is the operation itself and \texttt{ι\_} the inverse. The holes tell a prefix operator from an infix one of the
same name: \texttt{group(Int, \_+\_, 0, -\_)} passes the addition and the negation of the
integers.

That $e$ is also a \emph{right} identity and $\iota$ also a \emph{right} inverse is not
assumed: it is a theorem, provable for every group from the four parts with only their left-handed
laws, the classical fact that one-sided group axioms suffice. The key lemma is that an element equal to its
own square is $e$. The green comments are the author's, part of \theoryfile{group.kurt}. They name
the law each step rests on. The gray reasons are Kurt's. They name the rule and the lines each
step actually uses:

\playgroundlink{https://www.kurt-lang.org/\#file=theories/group.kurt\&line=121}
\begin{lstlisting}[firstnumber=121, basicstyle=\ttfamily\scriptsize]
; the key lemma that gets the right-handed laws out of the left-handed axioms alone: an element
; that is its own square is the identity
show group($G, _(*\kc{1}{$\star$}*)_, $e, (*\kc{1}{$\iota$}*)_) (*\kc{2}{$\land$}*) $a (*\kc{2}{$\in$}*) $G (*\kc{2}{$\land$}*) $a (*\kc{1}{$\star$}*) $a = $a  (*\kc{2}{$\Rightarrow$}*)  $a = $e  "group-idempotent"  (*\lsp{claim}*)
proof
    assume group($G, _(*\kc{1}{$\star$}*)_, $e, (*\kc{1}{$\iota$}*)_) (*\kc{2}{$\land$}*) $a (*\kc{2}{$\in$}*) $G (*\kc{2}{$\land$}*) $a (*\kc{1}{$\star$}*) $a = $a  (*\lsp{open block with assumption}*)
        group($G, _(*\kc{1}{$\star$}*)_, $e, (*\kc{1}{$\iota$}*)_)                    (*\lsp{by 125b}*)
        $a (*\kc{2}{$\in$}*) $G                                  (*\lsp{by 125c}*)
        $a (*\kc{1}{$\star$}*) $a = $a                              (*\lsp{by 125a}*)
        (*\kc{1}{$\iota$}*) $a (*\kc{2}{$\in$}*) $G  ; by group-inverse-in         (*\lsp{by group-inverse-in(126, 127)}*)
        $a = $e (*\kc{1}{$\star$}*) $a  ; by group-left-identity    (*\lsp{by group-left-identity(126, 127)}*)
          = (((*\kc{1}{$\iota$}*) $a) (*\kc{1}{$\star$}*) $a) (*\kc{1}{$\star$}*) $a  ; by group-left-inverse  (*\lsp{by equal-elim(group-left-inverse(126, 127), 130)}*)
          = ((*\kc{1}{$\iota$}*) $a) (*\kc{1}{$\star$}*) ($a (*\kc{1}{$\star$}*) $a)  ; by group-associative  (*\lsp{by equal-elim(group-associative(126, 129, 127, 127), 131)}*)
          = ((*\kc{1}{$\iota$}*) $a) (*\kc{1}{$\star$}*) $a  ; the assumption         (*\lsp{by equal-elim(128, 132)}*)
          = $e  ; by group-left-inverse           (*\lsp{by chain-trans-=/=(133, group-left-inverse(126, 127))}*)
qed                                               (*\lsp{by 125-134}*)
\end{lstlisting}

Applying \texttt{group-idempotent} to $a \star (\iota\, a)$, which squares to itself by a
chain of associativity and the left-handed laws, yields the right inverse
(\texttt{group-right-inverse}). The right identity (\texttt{group-right-identity}) follows from
the right inverse the same way. Once \theoryfile{group.kurt} is loaded, both are available, with
their proofs, for every structure a proof later shows to be a group. A classical companion: the
identity is \emph{unique}. Any $f$ that behaves like $e$ as a left identity already is $e$:

\playgroundlink{https://www.kurt-lang.org/\#file=theories/group.kurt\&line=186}
\begin{lstlisting}[firstnumber=186, basicstyle=\ttfamily\scriptsize]
; the identity is unique: an `f` with `f (*\kc{1}{$\star$}*) a = a` for all `a` is `e`
show group($G, _(*\kc{1}{$\star$}*)_, $e, (*\kc{1}{$\iota$}*)_) (*\kc{2}{$\land$}*) $f (*\kc{2}{$\in$}*) $G (*\kc{2}{$\land$}*) ((*\kc{1}{$\forall$}*) $x (*\kc{2}{$\in$}*) $G ($f (*\kc{1}{$\star$}*) $x = $x))  (*\kc{2}{$\Rightarrow$}*)  $f = $e  "identity-unique"  (*\lsp{claim}*)
proof
    assume group($G, _(*\kc{1}{$\star$}*)_, $e, (*\kc{1}{$\iota$}*)_) (*\kc{2}{$\land$}*) $f (*\kc{2}{$\in$}*) $G (*\kc{2}{$\land$}*) ((*\kc{1}{$\forall$}*) $x (*\kc{2}{$\in$}*) $G ($f (*\kc{1}{$\star$}*) $x = $x))  (*\lsp{open block with assumption}*)
        group($G, _(*\kc{1}{$\star$}*)_, $e, (*\kc{1}{$\iota$}*)_)                    (*\lsp{by 189b}*)
        $f (*\kc{2}{$\in$}*) $G                                  (*\lsp{by 189c}*)
        $f (*\kc{1}{$\star$}*) $e = $f                              (*\lsp{by group-right-identity(190, 191)}*)
        $e (*\kc{2}{$\in$}*) $G  ; by group-identity-in          (*\lsp{by group-identity-in(190)}*)
        (*\kc{1}{$\forall$}*) $x (*\kc{2}{$\in$}*) $G ($f (*\kc{1}{$\star$}*) $x = $x)                 (*\lsp{by 189a}*)
        $f (*\kc{1}{$\star$}*) $e = $e                              (*\lsp{by forall-cond-elim(194, 193)}*)
        $f = $e                                   (*\lsp{by chain-trans-=/=(192, 195)}*)
qed                                               (*\lsp{by 189-196}*)
\end{lstlisting}

\noindent Kurt letters the conjuncts of a line (Section~\ref{sec:blocks}) in the order of its
normal form, which need not be the order in which they are written: \texttt{189b} is the first
conjunct of the assumption on line~189, \texttt{189a} the one written last.

\subsection{Linear Algebra from a Lecture}
\label{sec:linear-algebra}

The directory \repodir{proofs/mafi1/} collects some of the proofs
of an ongoing first-semester linear algebra course (``Mathematik f\"ur Informatik~1'' at TU Dortmund, winter term 2026/27),
taken from its slides. They are 14 files. The test suite checks each of them. So far they cover the distributivity of $\cap$
over $\cup$, the negation of quantifiers, groups, subspaces and the intersection of subspaces, the
span of two vectors, linear maps (kernel and injectivity, image and surjectivity, composition),
the inverse matrix and the fact that the matrix of row operations which the Gauss--Jordan
algorithm finds is the inverse, consequences of the product rule of determinants,
orthogonal vectors and matrices, eigenvalues, self-adjoint maps and the eigendecomposition
$A = P D P^{\mathsf T}$ from $D = P^{\mathsf T} A P$ (the step after the principal axis theorem). The rules of matrix algebra that the lecture uses without proof
(associativity, the inverse, the transpose, the product rule of determinants, that a one-sided
inverse is the inverse) are axioms of a helper file, \repofileas{proofs/mafi1/matrices.kurt}{matrices.kurt}. Not yet formalized are the theorems
that need $n$ vectors or sums over $n$ indices, such as those on bases and dimension or the Leibniz
formula of the determinant, since Kurt has no tuples of length $n$ yet. Neither are the principal
axis theorem and the Gauss--Jordan algorithm itself. As on the slides, \texttt{+}, \texttt{·}, \texttt{-} and \texttt{0} are the same
symbols for scalars and vectors. The memberships decide which axiom applies. Here is the beginning
of lecture~10, linear maps, with \texttt{V} and \texttt{W} vector spaces over a field \texttt{K}:

\playgroundlink{https://www.kurt-lang.org/\#file=proofs/mafi1/10-linear-maps.kurt\&line=12}
\begin{lstlisting}[firstnumber=12, basicstyle=\ttfamily\scriptsize]
; f: V (*\kc{2}{$\to$}*) W is linear
use x (*\kc{2}{$\in$}*) V  (*\kc{2}{$\Rightarrow$}*)  f(x) (*\kc{2}{$\in$}*) W  "f-map"                (*\lsp{without proof}*)
use x (*\kc{2}{$\in$}*) V (*\kc{2}{$\land$}*) y (*\kc{2}{$\in$}*) V  (*\kc{2}{$\Rightarrow$}*)  f(x + y) = f(x) + f(y)  "f-additive"  (*\lsp{without proof}*)
use a (*\kc{2}{$\in$}*) K (*\kc{2}{$\land$}*) x (*\kc{2}{$\in$}*) V  (*\kc{2}{$\Rightarrow$}*)  f(a (*\kc{1}{$\cdot$}*) x) = a (*\kc{1}{$\cdot$}*) f(x)  "f-homogeneous"  (*\lsp{without proof}*)

; g: W (*\kc{2}{$\to$}*) Y is linear
use x (*\kc{2}{$\in$}*) W  (*\kc{2}{$\Rightarrow$}*)  g(x) (*\kc{2}{$\in$}*) Y  "g-map"                (*\lsp{without proof}*)
use x (*\kc{2}{$\in$}*) W (*\kc{2}{$\land$}*) y (*\kc{2}{$\in$}*) W  (*\kc{2}{$\Rightarrow$}*)  g(x + y) = g(x) + g(y)  "g-additive"  (*\lsp{without proof}*)
use a (*\kc{2}{$\in$}*) K (*\kc{2}{$\land$}*) x (*\kc{2}{$\in$}*) W  (*\kc{2}{$\Rightarrow$}*)  g(a (*\kc{1}{$\cdot$}*) x) = a (*\kc{1}{$\cdot$}*) g(x)  "g-homogeneous"  (*\lsp{without proof}*)

; Lemma: f(x - y) = f(x) - f(y) and f(0) = 0, where x - y is x + (-y)
show x (*\kc{2}{$\in$}*) V (*\kc{2}{$\land$}*) y (*\kc{2}{$\in$}*) V  (*\kc{2}{$\Rightarrow$}*)  f(x + (- y)) = f(x) + (- f(y))  "f-minus"  (*\lsp{claim}*)
proof
    assume x (*\kc{2}{$\in$}*) V (*\kc{2}{$\land$}*) y (*\kc{2}{$\in$}*) V                       (*\lsp{open block with assumption}*)
        - y (*\kc{2}{$\in$}*) V                                  (*\lsp{by vector-minus-closed(25b, V-vectorspace)}*)
        - 1 (*\kc{2}{$\in$}*) K                                  (*\lsp{by minus-closed(one-in-field)}*)
        f(y) (*\kc{2}{$\in$}*) W                                 (*\lsp{by f-map(25b)}*)
        f(x + (- y)) = f(x) + f(- y)              (*\lsp{by f-additive(25a, 26)}*)
                     = f(x) + f((- 1) (*\kc{1}{$\cdot$}*) y)  (*\lsp{by equal-elim(minus-one-times-vector(25b, V-vectorspace), 29)}*)
                     = f(x) + (- 1) (*\kc{1}{$\cdot$}*) f(y)        (*\lsp{by equal-elim(f-homogeneous(27, 25b), 30)}*)
                     = f(x) + (- f(y))  (*\lsp{by equal-elim(minus-one-times-vector(28, W-vectorspace), 31)}*)
qed                                               (*\lsp{by 25-32}*)

show f(0) = 0  "f-zero"                           (*\lsp{claim}*)
proof
    0 (*\kc{2}{$\in$}*) V                                        (*\lsp{by zero-vector-in(V-vectorspace)}*)
    f(0) (*\kc{2}{$\in$}*) W                                     (*\lsp{by f-map(37)}*)
    f(0) = f(0 (*\kc{1}{$\cdot$}*) 0)  (*\lsp{by equal-elim(zero-times-vector(37, V-vectorspace), equal-intro)}*)
         = 0 (*\kc{1}{$\cdot$}*) f(0)                               (*\lsp{by equal-elim(f-homogeneous(zero-in-field, 37), 39)}*)
         = 0  ; 0 x = 0 in W  (*\lsp{by equal-elim(zero-times-vector(38, W-vectorspace), 40)}*)
qed                                               (*\lsp{by 41}*)
\end{lstlisting}

In the chain on lines 29--32, each step rewrites with a rule that has conditions, here the
memberships. As in the Ackermann example (Section~\ref{sec:numbers}), the reason names the rule
with the lines of its conditions. Line~30 rewrites \texttt{- y} into \texttt{(- 1) · y} with
the rule \texttt{minus-one-times-vector}, from \texttt{y ∈ V} and the fact that \texttt{V} is a
vector space. Kurt takes \texttt{y ∈ V} from the assumption of line~25 (\texttt{25b}, its
second conjunct). Such a membership needs no line of its own. The lemmas \texttt{f-minus} and \texttt{f-zero} are written as on the
slides. 
Most of these proofs were written by AI coding agents from the slides (Appendix~\ref{sec:built}).

\subsection{Classic Theorems}
\label{sec:classics}

This section shows how longer, well-known proofs look in Kurt. Seven classic theorems test the
theories and the language. Each is a file of \repodir{proofs/classics/} built on the standard
theories. The section shows the proof of Cantor's theorem, returns to the infinitely many primes
of the introduction and says briefly how the other five are done. The following table lists the
seven theorems that are so far in the repository:

\begin{center}\small
\begin{tabular}{llr}
\toprule
theorem & what it exercises & lines\\
\midrule
Cantor's theorem & set-builder notation, mappings, a diagonal argument & 51\\
infinitely many primes & well-ordering and induction in \texttt{Nat}, \texttt{calc} & 353\\
intermediate value theorem & suprema, continuity with $\varepsilon$-$\delta$ & 237\\
Knaster--Tarski (power set) & monotone mappings, intersections of families of sets & 99\\
Lagrange's theorem & groups as a \texttt{def}, cosets, finite sets (\theoryfile{finite.kurt}) & 680\\
preservation, simply typed $\lambda$-calculus & an embedded object language, de Bruijn indices & 423\\
Church--Rosser for the untyped $\lambda$-calculus & parallel reduction, inductive relations & 1408\\
\bottomrule
\end{tabular}
\end{center}

\emph{Cantor's theorem} says that no mapping $h$ from a set $A$ to its power set $\mathcal P(A)$
reaches every subset of $A$. The proof is by diagonalization. The diagonal set $D = \{x \in A \mid x \notin h(x)\}$,
\texttt{diag(A, h)} in the files, is introduced by a \texttt{def}. Two lemmas about
it are proved in a file that the proof loads (\repofileas{proofs/classics/cantor-lemmas.kurt}{cantor-lemmas.kurt},
Appendix~\ref{app:full}). The first says that $D$ is an element of $\mathcal P(A)$
(\texttt{diag-in-pow}). The second says that an $a \in A$ is in $D$ exactly if $a \notin h(a)$
(\texttt{diag-member}). The proof itself is the diagonal
argument: an $a$ with $h(a)=D$ would satisfy $a\in D\Leftrightarrow a\notin D$
(\repofile{proofs/classics/cantor.kurt}):

\playgroundlink{https://www.kurt-lang.org/\#file=proofs/classics/cantor.kurt\&line=5}
\begin{lstlisting}[firstnumber=5, basicstyle=\ttfamily\scriptsize]
load cantor-lemmas                                (*\lsp{loaded}*)
var A, h
set h
set h(_)

show h : A (*\kc{2}{$\to$}*) Pow(A)  (*\kc{2}{$\Rightarrow$}*)  (*\kc{1}{\textlnot}*) (*\kc{1}{$\forall$}*) B (*\kc{2}{$\in$}*) Pow(A) (*\kc{1}{$\exists$}*) a (*\kc{2}{$\in$}*) A (h(a) = B)  "cantor"  (*\lsp{claim}*)
proof
    assume h : A (*\kc{2}{$\to$}*) Pow(A)                        (*\lsp{open block with assumption}*)
        assume (*\kc{1}{$\forall$}*) B (*\kc{2}{$\in$}*) Pow(A) (*\kc{1}{$\exists$}*) a (*\kc{2}{$\in$}*) A (h(a) = B)  ; suppose every subset of A were some h(a)  (*\lsp{open block with assumption}*)
            diag(A, h) (*\kc{2}{$\in$}*) Pow(A)  ; the diagonal set is a subset of A,  (*\lsp{by diag-in-pow}*)
            (*\kc{1}{$\exists$}*) a (*\kc{2}{$\in$}*) A (h(a) = diag(A, h))  ; so it is h(a) for some a  (*\lsp{by forall-cond-elim(13, 14)}*)
            pick a with a (*\kc{2}{$\in$}*) A (*\kc{2}{$\land$}*) h(a) = diag(A, h)  (*\lsp{open local scope with new constant `a`, by 15}*)
                a (*\kc{2}{$\in$}*) diag(A, h)  (*\kc{2}{$\Leftrightarrow$}*)  (*\kc{1}{\textlnot}*)(a (*\kc{2}{$\in$}*) h(a))  ; a is in it exactly if a (*\kc{2}{$\notin$}*) h(a),  (*\lsp{by diag-member(16b)}*)
                a (*\kc{2}{$\in$}*) diag(A, h)  (*\kc{2}{$\Leftrightarrow$}*)  (*\kc{1}{\textlnot}*)(a (*\kc{2}{$\in$}*) diag(A, h))  ; that is, exactly if it is not in it  (*\lsp{by equal-elim(16a, 17)}*)
                false                             (*\lsp{by iff-not-self(18)}*)
qed                                               (*\lsp{by 12-19}*)
\end{lstlisting}

\emph{Infinitely many primes} is the proof of the introduction, with \texttt{load euclid-lemmas}
in place of its \texttt{use} lines (lines 4--8 in Section~\ref{sec:intro}). The proof is then 19 lines long. \repofileas{proofs/classics/euclid-lemmas.kurt}{euclid-lemmas.kurt} proves the
lemmas in 334 lines: first general ones (a divisor of a positive number is at most that number,
$k\mid n!$ for $1\le k\le n$), then the five the proof uses, among them that every number $\ge 2$
has a prime divisor, by well-ordering. Appendix~\ref{app:full} shows the five. The calculator
(\texttt{calc on}) computes the side steps with exact arithmetic. All other lines are one rule
each: a rule of the standard theories, a lemma proved earlier in the file or the definition of
``prime''.

The other five classic theorems are in the repository. In brief, the intermediate value theorem is
proved with the supremum of $\{x\in[a,b]\mid f(x)\le 0\}$. The completeness of the numbers and the
$\varepsilon$-$\delta$ definition of continuity are axioms of the theories it loads. The
Knaster--Tarski theorem for a monotone mapping $f$ on a power set takes the intersection of all
sets $S$ with $f(S)\subset S$ as the least fixed point. Lagrange's theorem, $|G|=[G:H]\cdot|H|$, is proved from the cosets,
which partition the group and are in bijection with the subgroup. It counts with
\theoryfile{finite.kurt}, where ``$A$ has $n$ elements'' is a relation, a bijection from
$\{0,\dots,n-1\}$ onto $A$. The size \texttt{size(A)} is a \texttt{def} with the description operator
\texttt{the} of \theoryfile{logic.kurt} (Section~\ref{sec:definitions}): the $n$ such that $A$ has $n$ elements. Preservation (subject reduction) for
the simply typed $\lambda$-calculus with de Bruijn indices is proved with the weakening and
substitution lemmas, which are proved by induction on the term. The calculus is defined in the file, since
the obvious induction over the named binder of \theoryfile{lambda.kurt} is unsound
(\repofile{doc/kurt-current-limits.md}). Church--Rosser for the untyped calculus is proved with
parallel reduction and Takahashi's complete development. The reflexive-transitive closures are
inductive relations, whose constructors and induction principles are axioms of the file.

\subsection{When a Step Fails}
\label{sec:example-failing}

\marginnote{error messages}Kurt does not do multi-hop search, so a line that
needs two rules fails. The message says which rule was close and what it was missing:

\playgroundlink{https://www.kurt-lang.org/\#proof=OyBhIHN0ZXAgdGhhdCBuZWVkcyB0d28gcnVsZXMgYXQgb25jZQpsb2FkIHByb3Bvc2l0aW9uYWwKdXNlIEEgaW1wbGllcyBCCnVzZSBCIGltcGxpZXMgQwp1c2UgQQpDCg}
\begin{lstlisting}
; a step that needs two rules at once
load propositional
use A implies B
use B implies C
use A
C
\end{lstlisting}

\noindent Kurt's message:

\begin{lstlisting}[commentstyle=\color{lsphint}, numbers=none]
(*File\ \textasciigrave{}10-missing-step.kurt\textasciigrave{},\ line\ 6:*)
(*C*)
(*\textasciicircum{}*)
(*ProofError:\ can\ not\ derive\ \textasciigrave{}C\textasciigrave{}*)
(*no\ one-step\ derivation\ was\ found;\ relevant\ rules\ with\ missing\ premises:*)
(*-\ \textasciigrave{}line\ 4\textasciigrave{}:\ missing\ \textasciigrave{}B\textasciigrave{}*)
\end{lstlisting}

The fix is the line \texttt{B} before \texttt{C}. Sometimes, Kurt finds a counterexample for wrong propositional claims, i.e., an assignment of truth values under which every fact holds
and the claim does not. Here the claim is the converse of an implication:

\playgroundlink{https://www.kurt-lang.org/\#proof=OyB0aGUgY29udmVyc2Ugb2YgYW4gaW1wbGljYXRpb24KbG9hZCBwcm9wb3NpdGlvbmFsCnNob3cgKEEgaW1wbGllcyBCKSBpbXBsaWVzIChCIGltcGxpZXMgQSkKcHJvb2YKICAgIGFzc3VtZSBBIGltcGxpZXMgQgogICAgICAgIGFzc3VtZSBCCiAgICAgICAgICAgIEEK}
\begin{lstlisting}
; the converse of an implication
load propositional
show (A implies B) implies (B implies A)
proof
    assume A implies B
        assume B
            A
\end{lstlisting}

\noindent Kurt's message:

\begin{lstlisting}[basicstyle=\ttfamily\scriptsize, commentstyle=\color{lsphint}, numbers=none]
(*File\ \textasciigrave{}11-counterexample.kurt\textasciigrave{},\ line\ 7:*)
(*\ \ \ \ \ \ \ \ \ \ \ \ A*)
(*\ \ \ \ \ \ \ \ \ \ \ \ \textasciicircum{}*)
(*ProofError:\ can\ not\ derive\ \textasciigrave{}A\textasciigrave{}*)
(*no\ one-step\ derivation\ was\ found;\ relevant\ rules\ with\ missing\ premises:*)
(*-\ \textasciigrave{}bottom-elim\textasciigrave{}\ (propositional.kurt:142):\ missing\ \textasciigrave{}false\textasciigrave{}*)
(*-\ \textasciigrave{}iff-true-elim\textasciigrave{}\ (propositional.kurt:125):\ missing\ \textasciigrave{}A\ iff\ true\textasciigrave{}*)
(*-\ \textasciigrave{}top-elim\textasciigrave{}\ (propositional.kurt:121):\ missing\ \textasciigrave{}true\ implies\ A\textasciigrave{}*)
(*a\ counterexample:\ with\ \textasciigrave{}A\textasciigrave{}\ false\ and\ \textasciigrave{}B\textasciigrave{}\ true,\ every\ fact\ holds\ but\ the\ claim\ doesn't\ --\ it\ does\ not*)
(*\ \ \ \ follow\ from\ these\ facts*)
\end{lstlisting}

\marginnote{sort errors}The sorts (Section~\ref{sec:sorts}) produce type errors that say what to do. A constant used
first as a set and then as a number is an error at the second use, which names the first and the
remedy:

\playgroundlink{https://www.kurt-lang.org/\#proof=OyBhIGNvbnN0YW50IGlzIGEgc2V0IGJ5IGl0cyBmaXJzdCBzb3J0ZWQgdXNlLCB0aGVuIHVzZWQgYXMgYSBudW1iZXIKbG9hZCBuYXR1cmFsCnVzZSBzIOKKgiBBCnMgKyAwID0gcwo}
\begin{lstlisting}
; a constant is a set by its first sorted use, then used as a number
load natural
use s (*\kc{2}{$\subset$}*) A
s + 0 = s
\end{lstlisting}

\noindent Kurt's message:

\begin{lstlisting}[basicstyle=\ttfamily\scriptsize, commentstyle=\color{lsphint}, numbers=none]
(*File\ \textasciigrave{}12-sort-error.kurt\textasciigrave{},\ line\ 4:*)
(*s\ +\ 0\ =\ s*)
(*\textasciicircum{}*)
(*TypeError:\ \textasciigrave{}s\textasciigrave{}\ has\ the\ sort\ \textasciigrave{}set\textasciigrave{}\ (inferred\ at\ line\ 3),\ but\ here\ it\ is\ used\ as\ \textasciigrave{}real\textasciigrave{}\ --\ the\ first\ sorted*)
(*\ \ \ \ use\ decides;\ to\ make\ it\ a\ \textasciigrave{}real\textasciigrave{},\ declare\ \textasciigrave{}real\ s\textasciigrave{}\ before\ that\ use*)
(*(the\ line\ was\ read\ as\ \textasciigrave{}(0\ +\ s)\ =\ s\textasciigrave{})*)
\end{lstlisting}

The last line of the message shows how Kurt read the line: in its normal form, in which the
arguments of the commutative \texttt{+} are put in a fixed order, so that \texttt{s + 0} appears as \texttt{0 + s}.
Other messages also say what to do. The tutorial has a lesson on diagnosing ``can not derive''
(\playfile{tutorial/16-diagnose-can-not-derive.kurt}) and one on common mistakes
(\playfile{tutorial/19-common-mistakes.kurt}).

\marginnote{\texttt{todo}}A step that does not work yet need not stop the proof. The line
\texttt{todo} admits the line after it without a reason. \texttt{todo F} admits the statement
\texttt{F}. The check goes on with the admitted line as a fact. A bare \texttt{todo} right before \texttt{qed}
leaves a whole proof open. This is how the exercises pose their questions
(Section~\ref{sec:teaching}). So a proof can be written top-down,
with its gaps filled one after the other. Here the missing step of the first example is admitted:

\playgroundlink{https://www.kurt-lang.org/\#proof=OyB0aGUgc3RlcCB0aGF0IGRvZXMgbm90IHdvcmsgeWV0LCBhZG1pdHRlZCBmb3Igbm93CmxvYWQgcHJvcG9zaXRpb25hbAp1c2UgQSBpbXBsaWVzIEIKdXNlIEIgaW1wbGllcyBDCnVzZSBBCnRvZG8gQwpub3Qgbm90IEMK}
\begin{lstlisting}
; the step that does not work yet, admitted for now
load propositional
use A implies B
use B implies C
use A
todo C
not not C
\end{lstlisting}

\noindent Kurt's output:

\playgroundlink{https://www.kurt-lang.org/\#proof=OyB0aGUgc3RlcCB0aGF0IGRvZXMgbm90IHdvcmsgeWV0LCBhZG1pdHRlZCBmb3Igbm93CmxvYWQgcHJvcG9zaXRpb25hbAp1c2UgQSBpbXBsaWVzIEIKdXNlIEIgaW1wbGllcyBDCnVzZSBBCnRvZG8gQwpub3Qgbm90IEMK}
\begin{lstlisting}[basicstyle=\ttfamily\scriptsize, commentstyle=\color{lsphint}, numbers=none]
This is Kurt, v0.14.1 (made by Stefan Harmeling, 2016-2026), 14764e12cfc6 (SHA-256 of kurt.py)
   2  load propositional                        ; loaded
      const A                                   ; added constant
      const B                                   ; added constant
      prop A 0                                  ; added statement places
      prop B 0                                  ; added statement places
   3  use A implies B                           ; without proof
      const C                                   ; added constant
      prop C 0                                  ; added statement places
   4  use B implies C                           ; without proof
   5  use A                                     ; without proof
   6  todo C                                    ; admitted, still to do
   7  not (not C)                               ; by not-not-intro(6 (todo))
Proof almost checked: 1 todo.
  20-todo.kurt:6 todo C
\end{lstlisting}

The file is then only almost checked. Kurt counts the open \texttt{todo}s and names their lines.
\texttt{kurt -{}-foundation} shows which results rest on one (Section~\ref{sec:audit}). An
unfinished proof thus never passes for a finished one.

\marginnote{\texttt{breakpoint}}A line \texttt{breakpoint} helps to find a missing step. At a
terminal, checking stops there and Kurt's shell continues with the state at that line: the open
blocks, the facts and what is still to be proved. Steps can be tried there. The one that works is
then written into the file. After an error, \texttt{kurt -i} likewise continues in the shell at the
failing line. Without a terminal, as in the playground, a \texttt{breakpoint} shows the state and
checking goes on.

\section{What Kind of Logic Is This?}
\label{sec:logic}

Kurt's logic is \emph{classical, order-sorted first-order logic with equality}, presented as natural
deduction with schematic rules. A model is an order-sorted structure in the sense of Goguen and
Meseguer~\cite{goguen1992osa}: every sort is a non-empty set, a subsort is a subset, every operator is a
total function on its sorts. A fact is true in a model if all its instances are. These are
sets of the metatheory, in which the models live, not the sets of Kurt's set theory
(Section~\ref{sec:sets}), which are objects of the sort \texttt{set} inside a model. The
soundness argument of the kernel (Section~\ref{sec:trust}, \repofile{doc/kurt-kernel.md} \S8) shows that every step it
accepts preserves truth in all such models. Kurt's search unifies first-order terms and checks
sorts separately, purely from the syntax. It looks for one step per line and does not combine steps as a resolution prover does.

On top of this core, Kurt adds a few features. Some of its design decisions are defaults that a file or
an option can change. Other features it leaves out on purpose. Each decision serves the aim stated in the introduction: proofs that
people can read and understand, whoever wrote them, with feedback for every line. A second principle
guides many of them, the principle of least surprise: a line should mean what it says. Its meaning depends
only on the declarations and facts it uses, not on settings that change somewhere else in the file. So a
symbol has no meaning by its name, only by its declarations. A sort, once given, never changes. A declaration that
holds for the whole file, such as \texttt{calc on} or \texttt{default}, is said once at the top level and is never
switched off, so a reader need not look for the last switch above a line. The three subsections below describe what Kurt adds, which defaults can be changed and
what Kurt leaves out. A reader who knows order-sorted logic can see there where Kurt departs from it and why. A longer version is Section~0.1 of the reference
(\repofile{doc/kurt-ref.md}).

\subsection{What Kurt Adds}
\label{sec:costs}

Table~\ref{tab:extensions} lists what Kurt adds to the order-sorted core, why it adds it and what
each addition costs.

{\footnotesize\setlength{\tabcolsep}{4pt}\renewcommand{\arraystretch}{1.12}
\begin{longtable}{@{}>{\raggedright\arraybackslash}p{0.15\linewidth}>{\raggedright\arraybackslash}p{0.33\linewidth}>{\raggedright\arraybackslash}p{0.23\linewidth}>{\raggedright\arraybackslash}p{0.23\linewidth}@{}}
\toprule
feature & what it is & why & cost \\
\midrule
\endhead
\bottomrule
\caption{What Kurt adds to the order-sorted first-order core, why it adds it and what it costs.}\label{tab:extensions}
\endlastfoot
Schematic variables
& A fact's free variables stand for all its instances. \texttt{\%A} ranges over formulas, \texttt{\$x}
over terms of a sort, the schema device of Hilbert-style systems.
& Modus ponens, induction and the rules of $\forall$ and $\exists$ are single lines of Kurt, not
meta-theorems.
& No model interprets \texttt{\%A}, so soundness is about instances. A schema stated with
\texttt{use} asserts all its instances: \texttt{use \%A} alone makes every statement provable.
Kurt warns about it.\\ \rowrule
Substitution in rules
& \texttt{sub \$x \$t \%A}, the capture-avoiding substitution, may occur in rule schemas.
& Induction, $\forall$-elimination and the equality rules are single lines of Kurt.
& Substitution is part of the kernel to trust.\\ \rowrule
Conditioned binders
& A binder may carry a condition \texttt{∀ (x > 0) P}, a list of variables and a binding power for its body. \texttt{forall-cond-def} turns \texttt{∀ (x > 0) P} into \texttt{∀ x (x > 0 ⇒ P)}.
& A rule reads as in a textbook (\texttt{∀ $\varepsilon$ > 0 ∃ $\delta$ > 0 \ldots}) and is one Kurt fact.
& Each binder's rules are axioms of its theory. The parser and the kernel must agree on the condition.\\ \rowrule
Equality modulo declared properties
& \texttt{flat} declares an operator associative, \texttt{sym} commutative. Kurt compares terms by
their normal forms, so \texttt{a + (b + c)} and \texttt{(c + a) + b} are the same term. A theory
may instead state these laws as rules. With \texttt{calc on}, the calculator computes with numerals
exactly.
& A step does not fail because of the brackets or the order of the arguments. With \texttt{calc on},
a comparison such as \texttt{2 + 3 < 6} needs no proof.
& The parser and the kernel share the normal forms. A wrong \texttt{flat} or \texttt{sym} is an
axiom that nothing checks. The kernel contains the calculator.\\ \rowrule
Sorts, with overloading on nested sorts
& Order-sorted. An operator may have several signatures on nested sorts, one a subsort of the other (\texttt{real + 0 1 2},
\texttt{complex + 0 1 2}). A symbol's sort is that of its first sorted use and final. A rule may bind
\texttt{\$\$x}, a term of any sort (Section~\ref{sec:sort-rules}).
& Type errors without proofs. A rule about a sort holds at its subsorts too. A rule of logic, with \texttt{\$\$x}, is written once for every sort (Section~\ref{sec:sorts}).
& Every symbol must get a sort. It keeps that sort. Overloading only on nested sorts.\\ \rowrule
Operator variables
& \texttt{var ⋆} stands for an operator. A definition with an operator parameter,
\texttt{group(G, \_⋆\_, e, ι\_)}, is a schema that unfolds into first-order formulas about the
operator passed in.
& Structures without namespaces and without type classes. Nothing here is higher-order.
& ``For every group'' is not a formula but a schema, instantiated at each use.\\ \rowrule
Total partial functions
& \texttt{a / 0} is some object. Some rules carry conditions (\texttt{b ≠ 0 ⇒ (a / b) * b = a}).
& No sort of the nonzero numbers, no hidden assumption.
& A rule applies only with its condition as a fact. With \texttt{calc on}, a condition about
numerals such as \texttt{2 ≠ 0} is computed.\\ \rowrule
Definitions
& \texttt{def} is a conservative extension, checked by its form (Section~\ref{sec:definitions}).
& A definition cannot make the theory inconsistent.
& A \texttt{def} cannot be recursive (Section~\ref{sec:left-out}).\\ \rowrule
Notation
& \texttt{inline} replaces a symbol by its right side while a line is read: \texttt{\$a > \$b} becomes \texttt{\$b < \$a}.
& \texttt{x > 0} and \texttt{0 < x} are one term. No step switches between them.
& An inlined symbol is gone from the stored facts and from Kurt's output.\\ \rowrule
Gaps
& \texttt{todo} admits a step or a fact. Every report lists it.
& A proof can be developed top-down. An unfinished proof cannot pass for a finished one.
& The file is only \emph{almost checked} until the last \texttt{todo} is gone.\\
\end{longtable}}

\noindent Each addition is described where a proof first needs it: the schematic variables in
Section~\ref{sec:names}, the substitution in Section~\ref{sec:subst}, the calculator in
Section~\ref{sec:numbers}, \texttt{todo} in Section~\ref{sec:example-failing}, \texttt{flat} and
\texttt{sym} in Section~\ref{sec:grammar}, \texttt{def} and \texttt{inline} in
Section~\ref{sec:definitions} and the sorts in Section~\ref{sec:sorts}.

\subsection{Defaults That Can Be Changed}
\label{sec:defaults}

Some of Kurt's choices are only defaults. A file or a command-line option changes them
(Table~\ref{tab:defaults}). This includes the standard theories, which are files.

{\footnotesize\setlength{\tabcolsep}{4pt}\renewcommand{\arraystretch}{1.12}
\begin{longtable}{@{}>{\raggedright\arraybackslash}p{0.22\linewidth}>{\raggedright\arraybackslash}p{0.38\linewidth}>{\raggedright\arraybackslash}p{0.34\linewidth}@{}}
\toprule
default & why & the alternative in Kurt \\
\midrule
\endhead
\bottomrule
\caption{Defaults that a file or an option changes.}\label{tab:defaults}
\endlastfoot
A new name is a constant, declared at its first use
& Fewer declarations. Each is printed, so a typo shows up.
& \texttt{-{}-strict} requires: every symbol must be declared before its first use.\\ \rowrule
No \texttt{calc on}: numbers are constants
& A proof of arithmetic from the axioms shows each step.
& \texttt{calc on}, for integers, decimals and fractions (Table~\ref{tab:extensions}).\\ \rowrule
A search budget per line (60 seconds)
& A line never hangs (Section~\ref{sec:cost}).
& \texttt{-{}-budget SECONDS}, or \texttt{0} for none.\\ \rowrule
The standard theories: the rules of logic, Zermelo-style sets (\theoryfile{set.kurt}), the numbers
& Ready for the mathematics of a first course. One kind of object: a number is a set, a function a set of pairs (Section~\ref{sec:hol}).
& Other theories in files of their own: another theory of sets (Kripke--Platek set theory KP$\omega$, say), other axioms for the numbers, even another logic as an object logic (Section~\ref{sec:core}). Only the core \theoryfile{minimal.kurt} is fixed.\\
\end{longtable}}
d
\noindent Two of these defaults are changed on the command line, with \texttt{-{}-strict} and
\texttt{-{}-budget}. They decide which files Kurt accepts, but not what an accepted step means: its
certificate is the same with them or without them. The other two are changed by a line of the file
itself, so a reader sees the change at the top of the proof.

\subsection{What Kurt Leaves Out}
\label{sec:left-out}

Kurt has no $\lambda$-terms, no types as terms and no quantification over types, no type
polymorphism and no dependent types, no inductive definitions, no choice operator and no
quantification over formulas or operators. Table~\ref{tab:left-out} says what takes their place, in the logic or in the standard theories.
Section~\ref{sec:hol} explains why Kurt is not higher-order.

{\footnotesize\setlength{\tabcolsep}{4pt}\renewcommand{\arraystretch}{1.12}
\begin{longtable}{@{}>{\raggedright\arraybackslash}p{0.22\linewidth}>{\raggedright\arraybackslash}p{0.38\linewidth}>{\raggedright\arraybackslash}p{0.34\linewidth}@{}}
\toprule
left out & why & what takes its place \\
\midrule
\endhead
\bottomrule
\caption{What Kurt leaves out and what takes its place.}\label{tab:left-out}
\endlastfoot
Higher-order logic
& Subsorts without coercions, membership without types, a search whose steps can be predicted (Section~\ref{sec:hol}).
& First-order logic with sets: quantifying over the subsets of a set is quantifying over its power set.
Higher-order logic itself is a theory of Kurt (Section~\ref{sec:hol-theory}).\\ \rowrule
$\lambda$-terms, functions as values of a type
& The logic stays first-order (Section~\ref{sec:hol}).
& Mappings of set theory, \texttt{f : A → B}, applied as \texttt{f(a)}.\\ \rowrule
Types as terms, polymorphism, dependent types
& Sorts are syntax: type errors without proofs.
& Sorts. A statement about every type is repeated for each one it is used at.\\ \rowrule
Formulas as terms, quantifying over formulas or operators
& Every step is a fact about objects.
& Schemas (\texttt{\%A}) and operator parameters (\texttt{group(G, \_⋆\_, e, ι\_)}).\\ \rowrule
Recursive and inductive definitions
& A \texttt{def} must be safe by its form. A recursive one is not: \texttt{liar ⇔ ¬liar} is a contradiction. Evaluating a recursion would put many steps into one line.
& \texttt{use} axioms for a recursive function, one step per unfolding. An induction rule per relation.\\ \rowrule
A choice operator
& A choice operator proves the axiom of choice, so every file that loads it would assume it. Kurt names a witness only inside one block, with \texttt{pick}. A description operator, \texttt{the}, names only an object that exists uniquely, so it assumes nothing (Section~\ref{sec:definitions}).
& \texttt{pick} (existential elimination), \texttt{use AC}.\\ \rowrule
Retracts, subsorts defined by a property
& A sort never comes from a proof (Section~\ref{sec:sorts}).
& Facts about membership, \texttt{x ∈ Nat}.\\ \rowrule
Tactics, proof terms, search over several steps
& Each line is one step a reader can follow.
& One rule per line. A lemma makes a longer argument one step (Section~\ref{sec:language}).\\ \rowrule
Namespaces
& One meaning per symbol.
& Theories as files. A file exports only its facts with a label. A label marked \texttt{local}
keeps its fact in the file. An operation is passed as an argument.\\
\end{longtable}}

\noindent Each replacement keeps every step first-order and visible in the proof. Some proofs
become longer this way. A statement about every type is repeated at each sort, a recursive function
needs an axiom per unfolding and an argument of several steps needs a lemma. Section~\ref{sec:hol-gain}
weighs this against what higher-order logic would give.

\section{The Language in More Detail}
\label{sec:language}

This section describes the language: when a line is accepted, what a step costs, the kinds of
symbols, how syntax is declared, theories and files, definitions and other logics.
A Kurt fact is a first-order formula whose free variables are schematic (a fact stands for all
its instances). A rule is such a fact, read as \emph{premise implies conclusion}. The
blocks are those rules of natural deduction that open a temporary assumption or a fresh name.
\texttt{assume} proves an implication, \texttt{let} a universal statement, \texttt{pick} uses an
existential statement and \texttt{case} splits a disjunction. The other rules, such as \texttt{and-elim},
are facts like any other. Two terms are the same
when they have the same normal form under the declared associativity, commutativity and
arithmetic. A short specification in the repository
(\repofile{doc/kurt-spec.md}) describes the logic.

\subsection{When Is a Line Accepted?}
\label{sec:accepted}

The facts in scope are the axioms (\texttt{use}, in the file or in a loaded theory), the admitted
facts (\texttt{todo}, Section~\ref{sec:example-failing}), the definitions (\texttt{def}), the lines
proved before and the assumptions of the open blocks. A line \texttt{G} is accepted if one of the
ways of Table~\ref{tab:accepted} applies to the facts in scope.

\begin{table}[H]
\centering\footnotesize\setlength{\tabcolsep}{4pt}\renewcommand{\arraystretch}{1.12}
\begin{tabular}{@{}>{\raggedright\arraybackslash}p{0.15\linewidth}>{\raggedright\arraybackslash}p{0.49\linewidth}>{\raggedright\arraybackslash}p{0.32\linewidth}@{}}
\toprule
way & the line \texttt{G} is accepted if & example \\
\midrule
truth & \texttt{G} is the constant \texttt{true} itself & \texttt{true} \\
instance & \texttt{G} is an instance of a fact, the fact with terms put in for its variables & \texttt{P(a)} from \texttt{P(\$x)} \\
modus ponens & a rule \texttt{P} $\Rightarrow$ \texttt{C} has values for its variables such that \texttt{C} becomes \texttt{G} and each conjunct of \texttt{P} an instance of a fact & \texttt{B} from \texttt{A} and \texttt{A implies B} \\
conjunction & \texttt{G} is a conjunction and each conjunct is accepted on its own, in one of these ways & \texttt{A and B} from \texttt{A} and \texttt{B} \\
cases & \texttt{G} is the common conclusion of the \texttt{case} blocks of a disjunction & \texttt{C} after a \texttt{case} block for \texttt{A} and one for \texttt{B}, each ending with \texttt{C} \\
calculation & with \texttt{calc on}, \texttt{G} is a comparison of numbers that holds when computed, or \texttt{G} computes to a fact & \texttt{2 + 3 = 5} \\
rewriting & \texttt{G} differs from a fact by rewriting with an equation, also with a rule with conditions, whose instance the reason names with the lines of its conditions (line~32 in Section~\ref{sec:linear-algebra}) & \texttt{P(b)} from \texttt{P(a)} and \texttt{a = b} \\
\bottomrule
\end{tabular}
\caption{The ways a line is accepted, with respect to the facts in scope.}
\label{tab:accepted}
\end{table}

\noindent A variable of \texttt{G} gets no value in the check. It stands for an arbitrary object, so a line
\texttt{P \$x} claims \texttt{P} of everything. \marginnote{one step per line}One rule is one hop. In the example of Section~\ref{sec:example-failing}, the line \texttt{C}
follows from \texttt{A}, \texttt{A implies B} and \texttt{B implies C} only by modus ponens twice,
so Kurt rejects it and reports the missing \texttt{B}. One step per line has two
reasons. First, a reader can follow the proof one line at a time. Second, Kurt can find the step
itself. The candidates for one step are few, while the candidates for a sequence of steps multiply
with each step, so a search over several steps would grow too fast and be hard to predict (Section~\ref{sec:cost}). That is why a
line needs no rule name and no tactic: the step is small enough to be found by Kurt.

\marginnote{lemmas}However, an argument of several steps can still be used as one, once it is a proven fact. A lemma with
variables, proved once in the file and optionally labeled, is a rule like any other. Every later use of
it is a single step, much as a function is written once and called in many places. Here the
lemma is modus ponens twice. With it, the rejected example works in one line:

\playgroundlink{https://www.kurt-lang.org/\#proof=bG9hZCBwcm9wb3NpdGlvbmFsCnZhciBYLCBZLCBaCnNob3cgWCBhbmQgKFggaW1wbGllcyBZKSBhbmQgKFkgaW1wbGllcyBaKSBpbXBsaWVzIFogICJpbXBsaWVzLXR3aWNlIgpwcm9vZgogICAgYXNzdW1lIFggYW5kIChYIGltcGxpZXMgWSkgYW5kIChZIGltcGxpZXMgWikKICAgICAgICBZCiAgICAgICAgWgpxZWQKCnVzZSBBIGltcGxpZXMgQgp1c2UgQiBpbXBsaWVzIEMKdXNlIEEKQwo}
\begin{lstlisting}
load propositional                                (*\lsp{loaded}*)
var X, Y, Z
show X and (X implies Y) and (Y implies Z) implies Z  "implies-twice"  (*\lsp{claim}*)
proof
    assume X and (X implies Y) and (Y implies Z)  (*\lsp{open block with assumption}*)
        Y                                         (*\lsp{by 5b(5a)}*)
        Z                                         (*\lsp{by 5c(6)}*)
qed                                               (*\lsp{by 5-7}*)

use A implies B                                   (*\lsp{without proof}*)
use B implies C                                   (*\lsp{without proof}*)
use A                                             (*\lsp{without proof}*)
C                                                 (*\lsp{by implies-twice(10, 11, 12)}*)
\end{lstlisting}

Inside the proof, \texttt{5a}, \texttt{5b} and \texttt{5c} are the three conjuncts of the
assumption on line~5. Line~13 is now accepted, \texttt{by implies-twice(10, 11, 12)}. The search
still takes one hop, but this hop applies the lemma, which stands for the two steps it proved. A
theory can provide such rules too. Since
\theoryfile{propositional.kurt} declares \texttt{chain iff implies} (Section~\ref{sec:grammar}), the
transitivity rule \texttt{chain-trans-implies/implies} is generated. With it, \texttt{A implies C} is one step from \texttt{A implies B}
and \texttt{B implies C}. The line \texttt{C} still takes two steps with this rule: first
\texttt{A implies C}, then \texttt{C} by modus ponens.

A line is accepted when the search has found a step and the kernel has checked it
(Section~\ref{sec:trust}). Then it follows from the facts. A line is rejected when the search finds no step. Such a line need
not be wrong. The search looks for one step within a budget and a few limits, such as the number
of partial rewrites (Section~\ref{sec:cost}). When the search stops at one of them, it has not
shown that no step exists. The error message therefore says ``no one-step derivation was found''.
Only a counterexample (Section~\ref{sec:example-failing}) shows that a line does not follow at
all. In practice an intermediate line usually helps, since it splits the step into two smaller ones.

\subsection{What a Step Costs}
\label{sec:cost}

One hop keeps the search for a line bounded. Kurt tries the facts first. Then it tries the rules
whose conclusion can match the claim, searching the facts for the premises of each. The time a
line takes therefore depends on how many rules could conclude the claim, times the size of the
theory in which their premises are sought. It does not depend on how many steps the claim would
need, since only one is ever searched for.

Within one hop the search can still grow quickly, for four reasons:
\begin{enumerate}[leftmargin=2em]
\item \emph{Matching modulo associativity and commutativity.} \theoryfile{propositional.kurt} declares
\texttt{∨} \texttt{flat} (associative) and \texttt{sym} (commutative). Both are built into the
normal form of terms (Section~\ref{sec:grammar}). So a pattern matches a disjunction in every way of splitting its alternatives into
groups. The pattern \texttt{\%A ∨ \%B} fits \texttt{A1 ∨ A2 ∨ A3} in six ways, for instance
\texttt{\%A := A1 ∨ A3} with \texttt{\%B := A2}. For a disjunction of $n$ alternatives, the
pattern \texttt{\%A ∨ \%B ∨ \%C ∨ \%E} of disjunction elimination for four cases has about $4^n$
ways. Each is followed by a search for the premises of the rule.
\item \emph{Rules with a schematic conclusion.} The conclusion of a rule like equality elimination
is \texttt{sub \$x \$b \%A}. To match it, Kurt tries a hole at every subterm of the claim
(second-order matching). A lemma with the conclusion \texttt{\$a = \$b} fits every equation. Such
rules apply to almost every line.
\item \emph{Conjunctive premises.} The premises of a rule are sought one after another. Each
is sought among all facts, with the values found so far. Many candidates for each premise multiply.
\item \emph{Rewriting.} A step by an equation may rewrite at any place of a term, with several
equations at once.
\end{enumerate}

The checker counters this in the ways of Table~\ref{tab:speed}. Most of them only skip work whose
outcome is known in advance. None of them can make Kurt accept a wrong step, since every step the
search finds is checked again by the kernel. \marginnote{search budget}The last one, a budget per
line, makes sure that a line never hangs.

\begin{table}[H]
\centering\footnotesize\setlength{\tabcolsep}{4pt}\renewcommand{\arraystretch}{1.12}
\begin{tabular}{@{}>{\raggedright\arraybackslash}p{0.2\linewidth}>{\raggedright\arraybackslash}p{0.76\linewidth}@{}}
\toprule
measure & what it does \\
\midrule
an index & The facts of each block are indexed by the operator at their top. A fact that is a single constant is indexed by that constant. A premise is tried only against its bucket and against the facts with a variable at the top. \\
cheap refutation before unification & A quick test rules out pairs of terms that cannot unify, for instance two different constant operators at the top, or two rigid \texttt{flat} terms with different numbers of arguments. A conclusion that cannot match the claim is skipped before its premises are sought. \\
hopeless groupings & Before trying the groupings of a disjunction, Kurt looks at the facts that could supply the premises. If the alternatives cannot be covered by as many groups as the rule has (a small dynamic program), no grouping is tried. \\
places a rewrite cannot change & A variable, the ellipsis \texttt{...} of \texttt{\{a, ..., c\}}, or a numeral where the claim has a numeral of another value is never rewritten (that would need a fact such as \texttt{2 = 5}). Of the partly rewritten forms of a line, only a few are searched further. \\
caches & Questions asked many times per line (is this symbol \texttt{const}, \texttt{var}, \texttt{flat}, \texttt{sym}?) are answered once per block until a declaration changes the answer. \\
certificates & When a file is checked again, each step first tries its stored certificate (Section~\ref{sec:trust}). Only where that fails does the search run. \\
a budget & A line gets a fixed amount of search (60 seconds on the command line, 30 in the editors). A line whose budget runs out is reported as neither proved nor refuted. The message suggests a larger budget. \\
\bottomrule
\end{tabular}
\caption{How the checker keeps the search small.}
\label{tab:speed}
\end{table}

With these, the lessons and most proof files check in a second or two. The larger theories need
several seconds. The search is fast enough for this use but not fast. Checking nine representative
files from scratch, six theories and three proofs with about 2\,600 lines together, takes about 30
seconds on two cores of a cluster node (\repofile{scripts/bench.py}), a little more than 10
milliseconds per line. With their certificates, loading a theory such as \theoryfile{field.kurt} or
\theoryfile{vectorspace.kurt} takes about half a second.

\subsection{Constants, Free and Bound Variables}
\label{sec:symbols}

Every symbol occurrence in a formula is a \emph{constant} (declared by
its first use, or with \texttt{const}), a \emph{free variable} (\texttt{\$x} for a term, \texttt{\%A} for a formula,
or a name declared with \texttt{var}), or a \emph{bound variable} of a quantifier or another
binder. The free variables of a fact are \emph{schematic}: the fact stands for each of its instances,
and each use renames its free variables afresh. Inside an \texttt{assume}
block whose assumption has free variables, as \texttt{assume \$x > 0}, these variables are
\emph{fixed}: one arbitrary object for the whole block, so that closing the block gives a schema
again (\texttt{\$x > 0 ⇒ \ldots}). This has the effect of \texttt{let x} followed by \texttt{assume x > 0},
in one block, with a schema instead of a $\forall$-statement as the result. \texttt{let x} makes \texttt{x} a constant of its block and
closing it quantifies over it. \texttt{pick c with P(c)} needs the existential
statement \texttt{∃ c P(c)}, as a fact or in one step. It introduces a witness \texttt{c} with the fact
\texttt{P(c)}. The witness \texttt{c} must not occur in what the block concludes.

When a rule is used, its free variables get values. Kurt refuses a value that contains a variable
which is bound where the free variable occurs, since the binder would capture it. Such a
capture is the classic source of unsound substitutions. Two exceptions make the rules about binders possible:
\begin{enumerate}[leftmargin=1.5em]
\item A formula variable may contain the bound variable if each of its occurrences stands in the
scope of that variable, inside its binder or under a \texttt{sub} for it. In \texttt{(∀ \$\$x \%A) ⇒ sub \$\$x \$a \%A},
the formula \texttt{\%A} speaks about \texttt{\$\$x}, a bound variable of any sort (the doubled
\texttt{\$} makes the rule one for every sort, Section~\ref{sec:sort-rules}).
\item A term variable of a postulated rule (\texttt{use}, \texttt{def}, \texttt{todo}) may contain it
where the rule uses the term only as the body of a binder over
that variable or under a \texttt{sub} for it. An example is \texttt{\$T} in \texttt{sub \$v \$a \$T} of
\theoryfile{derivative.kurt}, a term in the variable \texttt{\$v}. A proved fact has no such term variables.
\end{enumerate}
Kurt needs
neither a declaration of dependence, as a higher-order variable \texttt{P x} in
Isabelle~\cite{paulson1989}, nor a distinct-variable condition as in
Metamath~\cite{megill2019metamath}: the form of the rule decides. The
kernel checks this again.

\subsection{Declaring Syntax and Symbols}
\label{sec:grammar}

Kurt's parser is a Pratt parser~\cite{pratt1973} whose table is filled at run time from
declarations in Kurt source. The declarations fall into four groups (Table~\ref{tab:syntax}): one keyword says how a
symbol is \emph{written}, a few say what it \emph{means}, a few say how it is \emph{read or translated}, and the rest
\emph{ask} what is declared.

\marginnote{\texttt{notation}}\emph{How a symbol is written.} \texttt{notation} declares a symbol by its \emph{shape}: the
symbol with a hole \texttt{\_} for each argument, written without spaces, followed by a binding power for each hole
at an end of the shape. \texttt{notation \_+\_ 60 60} declares an infix operator (\texttt{a + b}), \texttt{notation -\_
72} a prefix one, \texttt{notation \_! 82} a postfix one and \texttt{notation \{\_\}} a pair of brackets, whose hole is
enclosed and needs no power. A shape with two or more fixed tokens is a mixfix symbol (next paragraph). The shape of a function
symbol shows how it takes its arguments. With \texttt{notation f\_\_}, we can write \texttt{f a b} for a function with two arguments. With
\texttt{notation g(\_,\_)}, \texttt{g(a, b)} has one argument, the pair \texttt{(a, b)}. For an infix shape, a left power larger than the right one makes the operator right
associative. Otherwise it is left associative. One token may have a prefix and an infix shape, \texttt{-\_} and
\texttt{\_-\_}, two symbols with laws of their own. \texttt{infix + 60 60}, \texttt{prefix - 72}, \texttt{postfix ! 82},
\texttt{brackets [ ]} and \texttt{arity f 2} are short forms that take the token only.

\marginnote{mixfix}A \emph{mixfix} symbol is written around its arguments. Its \texttt{notation} is a shape
with fixed tokens between the holes.
\theoryfile{set.kurt} declares \texttt{notation \_:\_→\_ 25 25}, which is used as \texttt{f : A → B}. A hole
between two fixed tokens is read up to the next fixed token, as the inside of brackets, so it needs no binding power.
The two numbers are the binding powers of the holes at the two ends, as for an infix operator.
Infix, prefix and postfix operators and brackets are the special cases with one fixed token or with two
around one hole. The colon and the
arrow are parts of the shape, not symbols of their own. So a lone \texttt{A → B} or \texttt{f : A} is an error,
while the alias \texttt{to} of the arrow allows \texttt{f : A to B}. An
\texttt{inline} declaration of \theoryfile{set.kurt} (Section~\ref{sec:definitions}) reads \texttt{f : A → B} as \texttt{f ∈ map A B}, the
statement that \texttt{f} is one of the mappings from \texttt{A} to \texttt{B}.

\emph{What a symbol means.} \texttt{binder} makes the first argument of a function symbol or of a mixfix shape such as
the set-builder \texttt{\{\_|\_\}} bind a variable (below),
\texttt{nested} lets it bind a list of variables, each with its own condition if any (\texttt{∀ x > 0, y P} is \texttt{∀ x > 0 ∀ y P}), \texttt{flat} and \texttt{sym} make an operator associative and
commutative, \texttt{chain} lets relations chain, \texttt{alias} gives a second name, \texttt{const} and \texttt{var}
say whether a symbol is fixed, \texttt{prop} and the sorts give its signature, and \texttt{builtin} gives it a role in
the engine. A declaration about an operator names it by its shape, since a token may be two operators:
\texttt{prop \_<\_ 0}, \texttt{builtin -\_ negate}. So the power of a binder's body is part of its notation.
\texttt{binder} only adds the meaning: \theoryfile{analysis.kurt} declares \texttt{notation sum\_(\_,\_)\_ 65} and then
\texttt{binder sum}.

\marginnote{\texttt{inline}, \texttt{tex}, \texttt{lean}}\emph{How a symbol is read and translated.} \texttt{inline} rewrites a symbol while reading
(Section~\ref{sec:definitions}), \texttt{tex} and \texttt{lean} say how it is written in an exported \LaTeX{} document and in
Lean.

\emph{Asking.} A keyword alone lists what it declared. Each line is written as it would be declared (\texttt{notation}
alone lists every notation). \texttt{syntax X} shows how \texttt{X} is read. \texttt{theory X} shows every fact in which it
occurs, \texttt{info X} shows both. \texttt{help KEYWORD} explains a keyword with examples.

A keyword may introduce several declarations at once, separated by commas. Each has its own arguments:
\texttt{const c, d} declares two constants and \texttt{notation \_++\_ 50 50, \_**\_ 70 70} declares two operators (as
\texttt{load logic, equality} loads two files).

\marginnote{long lines}A statement continues on the next line in two cases. First, a line that ends
where the statement cannot be complete, after an operator or inside an open bracket, continues on the
next one, whatever its indentation. So \texttt{use A and} followed by \texttt{B} is one statement.
Second, an indented line that starts with a relation continues a chain (Section~\ref{sec:numbers}).

\begin{table}[t]
\centering\small
\begin{tabular}{@{}p{0.2\linewidth}p{0.36\linewidth}p{0.36\linewidth}@{}}
\toprule
group & keywords & example \\ \midrule
written & \texttt{notation}; short forms \texttt{infix}, \texttt{prefix}, \texttt{postfix}, \texttt{brackets}, \texttt{arity}
& \texttt{notation \_+\_ 60 60}, \texttt{notation f\_\_}, \texttt{notation \_:\_→\_ 25 25}, \texttt{notation sum\_(\_,\_)\_ 65} \\
means & \texttt{binder}, \texttt{nested}, \texttt{flat}, \texttt{sym}, \texttt{chain}, \texttt{alias}, \texttt{const}, \texttt{var}, \texttt{prop}, \texttt{sort} and the sort names, \texttt{builtin}
& \texttt{binder sum}, \texttt{flat +}, \texttt{chain = <= <}, \texttt{prop \_<\_ 0}, \texttt{real \_+\_ 0 1 2} \\
read, translated & \texttt{inline}, \texttt{tex}, \texttt{lean}
& \texttt{inline \$a > \$b iff \$b < \$a}, \texttt{tex \_/\_ \textbackslash frac\{\$1\}\{\$2\}} \\
asked & a keyword alone, \texttt{syntax}, \texttt{theory}, \texttt{info}, \texttt{help}, \texttt{parse}
& \texttt{syntax -} (both shapes), \texttt{syntax \_-\_}, \texttt{theory sum} \\
\bottomrule
\end{tabular}
\caption{The declarations of the syntax and of the symbols.}
\label{tab:syntax}
\end{table}

Even the most basic syntax is declared this way. The core, \theoryfile{minimal.kurt}, declares grouping,
tuples, application, \texttt{true}, \texttt{implies}, \texttt{and} and \texttt{sub}. Kurt reads it when it
starts. It is the only file that no proof can load or change. Here it is without the lines that hold
only a comment:

\playgroundlink{https://www.kurt-lang.org/\#file=theories/minimal.kurt}
\begin{lstlisting}[numbers=none, basicstyle=\ttfamily\scriptsize]
(*\makebox[0pt][r]{\tiny\color{gray}9\hspace{8pt}}*)notation (_)                       ; for grouping during parsing
(*\makebox[0pt][r]{\tiny\color{gray}10\hspace{8pt}}*)notation "_,_" 5 4                 ; for lists and tuples: `a, b, c` is one list, `(a, b, c)` the triple,
                                   ; `(a, (b, c))` a pair
(*\makebox[0pt][r]{\tiny\color{gray}12\hspace{8pt}}*)const    ","                       ; the fixed tuple/list constructor
(*\makebox[0pt][r]{\tiny\color{gray}13\hspace{8pt}}*)notation "_ _" 90 90               ; space for function applications, binds most tightly
(*\makebox[0pt][r]{\tiny\color{gray}17\hspace{8pt}}*)const true                         ; declare constant symbol
(*\makebox[0pt][r]{\tiny\color{gray}18\hspace{8pt}}*)prop  true                         ; `true` is a statement
(*\makebox[0pt][r]{\tiny\color{gray}19\hspace{8pt}}*)notation _implies_ 13 12           ; logical implies, right associative (since 13>12)
(*\makebox[0pt][r]{\tiny\color{gray}20\hspace{8pt}}*)notation _and_ 16 16               ; and operator
(*\makebox[0pt][r]{\tiny\color{gray}21\hspace{8pt}}*)prop _implies_ 0 1 2, _and_ 0 1 2  ; both take and give statements
(*\makebox[0pt][r]{\tiny\color{gray}22\hspace{8pt}}*)const implies, and                 ; both are constants
(*\makebox[0pt][r]{\tiny\color{gray}23\hspace{8pt}}*)flat  and                          ; conjunctions need no nesting
(*\makebox[0pt][r]{\tiny\color{gray}24\hspace{8pt}}*)sym   and                          ; `A and B` is the same as `B and A`
(*\makebox[0pt][r]{\tiny\color{gray}67\hspace{8pt}}*)notation sub___                    ; operator for substitutions
(*\makebox[0pt][r]{\tiny\color{gray}68\hspace{8pt}}*)binder sub                         ; first arg must be a variable that is bound
\end{lstlisting}

The omitted comment lines list the few rules that
\repofileas{src/kurt/kurt.py}{kurt.py} implements itself: \texttt{true}, modus ponens, the introduction of \texttt{and},
what closing a block means (an \texttt{assume} block gives an implication, a \texttt{let}
block a universal statement) and the calculator (with \texttt{calc on}). Some declarations
generate rules too, such as the transitivity rules of \texttt{chain} below. Everything else is declared in theory files, which a user can
change or replace. The standard theories declare negation, \texttt{false} and the excluded middle
in \theoryfile{propositional.kurt}, the quantifiers in \theoryfile{logic.kurt}. Here is the
syntax part of \theoryfile{propositional.kurt}:

\playgroundlink{https://www.kurt-lang.org/\#file=theories/propositional.kurt\&line=25}
\begin{lstlisting}[firstnumber=25, basicstyle=\ttfamily\scriptsize]
;; syntax
notation not_ 18         ; logical not
notation _or_ 14 14      ; logical or
notation _invimplies_ 13 12 ; logical implies backwards, right associative (since 13>12)
notation _iff_ 10 10     ; logical if-and-only-if
prop not_ 0 1            ; `not` and its argument are statements
prop _or_ 0 1 2          ; `or` and its arguments are statements
prop _invimplies_ 0 1 2  ; `invimplies` and its arguments are statements
prop _iff_ 0 1 2         ; `iff` and its arguments are statements
prop   false             ; `false` is a statement
; the meaning the engine gives these symbols (and nothing has it by its name alone): an `iff`
; fact is used as two implications, `case` splits an `or`, an `assume` block whose last line is
; `false` also gives `not` of its assumption, and `def` may define with `iff`
builtin _iff_ equivalence, _or_ disjunction, not_ negation, false falsum

flat   or
sym    or
sym    iff

chain  iff implies       ; implies left-to-right
chain  iff invimplies    ; implies right-to-left

alias  (*\kc{1}{\textlnot}*) not
alias  (*\kc{2}{$\lor$}*) or
alias  (*\kc{2}{$\bot$}*) false
alias  contradiction false
alias  (*\kc{2}{$\Leftrightarrow$}*) iff
alias  (*\kc{2}{$\Leftarrow$}*) invimplies
\end{lstlisting}

\marginnote{\texttt{prop}}\texttt{prop} declares which places of a symbol are statements, place~0 being its value and
1, 2, \ldots\ its arguments: \texttt{prop \_or\_ 0 1 2} makes \texttt{A or B} a statement about two
statements, \texttt{prop false} (short for \texttt{prop false 0}) a statement without arguments.
\texttt{invimplies} is the implication written backwards (\texttt{A invimplies B} says
\texttt{B implies A}).

\marginnote{\texttt{flat}, \texttt{sym}}The other declarations of the listing are claims rather than syntax. \texttt{flat} (associativity) and \texttt{sym}
(commutativity) are built into the normal form in which every term is stored and compared, so
\texttt{a or (b or c)} and \texttt{(c or b) or a} are the same term. \marginnote{\texttt{chain}}\texttt{chain}
declares relations that combine by transitivity and generates the transitivity axioms for every
ordered pair. \theoryfile{equality.kurt} declares \texttt{chain =}. The file \theoryfile{number.kurt} declares \texttt{chain = <= <} and \texttt{chain = >= >}, so that \texttt{a = b} and
\texttt{b < c} give \texttt{a < c}. The resulting relation is the one listed later in the \texttt{chain} declaration. These rules make the
continuation lines of the Gauss proof work. In the listing, \texttt{chain iff implies} and
\texttt{chain iff invimplies} let a chain of equivalences and implications in one direction give an implication.

\marginnote{\texttt{builtin}}\texttt{builtin} gives a symbol a role in the engine. In the listing, it says that an \texttt{iff} fact is used as two implications,
that \texttt{case} splits an \texttt{or} and that an \texttt{assume} block ending in \texttt{false}
also proves \texttt{not} of its assumption. No symbol has a meaning by its name, only by such a declaration. Since these roles change
what Kurt derives without being listed as axioms, only a \emph{trusted} theory may assign them: one that comes with Kurt, or one
in a directory given on the command line with \texttt{-p}. So a user can write such a theory
and name it as trusted when calling Kurt (Section~\ref{sec:files}).

\marginnote{\texttt{alias}}\texttt{alias} lets one symbol be written in several ways. The symbol is declared once, under one
spelling. It may have as many aliases as wanted (\texttt{false} can
also be written \texttt{⊥} or \texttt{contradiction}). The new spelling comes first:
\texttt{alias ¬ not} lets \texttt{¬} stand for \texttt{not}. The standard
theories mostly declare a symbol with an ASCII word (\texttt{union}, \texttt{subset},
\texttt{neq}, \texttt{times}, \texttt{box}, ...) and give the mathematical sign
(\texttt{∪}, \texttt{⊂}, \texttt{≠}, \texttt{·}, \texttt{□}) as an alias. A
proof may use either. Kurt keeps the spelling of each symbol (\texttt{∪} stays \texttt{∪},
\texttt{union} stays \texttt{union}), also in the certificates, so a proof in Unicode and the same proof in ASCII check the same
and neither is rewritten into the other.

\marginnote{inferred declarations}Kurt infers declarations and prints them (Section~\ref{sec:first-proof}, Table~\ref{tab:defaults}). Besides
constants and sorts, it infers statement places: after \texttt{notation \_xor\_ 14 14}, a line \texttt{A xor B}
with statements \texttt{A} and \texttt{B} prints \texttt{prop \_xor\_ 0 1 2}. A later declaration can not
change what was inferred this way.

\marginnote{where to look}The standard theories in \repofile{src/kurt/theories/} use the declarations of this
section, so they show each of them at work. For a single symbol, \texttt{syntax X} shows how it is read
and \texttt{info X} also lists the facts about it, with no need to search the files.

\subsection{Theories and Files}
\label{sec:files}

\marginnote{theories}Kurt has no separate format for theories. A theory is a Kurt file like any
other. It declares symbols, states axioms and gives definitions. It may also contain proofs, whose
results it passes on as theorems. Kurt checks a theory as it checks a proof. A file or the shell
reads a theory with \texttt{load}, e.g.\ \texttt{load set} for \theoryfile{set.kurt}.

\marginnote{\texttt{load}}Kurt checks the loaded file on its own. It starts from the core
\theoryfile{minimal.kurt}, which Kurt reads before any file, and adds only what the loaded file loads
itself. Nothing from the place of the \texttt{load} line, a file or the shell, enters this check,
neither the facts nor the declarations made there. A theory therefore cannot depend on what was loaded
or declared before its \texttt{load} line. It sees only what it loads itself. For the same reason,
the order of two \texttt{load}s does not change what either of them proves. After the check, Kurt imports the
\emph{exports} of the loaded file: its labeled facts that are not marked \texttt{local}, with exactly
the symbols these facts need, each with its syntax and its sorts. The sorts that the file declares
and their order come along in full. An unlabeled fact, a step on the way,
is not exported. Neither is a symbol that only such facts use.

\marginnote{one meaning per symbol}Before the import, Kurt checks that the exports fit the file (or the
shell) with the \texttt{load} line. Each symbol is declared by one file, the theory it comes from. Other files may add to its
declarations, as \theoryfile{number.kurt} binds the \texttt{=} of \theoryfile{equality.kurt} to the
calculator, but nothing may contradict them. A symbol given by a \texttt{def} must have the
same definition on both sides. The sorts of both sides together must still form a partial order
without cycles (Section~\ref{sec:sort-rules}). Two theories that each declare the same symbol cannot
be loaded together. A theory's laws hold for everything written with its symbols. \theoryfile{number.kurt}
and \theoryfile{field.kurt} both declare \texttt{+}. In the field with two elements, $1 + 1 = 0$,
while \theoryfile{number.kurt} computes $1 + 1 = 2$. So the laws of the numbers must not reach the
elements of an arbitrary field.

\marginnote{trusted theories}Kurt trusts a file by the directory it is read from, never by its name
or its content. Trusted are the theories that ship with Kurt, the core among them, and the files of the
directories given with \texttt{-p}. Everything else is not trusted: the checked file, a file next to
it, the unsaved buffer of an editor. No file elsewhere can take the place of a theory of Kurt by its
name. The symbols of a trusted theory are frozen. An untrusted file cannot redeclare them, make them
\texttt{flat} or \texttt{sym}, or put them in a \texttt{chain} that derives something new about them.

\marginnote{\texttt{-{}-strict}}For grading, \texttt{kurt -{}-strict} goes further. An untrusted file
may not state axioms: no \texttt{use}, no \texttt{todo}, no \texttt{flat}, \texttt{sym} or
\texttt{builtin}. Every symbol must be declared before its first use. The axioms of an exercise come
from its scene, a theory in a directory given with \texttt{-p} (Section~\ref{sec:tooling}). A
student's file then contains only declarations, definitions and proofs. A \texttt{def} only gives a
name to a new symbol, so the file cannot pass by assuming what it is meant to prove.

\subsection{Axioms and Definitions}
\label{sec:definitions}

A symbol gets its meaning in one of three ways: by axioms (\texttt{use}), by a definition
(\texttt{def}) or by a definition that is unfolded while a line is read (\texttt{inline}). Table~\ref{tab:definitions} compares them, with an
example of each. 

\begin{table}[htbp]
\centering\footnotesize\setlength{\tabcolsep}{4pt}\renewcommand{\arraystretch}{1.12}
\begin{tabular}{@{}>{\raggedright\arraybackslash}p{0.14\linewidth}>{\raggedright\arraybackslash}p{0.27\linewidth}>{\raggedright\arraybackslash}p{0.23\linewidth}>{\raggedright\arraybackslash}p{0.30\linewidth}@{}}
\toprule
 & what it adds & what Kurt checks & for \\
\midrule
\texttt{use} & a fact, an axiom (``without proof'') & nothing, but \texttt{-{}-foundation} lists the axioms a fact rests on &
a recursive or implicit definition, the axioms of a theory \\
& \multicolumn{3}{@{}l@{}}{\emph{example:} \texttt{use \$n ∈ Nat ⇒ ack(0, \$n) = \$n + 1}} \\ \midrule
\texttt{def}, an equation & a fact that defines a term, cited like any other & that it is conservative, by its form &
a named concept to prove theorems about \\
& \multicolumn{3}{@{}l@{}}{\emph{example:} \texttt{def below(\$n) = \{k ∈ Nat | k < \$n\}}} \\ \midrule
\texttt{def}, an equivalence & a fact that defines a statement, cited like any other & that it is conservative, by its form &
a named concept to prove theorems about \\
& \multicolumn{3}{@{}l@{}}{\emph{example:} \texttt{def even \$m iff ∃ \$k (\$k ∈ Nat ∧ \$m = 2 * \$k)}} \\ \midrule
\texttt{inline} & no fact, the symbol is replaced while a line is read & the same as for a \texttt{def}, and no binder on the right side &
another way to write a formula: a converse relation (\texttt{>}), a negation (\texttt{≠}) \\
& \multicolumn{3}{@{}l@{}}{\emph{example:} \texttt{inline \$a > \$b iff \$b < \$a}} \\
\bottomrule
\end{tabular}
\caption{Three ways to introduce a symbol.}
\label{tab:definitions}
\end{table}

\marginnote{\texttt{use}}\texttt{use F} adds the axiom \texttt{F}. Kurt marks its line in the output
of the check with ``without proof''. Kurt cannot check an axiom, and a false one can make the theory
inconsistent. \texttt{kurt -{}-foundation} lists the axioms that a fact rests on. A recursive or
implicit definition is written with \texttt{use}. The Ackermann function of
Section~\ref{sec:numbers} is recursive, so it is given by \texttt{use} axioms. An implicit definition can also be
a \texttt{def} with the description operator \texttt{the} (below).

\marginnote{\texttt{def}}A \texttt{def} is an equation, which defines a term, or an equivalence,
which defines a statement. The equation needs the \texttt{=} of \theoryfile{equality.kurt}, the
equivalence the \texttt{iff} of \theoryfile{propositional.kurt}. Unlike \texttt{use}, a \texttt{def}
is checked to be conservative by its form: the defined symbol is new, its parameters are distinct
variables, the only variables on the right side are the parameters and the right side does not
mention the symbol itself. Then any model of the theory extends to one with the new symbol, so the
theory with the \texttt{def} proves nothing new about the old vocabulary. A \texttt{def} with a
variable only on the right (\texttt{def c = \$y}, which would prove \texttt{1 = 2}), a recursive one
(\texttt{def liar iff not liar}) or one of an operator that already has a meaning is refused.
\theoryfile{group.kurt} and \theoryfile{vectorspace.kurt} are written entirely with \texttt{def}s:
they have no axioms of their own.

\marginnote{\texttt{the}}A term given by a property, rather than by a formula for it, can also be a \texttt{def}.
\texttt{the x P(x)} of \theoryfile{logic.kurt} is the \texttt{x} with \texttt{P(x)}. Its one rule, \texttt{the}, holds
where exactly one such \texttt{x} exists: \texttt{(∃! x P(x)) ⇒ ((a = the x P(x)) ⇔ P(a))}. Where there is no such
\texttt{x} or more than one, the rule says nothing about the term. So \theoryfile{finite.kurt} defines the size of a
set as \texttt{def size(\$X) = the \$k hassize(\$X, \$k)}. A statement about the size of a set first needs that the
set has exactly one number of elements. The theorem \texttt{hassize-unique} of \theoryfile{finite.kurt} gives
the uniqueness, so for a finite set only the existence is left to show. A description operator assumes no more than the facts its rule needs, unlike a
choice operator (Section~\ref{sec:left-out}).

\marginnote{\texttt{inline}}\texttt{inline} defines a symbol that is only another way to write a formula. It is checked like a \texttt{def}, but it adds no
fact: each use of the symbol is replaced by its right side while the line is read, so the symbol
appears in no stored formula. \theoryfile{number.kurt} reads \texttt{\$a > \$b} as \texttt{\$b < \$a}
this way, so \texttt{x > 0} and \texttt{0 < x} are one term and no step is needed
to switch between them. \theoryfile{equality.kurt} reads \texttt{\$a ≠ \$b} as \texttt{¬(\$a = \$b)}
in the same way. A named concept to prove theorems about (\texttt{even}, \texttt{subspace},
\texttt{group}) should be a \texttt{def}: inlined, it would vanish from the proofs and from Kurt's
output, while its formulas would grow.

\subsection{Kurt as a Meta-Logic}
\label{sec:core}

\marginnote{object logics}Since only the core \theoryfile{minimal.kurt} is fixed (Section~\ref{sec:grammar}), Kurt can also serve as
the \emph{meta-logic} of an \emph{object logic}, written as a theory of Kurt, usually as a
\emph{deep embedding}. The formulas of the object logic are terms of their own sort. A single predicate,
derivability, is the only statement about them. \theoryfile{modal.kurt} does this for the modal logic
T. Its connectives are new symbols with the familiar glyphs as aliases. The formulas form the sort \texttt{formula}. The statement \texttt{⊢ A} says that
\texttt{A} is a theorem of the object logic.
The commas separate declarations (Section~\ref{sec:grammar}): line~25 declares nine aliases and
line~29 gives four connectives their places in the sort \texttt{formula}.

\playgroundlink{https://www.kurt-lang.org/\#file=theories/modal.kurt\&line=25}
\begin{lstlisting}[firstnumber=25]
alias (*\kc{2}{$\to$}*) imp, (*\kc{2}{$\Leftrightarrow$}*) equiv, (*\kc{2}{$\land$}*) wedge, (*\kc{2}{$\lor$}*) vee, (*\kc{1}{\textlnot}*) neg, (*\kc{2}{$\Box$}*) box, (*\kc{2}{$\Diamond$}*) diamond, (*\kc{2}{$\vdash$}*) proves, (*\kc{2}{$\bot$}*) bot

; the formulas of modal logic -- a formula is not a claim by itself, `(*\kc{2}{$\vdash$}*) A` is
sort formula
formula _imp_ 0 1 2, _equiv_ 0 1 2, _wedge_ 0 1 2, _vee_ 0 1 2
formula neg_ 0 1, box_ 0 1, diamond_ 0 1, bot

var A, B, C
formula A, B, C
\end{lstlisting}

The rules are facts about \texttt{⊢} and say what is derivable in the object logic. They are the propositional rules of the object logic (such as
\texttt{and-intro} and \texttt{iff-elim-forward}), modus ponens, necessitation
(\texttt{(⊢ A) implies (⊢ □A)}), the axiom K, the axiom T (\texttt{⊢ (□A → A)}) and derived rules
such as \texttt{box-distrib-and}. A proof in the object logic is then a proof in
Kurt in which every line is a \texttt{⊢}-statement and every step is a rule of the object logic,
cited by its label:

\playgroundlink{https://www.kurt-lang.org/\#proof=bG9hZCBtb2RhbApmb3JtdWxhIFgsIFkKCnVzZSDiiqIg4pahWAp1c2Ug4oqiIOKWoVkK4oqiICjilqFYIOKIpyDilqFZKQriiqIgKCjilqFYIOKIpyDilqFZKSDih5Qg4pahKFgg4oinIFkpKQriiqIgKCjilqFYIOKIpyDilqFZKSDihpIg4pahKFgg4oinIFkpKQriiqIg4pahKFgg4oinIFkpCuKKoiAo4pahKFgg4oinIFkpIOKGkiAoWCDiiKcgWSkpCuKKoiAoWCDiiKcgWSkK}
\begin{lstlisting}
load modal                       (*\lsp{loaded}*)
formula X, Y

use (*\kc{2}{$\vdash$}*) (*\kc{2}{$\Box$}*)X                       (*\lsp{without proof}*)
use (*\kc{2}{$\vdash$}*) (*\kc{2}{$\Box$}*)Y                       (*\lsp{without proof}*)
(*\kc{2}{$\vdash$}*) ((*\kc{2}{$\Box$}*)X (*\kc{2}{$\land$}*) (*\kc{2}{$\Box$}*)Y)                  (*\lsp{by and-intro(4, 5)}*)
(*\kc{2}{$\vdash$}*) (((*\kc{2}{$\Box$}*)X (*\kc{2}{$\land$}*) (*\kc{2}{$\Box$}*)Y) (*\kc{2}{$\Leftrightarrow$}*) (*\kc{2}{$\Box$}*)(X (*\kc{2}{$\land$}*) Y))  (*\lsp{by box-distrib-and}*)
(*\kc{2}{$\vdash$}*) (((*\kc{2}{$\Box$}*)X (*\kc{2}{$\land$}*) (*\kc{2}{$\Box$}*)Y) (*\kc{2}{$\to$}*) (*\kc{2}{$\Box$}*)(X (*\kc{2}{$\land$}*) Y))  (*\lsp{by iff-elim-forward(7)}*)
(*\kc{2}{$\vdash$}*) (*\kc{2}{$\Box$}*)(X (*\kc{2}{$\land$}*) Y)                    (*\lsp{by modus-ponens(6, 8)}*)
(*\kc{2}{$\vdash$}*) ((*\kc{2}{$\Box$}*)(X (*\kc{2}{$\land$}*) Y) (*\kc{2}{$\to$}*) (X (*\kc{2}{$\land$}*) Y))      (*\lsp{by T}*)
(*\kc{2}{$\vdash$}*) (X (*\kc{2}{$\land$}*) Y)                      (*\lsp{by modus-ponens(9, 10)}*)
\end{lstlisting}

Kurt's own rules do not apply to the object logic: line~8 is a step by the object rule
\texttt{iff-elim-forward} and line~9 one by the object's modus ponens. Since the object
connectives are only terms, a property that Kurt gives its own \texttt{and} (\texttt{flat},
\texttt{sym}) does not hold for \texttt{∧} unless the theory declares it. The core declares no glyphs, so
\theoryfile{modal.kurt} can assign to $\lnot$, $\land$ and $\bot$ meanings of its own, different from those of
\theoryfile{propositional.kurt} (the two cannot be loaded together). The axiom audit checks
\theoryfile{modal.kurt} in Kripke semantics: Lean proves every rule true in every world of every
reflexive frame (Section~\ref{sec:theories}). Kurt can also prove a theorem \emph{about} T, with
Kripke models as sets of \theoryfile{set.kurt}. The file \repofile{proofs/modal-logic/finite-model-property-T.kurt}
proves the finite model property of T by filtration, in 340 lines: a formula that is not a theorem
of T is false in some world of a finite reflexive Kripke model. It takes the truth clauses,
soundness and completeness of T as given.

The directory \repodir{proofs/logic-encodings/} has more object logics: a sequent calculus for implication,
higher-order logic and an ordered (substructural) logic without exchange, weakening or contraction. The
intended failures of the ordered logic show that Kurt does not supply the missing structural rules. A fourth
file of the directory needs no object logic. It quantifies over the subsets of a set with \texttt{Pow} and
proves Leibniz equality in this second-order form (Section~\ref{sec:hol-replace}). An object logic with binders of its own is harder to embed, since Kurt's
binders do not carry over to it (Section~\ref{sec:hol-theory}).

\section{Sorts Are Syntax, Facts Are Semantics}
\label{sec:sorts}

Sorts look like the types of a type theory but differ from them in what they are and what they are for.
In a type theory such as Lean's, every object is constructed in its type, so its type says much of what it
is. Each object has exactly one type, so a natural number is not itself a real number but is cast
to one (Section~\ref{sec:hol}). Kurt's sorts, in contrast, are a coarse
classification of the objects of one untyped universe, as in ZF set theory, ordered by inclusion. Sorts are syntax: the sort of a term is decided from the text alone. Their purpose is narrower than
that of types. They reject junk such as \texttt{\{1, 2\} + 0} before any proof is tried, with an error that
says what to declare. They also choose between the signatures of an overloaded operator and fix the range of
a binder. Facts are semantics: what an object is beyond its sort, for instance that \texttt{x} is a natural
number (\texttt{x ∈ Nat}) or that \texttt{b ≠ 0}, is a fact that a proof establishes and uses. This section
states Kurt's sort system in five rules. It then explains what the sorts leave to facts
(Section~\ref{sec:sort-limits}, see also Section~\ref{sec:hol}) and how statements differ from terms.

\subsection{The Sort System in Five Rules}
\label{sec:sort-rules}

A first-order logic over \emph{all objects} accepts junk: \texttt{\{1, 2\} + 0 = \{1, 2\}} is an
instance of \texttt{\$x + 0 = \$x} if nothing says that \texttt{\$x} is a number. For that reason, Kurt has \emph{sorts}: kinds of objects, partially ordered by a subsort relation. The
theories of sets and numbers have two sorts, \texttt{set} and \texttt{real}, below the core sort \texttt{any}, with the numbers among the sets (as in set theory, every number is a set).
\theoryfile{complex.kurt} adds a third, \texttt{real} $\subset$ \texttt{complex} $\subset$
\texttt{set}. Other theories add sorts of their own, such as \texttt{formula} in
\theoryfile{modal.kurt}. Sorts and sets are different things. A sort belongs to the syntax and
is not an object. A set is an object of the sort \texttt{set}, which facts talk about. The sets
\texttt{Nat}, \texttt{Int}, \texttt{Rat} and \texttt{Real} are such objects. By convention, sorts are written in lowercase and sets capitalized, so \texttt{real} is a
sort and \texttt{Real} the set of the real numbers. The sort system has five rules:

\begin{enumerate}[leftmargin=2em]
\item \emph{A hierarchy with \texttt{any} on top.} The sorts form a partial order without
cycles, with \texttt{any}, the sort of all objects, above all of them. For example, line 22 of \theoryfile{set.kurt}, \texttt{sort set real}, gives \texttt{real} $\subset$ \texttt{set} $\subset$ \texttt{any}.
\item \marginnote{\texttt{default}}\emph{A symbol gets its sort once.} A constant gets its sort
from a declaration (the line \texttt{real t} declares \texttt{t} a number), from the file's \texttt{default} (after a line \texttt{default real}, a symbol
that gets no other sort is a number) or from its \emph{first sorted use} (in \texttt{x + 1 = 2}, a new \texttt{x} becomes a number). That
sort is final: no later line changes it. A later use at another sort is a type error. So a fact
about a constant means the same each time it is read, as the soundness argument of the kernel
requires (Section~\ref{sec:trust}). The sorts of an operator's places and of the binders of a stored
fact are final in the same way. Before
its first sorted use, a constant has no sort yet and stands for any object. This is not the same as
the sort \texttt{any}. A constant declared with \texttt{any c} keeps that sort, so \texttt{c + 1} is
a type error, while a constant without a sort becomes a number at \texttt{d + 1}.
\item \emph{A value fits its sort or a bigger one. A term has its least sort.} In the standard theories, where
\texttt{real} is a subsort of \texttt{set}, a number fits where a set is required, but a set does
not fit where a number is.
An operator may have several \emph{signatures}. The
sort of a term is its least sort, computed bottom-up from its arguments, purely from the
syntax. The signatures must be on nested sorts, where each is a subsort of the next: \texttt{+ - * / \textasciicircum} on \texttt{real} and on
\texttt{complex} (\texttt{<} stays on \texttt{real}, so \texttt{i < 1} is a type error). Each
declaration is checked for regularity (one smallest applicable
signature) and monotonicity, as is the union of the signatures when files are loaded together. The kernel recomputes the least sort. Everything proved about the
reals still reads as before: \texttt{1 + 2} is a \texttt{real}, while the sum \texttt{z + 1} for a complex
number \texttt{z} is a \texttt{complex}. Overloading between unrelated sorts (\texttt{+} for numbers and
for vectors) is not allowed: \texttt{x + y} would no longer say what \texttt{x} is.
\item \emph{Binders range over the sort of their variable.} \texttt{∀ x} over the numbers is not
\texttt{∀ x} over all objects, so two binders are the same only over the same sort. A condition
such as \texttt{∈ Nat} in \texttt{∀ x ∈ Nat} does not change the sort of \texttt{x} (Section~\ref{sec:sort-limits}).
\item \emph{Rules for every sort write their bound variables \texttt{\$\$x}.} Such a rule (the
rules of \theoryfile{logic.kurt}, for instance) is a schema over sorts, used at one sort per use. A
\texttt{\$\$x} may occur only in its binder, in \texttt{sub} and as a side of \texttt{=}, places where
the sort does not matter.
\end{enumerate}

A universal fact can be used at a smaller sort. An existential fact can be
stated for a bigger sort. Neither needs a rule of its own: the first is a \texttt{let} block with
\texttt{forall-elim}, the second a \texttt{pick} block with \texttt{exists-intro}. The other
directions are refused. What holds for all numbers need not hold for all objects.

\marginnote{extensionality}With sorts, a rule must be stated with care. Extensionality (two sets with the same elements
are equal) must quantify over \emph{all} objects. Restricted to the
numbers, it would be false: if $\emptyset$ is not a number, $\emptyset$ and $\{\emptyset\}$ have the
same elements that are numbers, namely none, so the restricted rule would make them equal.
Restricted to the sort \texttt{set}, it would be false too, with another pair of sets. An element
of a set may be any object (in \texttt{x ∈ A}, only \texttt{A} must be a set). Take an object
\texttt{u} of the sort \texttt{any} that is no set. Then $\{u\}$ and $\emptyset$ have the same
elements that are sets, namely none, so the restricted rule would make them equal. A version for every sort would
read \texttt{∀ \$\$c (\$\$c ∈ \$a ⇔ \$\$c ∈ \$b) ⇒ \$a = \$b}. Rule~5 forbids it, since
\texttt{\$\$c} stands on the left of \texttt{∈}. In \theoryfile{set.kurt}, an element of a set may be any object, so it states extensionality over
\texttt{any}. That an element may be any object is a decision of \theoryfile{set.kurt}.
It makes \theoryfile{set.kurt} a set theory with \emph{urelements} (or atoms, as in ZFA~\cite{jech2003}):
an object of another sort can be an element of a set, but is no set itself. A different theory could
declare that only sets are elements. It could then state extensionality over \texttt{set}.

Kurt reports the sorts it infers. In the following file, only line~6 declares a sort
(\texttt{real t}). The output shows the rest:

\playgroundlink{https://www.kurt-lang.org/\#proof=OyBzb3J0czogYSBjb25zdGFudCBnZXRzIGl0cyBzb3J0IGF0IGl0cyBmaXJzdCBzb3J0ZWQgdXNlICh0dXRvcmlhbC8yOS1udW1iZXJzLXNldHMtYW5kLXNvcnRzLmt1cnQpCmxvYWQgbmF0dXJhbAp4IOKIiCBBIOKHkiB4IOKIiCBBCnggKyAwID0geApBIOKKgiBBIOKHkiBBIOKKgiBBCnJlYWwgdAp1c2UgdCDiioIgQQozIOKIiCB7M30K4oiAIG4gKG4gKyAwID0gbikK}
\begin{lstlisting}[basicstyle=\ttfamily\scriptsize, commentstyle=\color{lsphint}, numbers=none]
This is Kurt, v0.14.1 (made by Stefan Harmeling, 2016-2026), 14764e12cfc6 (SHA-256 of kurt.py)
   2  load natural                              ; loaded
      const x                                   ; added constant
      const A                                   ; added constant
      set A                                     ; sort inferred
   3  (x (*\kc{2}{$\in$}*) A) (*\kc{2}{$\Rightarrow$}*) (x (*\kc{2}{$\in$}*) A)                         ; by iff-elim-backward(iff-reflexive)
      real x                                    ; sort inferred
   4  (x + 0) = x                               ; by add-identity
   5  (A (*\kc{2}{$\subset$}*) A) (*\kc{2}{$\Rightarrow$}*) (A (*\kc{2}{$\subset$}*) A)                         ; by iff-elim-backward(iff-reflexive)
   6  real t                                    ; sort declared
      const t                                   ; added constant
   7  use t (*\kc{2}{$\subset$}*) A                                 ; without proof
   8  3 (*\kc{2}{$\in$}*) {3}                                   ; by singleton(equal-intro)
   9  (*\kc{1}{$\forall$}*) n ((n + 0) = n)                         ; by add-identity
Proof checked
\end{lstlisting}

\texttt{x} and \texttt{A} become constants at line~3, their first use. \texttt{A} becomes a
set there, its first sorted use (the right side of \texttt{∈} is a set), while \texttt{x} has no sort yet
there. The left side of \texttt{∈} takes any object, and a place of the sort \texttt{any} gives no
sort. Only a place of a narrower sort is a sorted use, and its sort is final, as for \texttt{A}. So
\texttt{x} becomes a number only at line~4. The
declared number \texttt{t} fits where a set is required (line~7), a number is an element
(line~8) and \texttt{∀ n} ranges over the numbers, because the places of \texttt{n} require a
number (line~9). Tutorial lesson~29 (\playfile{tutorial/29-numbers-sets-and-sorts.kurt})
introduces the five rules
in this way, with the type errors of Section~\ref{sec:example-failing}.

\subsection{What Sorts Leave to Facts}
\label{sec:sort-limits}

Kurt's sorts are restricted in two ways:
\begin{enumerate}[leftmargin=2em]
\item \emph{No retracts.} In order-sorted algebra~\cite{goguen1992osa}, a retract lets a term of a bigger sort stand where a smaller one
is required, as long as it can be shown to belong there. Kurt has none: a proof of \texttt{b = 3} does not make \texttt{b} a number, nor does
\texttt{x ∈ Nat} give \texttt{x} a sort. A sort comes from a declaration, the
\texttt{default} or the first sorted use, never from a proof, so sorts stay syntax that the
type check decides without proving anything. A constant that should be a number but is used as a
set first must be declared. Kurt's error message says how (declare \texttt{real b}).
For the same reason, \texttt{Nat} is a set and not a sort. A sort of the natural numbers would need
a retract each time a number is shown to be natural, for instance a sum of two natural numbers. As a set,
being natural is a fact like any other. The condition in \texttt{∀ x ∈ Nat} is such a fact, which a
proof can use.
\item \emph{No property subsorts.} There is no sort of the nonzero numbers for division. If
there were one, say \texttt{nonzero}, a sort declaration \texttt{nonzero b} (hypothetical, not
Kurt) would be a hidden, unchecked assumption \texttt{b ≠ 0}. Partial
operations are total (\texttt{a / 0} is some number nothing is known about, where Lean defines it
as \texttt{0}). Their rules carry conditions (\texttt{b ≠ 0 ⇒ (a / b) * b = a}).
\end{enumerate}

\noindent With the rules of Section~\ref{sec:sort-rules} and these restrictions, the sort of every
term is determined by the declarations and the term itself. What the sorts leave out is said with facts: membership in a set, as
\texttt{x ∈ Nat}, or the condition of a rule, as \texttt{b ≠ 0}. A proof establishes such a fact
and a step uses it like any other.

\subsection{Statements, Terms and Other Distinctions}
\label{sec:pitfalls}

Four distinctions of this section look small but decide whether a line is a type error, a fact
or a proof obligation. The first divides what can be proved from what denotes an object. In the
second, one side is syntax and the other a fact. The last two concern the reading of a term.

\begin{enumerate}[leftmargin=2em]
\item \emph{A statement versus a term.} Below the sorts there is a coarser division. Every expression is
either a \emph{statement}, something that can be proved (declared with \texttt{prop}, as in
\texttt{prop A} or \texttt{prop even 0}), or a \emph{term}, which denotes an object of sort
\texttt{any} or of a sort below it. Statements are not objects: \texttt{c = (A ∧ B)} and
\texttt{(A ∧ B) ∈ M} are type errors. Binders range over
terms only. A statement variable \texttt{\%A} is schematic: \texttt{use \%A ∨ ¬\%A} holds for
every statement, but \texttt{\%A} is never bound by \texttt{∀}, \texttt{∃} or \texttt{let}. So
\texttt{prop} is not a sort: it cannot be declared with \texttt{sort}, it is below no other sort
and no bound variable ranges over it. The export to Lean follows the same division, with
statements as \texttt{Prop} and terms as \texttt{Obj}.
\item \emph{A sort versus membership in a set.} \texttt{real x} declares \texttt{x} a number. The
type check decides it from the text. \texttt{x ∈ Real} is a fact, which a proof establishes and a
step uses. One direction connects the two: for a number \texttt{x}, the axiom \texttt{real-all} of
\theoryfile{number.kurt} gives \texttt{x ∈ Real}. The other direction does not hold, since a fact
gives no sort (Section~\ref{sec:sort-limits}).
\item \emph{A function symbol versus a mapping.} Application is an operator of the core, written
as a space, so any symbol can be applied: \texttt{g x y} applies \texttt{g} to \texttt{x} and \texttt{y}, curried. Nothing
checks the number of arguments. \texttt{notation f\_} (or its short form \texttt{arity f 1}) makes \texttt{f} a function symbol: its uses are
checked, so a missing argument is an error. The sorts of its arguments and of its values can be
declared (\texttt{real f 0 1}). A function symbol is an operator, not an object. So for two function
symbols \texttt{f} and \texttt{g}, the line \texttt{f = g} is a type error:

\playgroundlink{https://www.kurt-lang.org/\#proof=bG9hZCBlcXVhbGl0eQpub3RhdGlvbiBmXywgZ18gICAgIDsgZiBhbmQgZyBhcmUgZnVuY3Rpb24gc3ltYm9scwpmID0gZwo}
\begin{lstlisting}
load equality
notation f_, g_     ; f and g are function symbols
f = g
\end{lstlisting}

Kurt rejects line~3:

\playgroundlink{https://www.kurt-lang.org/\#proof=bG9hZCBlcXVhbGl0eQpub3RhdGlvbiBmXywgZ18gICAgIDsgZiBhbmQgZyBhcmUgZnVuY3Rpb24gc3ltYm9scwpmID0gZwo}
\begin{lstlisting}[basicstyle=\ttfamily\scriptsize, commentstyle=\color{lsphint}, numbers=none]
This is Kurt, v0.14.1 (made by Stefan Harmeling, 2016-2026), 14764e12cfc6 (SHA-256 of kurt.py)
   1  load equality                             ; loaded

(*File\ \textasciigrave{}13-function-symbols-equal.kurt\textasciigrave{},\ line\ 3:*)
(*f\ =\ g*)
(*\textasciicircum{}*)
(*TypeError:\ arg\ number\ 1\ of\ \textasciigrave{}=\textasciigrave{},\ i.e.,\ \textasciigrave{}f\_\textasciigrave{}\ is\ an\ operator\ without\ its\ arguments\ --\ an\ operator\ is\ not\ an*)
(*\ \ \ \ object;\ a\ function\ as\ a\ value\ is\ a\ mapping\ of\ set.kurt\ (\textasciigrave{}f\ :\ A\ $\to$\ B\textasciigrave{},\ applied\ \textasciigrave{}f\ a\textasciigrave{})*)
(*(the\ line\ was\ read\ as\ \textasciigrave{}f\_\ =\ g\_\textasciigrave{})*)
\end{lstlisting}

A mapping is the other kind of function. It is an object of set theory: a constant \texttt{h}
without an \texttt{arity}, with the fact \texttt{h : A → B} (Section~\ref{sec:hol-replace}). So
\texttt{h = k} is a statement that a proof can show. A quantifier can also range over mappings.
The value \texttt{h(a)} has no sort of its own, since a mapping may take any objects as values. The
line \texttt{set h(\_)} declares that the values of \texttt{h} are sets. A
mapping takes one argument. On \texttt{A × B} that argument is a pair, so \texttt{h(a, b)} applies
\texttt{h} to the pair \texttt{(a, b)}: round brackets around a list make a tuple. A function symbol
can be declared either way, for two arguments as in \texttt{f a b} or for one pair as in
\texttt{f(a, b)} (Section~\ref{sec:grammar}). A use in the other form is an error. The
message shows the right one. With \texttt{notation f\_\_}, the line \texttt{f(a, b)} gets ``write
\texttt{f a b}, or declare \texttt{notation f(\_,\_)} for a tuple''.
\item \emph{The range of a binder.} By rule~4 of Section~\ref{sec:sort-rules}, a binder ranges over
the sort of its variable: \texttt{∀ x} ranges over the sort of \texttt{x}. That sort comes from the
places of \texttt{x} in the formula, else from the file's \texttt{default}, else it is \texttt{any}.
So the same line can mean two things. After \texttt{use ∀ x (x ∈ A)}, the step to \texttt{\{1\} ∈ A}
is accepted in a file without a default but refused in a file with \texttt{default real}, where
\texttt{∀ x} ranges over the numbers. In such a file a quantifier over the sets needs a set
variable, which is why the subset \texttt{A} is declared \texttt{set A} in the proof of second-order
induction (Section~\ref{sec:hol-replace}).
\end{enumerate}

\noindent All four distinctions are decided by the type check, from the declarations and the text of a
line, before Kurt tries to prove the line. A reader can tell
what a line means from the declarations it uses, as the principle of least surprise of
Section~\ref{sec:logic} asks.

\section{Why Not Higher-Order Logic?}
\label{sec:hol}

Isabelle/HOL, HOL Light and Lean are higher-order. Kurt is first-order. This section says what
higher-order logic would give, why Kurt does not use it and what takes its place. It ends with
higher-order logic itself, written as a theory of Kurt.

\subsection{What Higher-Order Logic Would Give}
\label{sec:hol-gain}

Church's simple type theory~\cite{church1940,henkin1950} has functions as values, a single
binder $\lambda$ with $\beta$-conversion, the quantifiers as constants applied to $\lambda$-terms, formulas as
terms of a type $o$ and quantification over predicates and functions. Induction and the completeness of the
reals are then single axioms. Kurt states them as schemas, with a statement variable. For Kurt this would remove a good deal of machinery:
the family of binders and their rules, \texttt{sub}, the schematic formula variables, the operator parameters and the rule
that an operator is not an object. The export to Lean would become simpler.

\subsection{Why Kurt Stays First-Order}

For Kurt's purpose, higher-order logic would cost more than it gives. The reasons concern the people
who write and read the proofs, in the order of their weight:
\begin{enumerate}[leftmargin=2em]
\item \emph{First-order proofs are easier to read.} A quantifier ranges over objects only, never
over functions or predicates. A rule is a schema whose variables a step fills in with terms, or with
statements for a statement variable such as \texttt{\%A}, which no quantifier binds. This is the logic
of a first course in logic and of the set theory that undergraduate mathematics is built on. Higher-order
logic adds $\lambda$-terms, $\beta$-conversion and variables for functions and predicates. A reader has to
understand them before a step of a higher-order proof makes sense.
\item \emph{Sorts instead of types.} Type theory needs type variables with type inference, which
reports an error where unification fails, possibly far from its cause. Kurt's sorts come from a
declaration or the first use, so an error says what to declare (Section~\ref{sec:sorts}).
\item \emph{The search is predictable.} Kurt's search matches first-order patterns
and looks for one rule per line, so a reader can predict which steps it finds. Higher-order
unification is undecidable in general~\cite{goldfarb1981}. Even its decidable pattern
fragment~\cite{miller1991} finds matches that are hard to foresee.
\item \emph{Membership is untyped.} Kurt's standard theories use untyped, ZF-style set theory:
sets of sets, \texttt{∅}, \texttt{x ∈ y} for any object \texttt{x} and any set \texttt{y} (every number is a set). In type theory a set has a type
of elements: $A \in B$ needs $B : \mathrm{set}\,\tau$ and $A : \tau$ for one type
$\tau$ ($\mathrm{Set}\,\alpha$ in Lean). A set whose elements are of different types, such as a
number and a set of numbers, needs an extra type that contains them all.
\item \emph{Subsorts need no coercions.} Simple type theory has no subsorts. The inclusions
$\mathbb N\subset\mathbb Z\subset\mathbb R$ need coercions (the arrows $\uparrow$ of Lean) or type
classes. In Kurt's standard theories a natural number is a real number, since $\mathbb N$, $\mathbb Z$ and $\mathbb R$ are
sets of one sort. There is one \texttt{+} for all of them (overloaded only for the complex
numbers), so a proof never needs a cast.
\end{enumerate}

Higher-order logic would mostly simplify the checker. A single binder $\lambda$ would replace
Kurt's family of binders and their rules. $\beta$-conversion would replace \texttt{sub}. Variables for
functions and predicates would replace the statement variables and the operator parameters. The
export to Lean would become simpler. The five reasons above concern the people who write and read the proofs.
Kurt gives these more weight and accepts more machinery in the checker. Less is lost in what can be said
than it may seem, since most uses of higher-order logic in ordinary mathematics have a first-order form.
The next subsection shows them.

\subsection{What Takes the Place of Higher-Order Logic}
\label{sec:hol-replace}

Much of what higher-order logic is used for in ordinary mathematics can be said in Kurt by three other means:
\begin{enumerate}[leftmargin=2em]
\item \emph{Second-order quantification needs only \texttt{Pow}.} Quantifying over the subsets of a set is quantifying over the
elements of its power set, which \theoryfile{set.kurt} has (\texttt{Pow}). The first example is induction.
The induction rule of \theoryfile{natural.kurt} is a schema: it speaks of a formula \texttt{\%A}. Second-order induction, one sentence about all subsets of the natural
numbers, is proved from it in a short file, \repofile{proofs/natural-numbers/induction-for-sets.kurt}:

\playgroundlink{https://www.kurt-lang.org/\#file=proofs/natural-numbers/induction-for-sets.kurt\&line=6}
\begin{lstlisting}[firstnumber=6, basicstyle=\ttfamily\scriptsize]
load logic, number, natural, set                  (*\lsp{loaded}*)
default real                  ; a bound `n` is a number, as in natural.kurt's rule "induction"
set A                         ; without this, the default would make `A` a number too

show (*\kc{1}{$\forall$}*) A (*\kc{2}{$\in$}*) Pow(Nat) ((0 (*\kc{2}{$\in$}*) A (*\kc{2}{$\land$}*) (*\kc{1}{$\forall$}*) n (*\kc{2}{$\in$}*) A (n + 1 (*\kc{2}{$\in$}*) A)) (*\kc{2}{$\Rightarrow$}*) (*\kc{1}{$\forall$}*) n (*\kc{2}{$\in$}*) Nat (n (*\kc{2}{$\in$}*) A))  "induction-for-sets"  (*\lsp{claim}*)
proof
    let A (*\kc{2}{$\in$}*) Pow(Nat)  (*\lsp{open local scope with (possibly constrained) new constants}*)
        assume 0 (*\kc{2}{$\in$}*) A (*\kc{2}{$\land$}*) (*\kc{1}{$\forall$}*) n (*\kc{2}{$\in$}*) A (n + 1 (*\kc{2}{$\in$}*) A)    (*\lsp{open block with assumption}*)
            0 (*\kc{2}{$\in$}*) A                                (*\lsp{by 13b}*)
            (*\kc{1}{$\forall$}*) n (*\kc{2}{$\in$}*) A (n + 1 (*\kc{2}{$\in$}*) A)                 (*\lsp{by 13a}*)
            let n (*\kc{2}{$\in$}*) Nat  (*\lsp{open local scope with (possibly constrained) new constants}*)
                assume n (*\kc{2}{$\in$}*) A                     (*\lsp{open block with assumption}*)
                    n + 1 (*\kc{2}{$\in$}*) A                    (*\lsp{by forall-cond-elim(15, 17)}*)
            (*\kc{1}{$\forall$}*) n (*\kc{2}{$\in$}*) Nat (n (*\kc{2}{$\in$}*) A (*\kc{2}{$\Rightarrow$}*) n + 1 (*\kc{2}{$\in$}*) A)     (*\lsp{by 16-18}*)
            (*\kc{1}{$\forall$}*) n (*\kc{2}{$\in$}*) Nat (n (*\kc{2}{$\in$}*) A)                   (*\lsp{by induction(16-18, 14)}*)
qed                                               (*\lsp{by 12-20}*)
\end{lstlisting}

\noindent The step that matters is line~20: the rule \texttt{induction} with the formula \texttt{n ∈ A} for
\texttt{\%A}, the property ``is in $A$''. The lines before it take the assumption apart and state the step from
\texttt{n} to \texttt{n + 1}. The claim reads like the axiom of second-order induction. As in any first-order set
theory, its quantifier ranges over the subsets that the set theory provides. This is Henkin's
semantics~\cite{henkin1950}, not the full one. The schema is more convenient for a property given by a formula.
A theorem of the same kind is \texttt{well-ordering} of \theoryfile{natural.kurt}: every nonempty set of natural
numbers has a least element, also proved from the schema. Another example is Leibniz
equality, $x=y\iff\forall P\,(Px\iff Py)$ with $P$ ranging over the subsets of a set, in \repofile{proofs/logic-encodings/second-order-leibniz.kurt}.
In all three examples the second-order quantifier ranges over the subsets of one given set. A
quantifier over the properties of all objects has no such form.
\item \emph{Functions are mappings.} A function that is a value is a set of pairs, applied as \texttt{f a} or
\texttt{f(a)}. Functions of functions are mappings of mappings. What \texttt{f : A → B} says is a fact
about the set \texttt{f}, where a type theory would have a typing judgment. Two mappings from \texttt{A}
to \texttt{B} are equal when they agree on \texttt{A}. This is the
theorem \texttt{function-extensionality} of \theoryfile{set.kurt}:

\playgroundlink{https://www.kurt-lang.org/\#proof=bG9hZCBzZXQKc2V0IGYsIGcgICAgICAgICAgICAgICAgICAgOyBmIGFuZCBnIGFyZSBvYmplY3RzOiBzZXRzIG9mIHBhaXJzCnVzZSBmIDogQSDihpIgQgp1c2UgZyA6IEEg4oaSIEIKdXNlIOKIgCBhIOKIiCBBIChmKGEpID0gZyhhKSkKZiA9IGcK}
\begin{lstlisting}
load set                    (*\lsp{loaded}*)
set f, g                   ; f and g are objects: sets of pairs
use f : A (*\kc{2}{$\to$}*) B              (*\lsp{without proof}*)
use g : A (*\kc{2}{$\to$}*) B              (*\lsp{without proof}*)
use (*\kc{1}{$\forall$}*) a (*\kc{2}{$\in$}*) A (f(a) = g(a))  (*\lsp{without proof}*)
f = g                       (*\lsp{by function-extensionality(5, 3, 4)}*)
\end{lstlisting}

\item \emph{Properties and operations can be parameters.} Besides a set or a mapping, as above, a
property given by a formula can be a statement variable of a schema (\texttt{\%A}), applied to a term
by \texttt{sub}, as in the induction rule above. An operation or
relation that a theory is generic in can be an operator parameter (Table~\ref{tab:extensions}). Both
unfold into first-order formulas.
\end{enumerate}

These means suffice for ordinary mathematics, since simple type theory is interpretable in Zermelo-style set theory: a type becomes a set
built with power sets and function sets. So the statements of type theory about groups, vector spaces or the reals can be said in Kurt, with
sets in place of types. A
statement polymorphic in the type has to be repeated for each type it is used at. Not every proof carries over to the standard theories: \theoryfile{set.kurt}
is a fragment (separation, power set, pairs, with choice and replacement as axioms to opt into). Replacement is a
\texttt{def} with a formula parameter, line~448. Since \texttt{sub} takes one variable at a time, its formula
\texttt{\%F} speaks of a pair \texttt{(x, y)}:

\playgroundlink{https://www.kurt-lang.org/\#file=theories/set.kurt\&line=448}
\begin{lstlisting}[firstnumber=448, basicstyle=\ttfamily\scriptsize]
def replacement(%F)  (*\kc{2}{$\Leftrightarrow$}*)  (*\kc{1}{$\forall$}*) A (((*\kc{1}{$\forall$}*) x (*\kc{2}{$\in$}*) A (*\kc{1}{$\exists$}*)! y (sub $p (x, y) %F))  (*\kc{2}{$\Rightarrow$}*)  (*\kc{1}{$\exists$}*) B (*\kc{1}{$\forall$}*) y (y (*\kc{2}{$\in$}*) B (*\kc{2}{$\Leftrightarrow$}*) (*\kc{1}{$\exists$}*) x (*\kc{2}{$\in$}*) A (sub $p (x, y) %F)))   "replacement"
\end{lstlisting}

\noindent A file that needs replacement says \texttt{use replacement(\%F)} once. Since \texttt{\%F} is a formula
variable, this one line assumes replacement for every formula. A step that uses it gets its formula as
the value of \texttt{\%F}, as for any rule. As for the
axiom of choice, \texttt{kurt --foundation} then names that line for every result that rests on it.

For some of what higher-order logic offers, we do not yet know how to provide it in Kurt without giving up
its first-order logic: $\lambda$-terms (for now, a function is written as a set-builder expression or defined
by \texttt{def}), polymorphic statements made once, quantification over operators, equality of operators and
automatic higher-order matching.

\subsection{Higher-Order Logic as a Theory of Kurt}
\label{sec:hol-theory}

Could Kurt be the \emph{meta}-logic of higher-order logic, as Isabelle's Pure~\cite{paulson1989} or the
Edinburgh Logical Framework~\cite{harper1993lf} are for their object logics? As a deep embedding of derivability, yes. The
repository contains a prototype, \repofile{proofs/logic-encodings/hol.kurt} (150 lines). Types and terms of
the object logic are Kurt terms of two sorts. The statement \texttt{has M A} says that the object term \texttt{M} has the object type \texttt{A}
and \texttt{thm P} that the object formula \texttt{P} is derivable. The object logic is Church's, in a Hilbert style with
combinators \texttt{S}, \texttt{K}, \texttt{I} instead of $\lambda$: \texttt{Imp} and \texttt{All} are constants of types
$o \to o \to o$ and $(A \to o) \to o$ (in the file \texttt{fn o (fn o o)} and \texttt{fn (fn A o) o}),
\texttt{ap} is application and the reductions of the combinators are equations that
Kurt's own equality rewrites with. Lines 36--56 of the file state the types, the conversion and derivability:

\playgroundlink{https://www.kurt-lang.org/\#proof=OyBob2wua3VydCAtLSBzaW1wbGUgdHlwZSB0aGVvcnkgKGhpZ2hlci1vcmRlciBsb2dpYykgYXMgYW4gb2JqZWN0IHRoZW9yeSBpbiBLdXJ0Lgo7CjsgS3VydCBpcyB0aGUgbWV0YS1sYW5ndWFnZTogdHlwZXMgYW5kIHRlcm1zIG9mIHRoZSBvYmplY3QgbG9naWMgYXJlIEt1cnQgdGVybXMgKG9mIHRoZSBzb3J0cyBgdHlgIGFuZAo7IGB0bWApLCBgaGFzIE0gQWAgc2F5cyB0aGF0IHRoZSBvYmplY3QgdGVybSBNIGhhcyB0aGUgb2JqZWN0IHR5cGUgQSwgYW5kIGB0aG0gUGAgdGhhdCB0aGUgb2JqZWN0CjsgZm9ybXVsYSBQIGlzIGRlcml2YWJsZS4gVGhlIG9iamVjdCBsb2dpYyBpcyBDaHVyY2gncyBzaW1wbGUgdHlwZSB0aGVvcnkgaW4gYSBIaWxiZXJ0IHN0eWxlIHdpdGgKOyBjb21iaW5hdG9ycyAoUywgSywgSSksIHNvIGl0IG5lZWRzIG5vIGJpbmRlciBvZiBpdHMgb3duOiBgSW1wIDogbyAtPiBvIC0-IG9gIGFuZAo7IGBBbGwgOiAoQSAtPiBvKSAtPiBvYCBhcmUgY29uc3RhbnRzLCBgYXAgTSBOYCBpcyBhcHBsaWNhdGlvbi4gQ29udmVyc2lvbiBpcyBLdXJ0J3MgZXF1YWxpdHkuCjsKOyBXaGF0IHRoaXMgcHJvdG90eXBlIGlzIGFuZCBpcyBub3QgKDIwMjYtMTAtMzApLiBJdCBoYXMgdGhlIHR5cGluZyBvZiBzaW1wbGUgdHlwZSB0aGVvcnkgd2l0aCB0aGUKOyB0eXBlcyBhcyB0ZXJtcyAoYGhhc2ApLCB0aGUgY29ubmVjdGl2ZSBhbmQgdGhlIHF1YW50aWZpZXIgb2YgZXZlcnkgdHlwZSwgZGVyaXZhYmlsaXR5IGJ5IG1vZHVzIHBvbmVucywgdGhlCjsgYXhpb21zIEsgYW5kIFMsIGluc3RhbnRpYXRpb24gYW5kIGdlbmVyYWxpemF0aW9uLCBhbmQgY29tYmluYXRvcnMgaW4gcGxhY2Ugb2YgbGFtYmRhIHRlcm1zLCBzbyBubyBiaW5kZXIgb2YKOyB0aGUgb2JqZWN0IGxvZ2ljIGlzIG5lZWRlZCAoYSBuYW1lZCBsYW1iZGEgd291bGQgbmVlZCBpbmR1Y3Rpb24gb3ZlciBhIGJpbmRlciBib3Jyb3dlZCBmcm9tIEt1cnQsIHNlZQo7IGRvYy9rdXJ0LWN1cnJlbnQtbGltaXRzLm1kIHNlY3Rpb24gMikuIEl0IGxhY2tzIGVxdWFsaXR5LCBleHRlbnNpb25hbGl0eSwgaW5maW5pdHkgYW5kIGNob2ljZSwgYW5kIHRoZQo7IHJ1bGVzIGZvciB0aGUgb3RoZXIgY29ubmVjdGl2ZXMsIHdoaWNoIGFyZSBkZWZpbmVkIGFzIGluIENodXJjaCdzIHN5c3RlbS4gImFsbC1pbnRybyIgaGFzIEt1cnQncyBvd24KOyBxdWFudGlmaWVyIG92ZXIgdGhlIG9iamVjdCB0ZXJtcyBpbiBpdHMgcHJlbWlzZSAoYW4gb21lZ2EtcnVsZSk6IGEgS3VydCBwcm9vZiBvZiB0aGUgcHJlbWlzZSBpcyBhIGBsZXRgCjsgYmxvY2ssIHdoaWNoIGlzIHVuaWZvcm0gaW4gdGhlIGFyYml0cmFyeSB0ZXJtLCBzbyBldmVyeSB0aGVvcmVtIEt1cnQgZGVyaXZlcyBpcyBkZXJpdmFibGUgaW4gdGhlIG9iamVjdAo7IGxvZ2ljIC0tIHRoZSBjb252ZXJzZSBkaXJlY3Rpb24gKHRoYXQgYHRobWAgaXMgKmV4YWN0bHkqIGRlcml2YWJpbGl0eSkgd291bGQgbmVlZCB0aGUgbGVhc3QgcmVsYXRpb24KOyBjbG9zZWQgdW5kZXIgdGhlIHJ1bGVzLCB3aGljaCBLdXJ0IGNhbm5vdCBzdGF0ZSAobm8gaW5kdWN0aXZlIGRlZmluaXRpb25zKS4KbG9hZCBwcm9wb3NpdGlvbmFsLCBlcXVhbGl0eSwgbG9naWMKCnNvcnQgdHksIHRtCm5vdGF0aW9uIGZuX18sIGFwX18sIGhhc19fLCB0aG1fCnByb3AgaGFzX18gMCwgdGhtXyAwCmNvbnN0IG8sIGksIGZuLCBhcCwgSW1wLCBBbGwsIEssIFMsIEksIGhhcywgdGhtCnR5IG8sIGkKdHkgZm5fXyAwIDEgMgp0bSBhcF9fIDAgMSAyLCBJbXAsIEFsbCwgSywgUywgSQp0bSBoYXNfXyAxLCB0aG1fIDEKdHkgaGFzX18gMgp2YXIgQSwgQiwgQwp0eSBBLCBCLCBDCnZhciBQLCBRLCBSLCBNLCBOLCBGLCBHCnRtIFAsIFEsIFIsIE0sIE4sIEYsIEcKCjsgdGhlIHR5cGVzIG9mIHRoZSBjb25zdGFudHMgYW5kIG9mIGFuIGFwcGxpY2F0aW9uCnVzZSBoYXMgSW1wIChmbiBvIChmbiBvIG8pKSAgICAgICAgICAgICAgICAgICAgICAgICAgICAgICAgICAgInQtaW1wIgp1c2UgaGFzIEFsbCAoZm4gKGZuIEEgbykgbykgICAgICAgICAgICAgICAgICAgICAgICAgICAgICAgICAgICJ0LWFsbCIKdXNlIGhhcyBLIChmbiBBIChmbiBCIEEpKSAgICAgICAgICAgICAgICAgICAgICAgICAgICAgICAgICAgICAidC1LIgp1c2UgaGFzIFMgKGZuIChmbiBBIChmbiBCIEMpKSAoZm4gKGZuIEEgQikgKGZuIEEgQykpKSAgICAgICAgICJ0LVMiCnVzZSBoYXMgSSAoZm4gQSBBKSAgICAgICAgICAgICAgICAgICAgICAgICAgICAgICAgICAgICAgICAgICAgInQtSSIKdXNlIGhhcyBNIChmbiBBIEIpIGFuZCBoYXMgTiBBIGltcGxpZXMgaGFzIChhcCBNIE4pIEIgICAgICAgICAidC1hcCIKCjsgdGhlIGltcGxpY2F0aW9uIG9mIHRoZSBvYmplY3QgbG9naWMsIHdyaXR0ZW4gaEltcChQLCBRKQppbmxpbmUgaEltcCgkUCwgJFEpID0gYXAgKGFwIEltcCAkUCkgJFEKCjsgY29udmVyc2lvbjogdGhlIHJlZHVjdGlvbnMgb2YgdGhlIGNvbWJpbmF0b3JzIGFyZSBlcXVhdGlvbnMsIEt1cnQncyBvd24gZXF1YWxpdHkgcmV3cml0ZXMgd2l0aCB0aGVtCnVzZSBhcCBJIE0gPSBNICAgICAgICAgICAgICAgICAgICAgICAgICAgICAgICAgICAgICAgICAgICAgICAgInJlZC1JIgp1c2UgYXAgKGFwIEsgTSkgTiA9IE0gICAgICAgICAgICAgICAgICAgICAgICAgICAgICAgICAgICAgICAgICJyZWQtSyIKdXNlIGFwIChhcCAoYXAgUyBGKSBHKSBNID0gYXAgKGFwIEYgTSkgKGFwIEcgTSkgICAgICAgICAgICAgICAicmVkLVMiCgo7IGRlcml2YWJpbGl0eSwgSGlsYmVydCBzdHlsZQp1c2UgaGFzIFAgbyBhbmQgaGFzIFEgbyBpbXBsaWVzIHRobSAoaEltcChQLCBoSW1wKFEsIFApKSkgICAgICAgICAgICAgICAgICAgICAgICAgICAgICAgICAgICAgICAgICAgICAgICAgICJheC1LIgp1c2UgaGFzIFAgbyBhbmQgaGFzIFEgbyBhbmQgaGFzIFIgbyBpbXBsaWVzIHRobSAoaEltcChoSW1wKFAsIGhJbXAoUSwgUikpLCBoSW1wKGhJbXAoUCwgUSksIGhJbXAoUCwgUikpKSkgICAiYXgtUyIKdXNlIHRobSAoaEltcChQLCBRKSkgYW5kIHRobSBQIGltcGxpZXMgdGhtIFEgICAgICAgICAgICAgICAgICAgICAgICAgICAgICAgICAgICAgICAgICAgICAgICAgICAgICAgICAgICAgICJtcCIKdXNlIHRobSAoYXAgQWxsIEYpIGFuZCBoYXMgRiAoZm4gQSBvKSBhbmQgaGFzIE4gQSBpbXBsaWVzIHRobSAoYXAgRiBOKSAgICAgICAgICAgICAgICAgICAgICAgICAgICAgICAgICAgICJhbGwtZWxpbSIKdXNlIGhhcyBGIChmbiBBIG8pIGFuZCAoZm9yYWxsIChoYXMgTSBBKSB0aG0gKGFwIEYgTSkpIGltcGxpZXMgdGhtIChhcCBBbGwgRikgICAgICAgICAgICAgICAgICAgICAgICAgICAgICJhbGwtaW50cm8iCgo7IC0tLS0gZGVyaXZlZCBydWxlcyBhbmQgYSB0aGVvcmVtIC0tLS0KOyBhbiBpbXBsaWNhdGlvbiBvZiB0d28gZm9ybXVsYXMgaXMgYSBmb3JtdWxhCnNob3cgaGFzIFAgbyBhbmQgaGFzIFEgbyBpbXBsaWVzIGhhcyAoaEltcChQLCBRKSkgbyAgICAgICAgICAgICAgICAgICAgICAgICAgICAgICAgICAgICAgICAgInQtaEltcCIKcHJvb2YKICAgIGFzc3VtZSBoYXMgUCBvIGFuZCBoYXMgUSBvCiAgICAgICAgaGFzIEltcCAoZm4gbyAoZm4gbyBvKSkKICAgICAgICBoYXMgKGFwIEltcCBQKSAoZm4gbyBvKQogICAgICAgIGhhcyAoYXAgKGFwIEltcCBQKSBRKSBvCnFlZAoKOyB8LSBQIC0-IFAsIGZyb20gUyBhbmQgSwpzaG93IGhhcyBQIG8gaW1wbGllcyB0aG0gKGhJbXAoUCwgUCkpICAgICAgICAgICAgICAgICAgICAgICAgICAgICAgICAgICAgICAgICAgICAgICAgICAgICAgICJob2wtaWRlbnRpdHkiCnByb29mCiAgICBhc3N1bWUgaGFzIFAgbwogICAgICAgIGhhcyAoaEltcChQLCBQKSkgbwogICAgICAgIGhhcyAoaEltcChQLCBoSW1wKFAsIFApKSkgbwogICAgICAgIGhhcyAoaEltcChoSW1wKFAsIFApLCBQKSkgbwogICAgICAgIHRobSAoaEltcChoSW1wKFAsIGhJbXAoaEltcChQLCBQKSwgUCkpLCBoSW1wKGhJbXAoUCwgaEltcChQLCBQKSksIGhJbXAoUCwgUCkpKSkKICAgICAgICB0aG0gKGhJbXAoUCwgaEltcChoSW1wKFAsIFApLCBQKSkpCiAgICAgICAgdGhtIChoSW1wKGhJbXAoUCwgaEltcChQLCBQKSksIGhJbXAoUCwgUCkpKQogICAgICAgIHRobSAoaEltcChQLCBoSW1wKFAsIFApKSkKICAgICAgICB0aG0gKGhJbXAoUCwgUCkpCnFlZAoKOyB8LSBmb3JhbGwgcC4gcCAtPiBwLCB3aXRoIHRoZSBwcmVkaWNhdGUgKFMgSW1wKSBJLCB0aGF0IGlzICBwIHwtPiBJbXAgcCAoSSBwKTogIHRoZSBxdWFudGlmaWVyCnNob3cgdGhtIChhcCBBbGwgKGFwIChhcCBTIEltcCkgSSkpICAgICAgICAgICAgICAgICAgICAgICAgICAgICAgICAgICAgICAgICAgICAgICAgICAgICAgICAgImhvbC1mb3JhbGwtaWRlbnRpdHkiCnByb29mCiAgICBoYXMgUyAoZm4gKGZuIG8gKGZuIG8gbykpIChmbiAoZm4gbyBvKSAoZm4gbyBvKSkpCiAgICBoYXMgKGFwIFMgSW1wKSAoZm4gKGZuIG8gbykgKGZuIG8gbykpCiAgICBoYXMgSSAoZm4gbyBvKQogICAgaGFzIChhcCAoYXAgUyBJbXApIEkpIChmbiBvIG8pCiAgICBsZXQgeCB3aXRoIGhhcyB4IG8KICAgICAgICB0aG0gKGhJbXAoeCwgeCkpCiAgICAgICAgYXAgKGFwIChhcCBTIEltcCkgSSkgeCA9IGFwIChhcCBJbXAgeCkgKGFwIEkgeCkKICAgICAgICBhcCBJIHggPSB4CiAgICAgICAgYXAgKGFwIChhcCBTIEltcCkgSSkgeCA9IGFwIChhcCBJbXAgeCkgeAogICAgICAgIHRobSAoYXAgKGFwIChhcCBTIEltcCkgSSkgeCkKICAgIHRobSAoYXAgQWxsIChhcCAoYXAgUyBJbXApIEkpKQpxZWQKCjsgdGhlIHF1YW50aWZpZXIgaGFzIHRoZSB0eXBlIG9mIGV2ZXJ5IGtpbmQgb2YgcHJlZGljYXRlLCBhbHNvIG9mIHByZWRpY2F0ZXMgb2YgcHJlZGljYXRlcyAoc2Vjb25kIG9yZGVyKQpoYXMgQWxsIChmbiAoZm4gKGZuIGkgbykgbykgbykKaGFzIEFsbCAoZm4gKGZuIChmbiAoZm4gaSBvKSBvKSBvKSBvKQoKOyAtLS0tIGluZHVjdGlvbiBvdmVyIHRoZSB0aGVvcmVtcyAodG9kbyAxMTkpIC0tLS0KOyBgdGhtYCBpcyBkZXJpdmFiaWxpdHk6IHRoZSBsZWFzdCByZWxhdGlvbiBjbG9zZWQgdW5kZXIgdGhlIGZpdmUgcnVsZXMgYWJvdmUuIFNvIGEgcHJvcGVydHkgzqYgb2YKOyBvYmplY3QgZm9ybXVsYXMgKGEgc3RhdGVtZW50IHdpdGggdGhlIGhvbGUgYCRwYCkgdGhhdCBldmVyeSBheGlvbSBoYXMgYW5kIHRoYXQgZXZlcnkgcnVsZSBrZWVwcwo7IGhvbGRzIG9mIGV2ZXJ5IHRoZW9yZW0gLS0gb25lIHByZW1pc2UgcGVyIHJ1bGUsICJhbGwtaW50cm8iJ3Mgd2l0aCB0aGUgaHlwb3RoZXNpcyBmb3IgZXZlcnkgYGFwIEYgTWAuCjsgU291bmQgaW4gdGhlIG1vZGVsIHdoZXJlIGB0aG1gIGlzIGRlcml2YWJpbGl0eSAoYW4gaW5kdWN0aXZlIGRlZmluaXRpb24sIGFsc28gd2l0aCB0aGUgaW5maW5pdGFyeQo7ICJhbGwtaW50cm8iKTsgaXQgaXMgYSBgdXNlYCwgYW4gYXhpb20gYWJvdXQgYHRobWAsIGFzIHRoZSBydWxlcyB0aGVtc2VsdmVzIGFyZS4KdXNlICjiiIAgUCDiiIAgUSAoaGFzIFAgbyDiiKcgaGFzIFEgbyDih5Igc3ViICRwIChoSW1wKFAsIGhJbXAoUSwgUCkpKSAlzqYpKSDiiKcKICAgICjiiIAgUCDiiIAgUSDiiIAgUiAoaGFzIFAgbyDiiKcgaGFzIFEgbyDiiKcgaGFzIFIgbyDih5Igc3ViICRwIChoSW1wKGhJbXAoUCwgaEltcChRLCBSKSksIGhJbXAoaEltcChQLCBRKSwgaEltcChQLCBSKSkpKSAlzqYpKSDiiKcKICAgICjiiIAgUCDiiIAgUSAoKHN1YiAkcCAoaEltcChQLCBRKSkgJc6mKSDiiKcgKHN1YiAkcCBQICXOpikg4oeSIHN1YiAkcCBRICXOpikpIOKIpwogICAgKOKIgCBGIOKIgCBOIOKIgCBBICgoc3ViICRwIChhcCBBbGwgRikgJc6mKSDiiKcgaGFzIEYgKGZuIEEgbykg4oinIGhhcyBOIEEg4oeSIHN1YiAkcCAoYXAgRiBOKSAlzqYpKSDiiKcKICAgICjiiIAgRiDiiIAgQSAoaGFzIEYgKGZuIEEgbykg4oinICjiiIAgTSAoaGFzIE0gQSDih5Igc3ViICRwIChhcCBGIE0pICXOpikpIOKHkiBzdWIgJHAgKGFwIEFsbCBGKSAlzqYpKSAg4oeSCiAgICDiiIAgJHEgKHRobSAkcSDih5Igc3ViICRwICRxICXOpikgICAgICAgICAgICAgICAgICAgICAgICAgICAgICAgICAgICAgICAgICAgICAgICAgICAidGhtLWluZCIKCjsgQSB1c2U6IGV2ZXJ5IHRoZW9yZW0gaXMgYSBmb3JtdWxhLCBgdGhtIHEg4oeSIGhhcyBxIG9gLiBJdHMgIm1wIiBjYXNlIG5lZWRzIHRoZSBpbnZlcnNpb24gb2YgdGhlCjsgdHlwaW5nIG9mIGFuIGltcGxpY2F0aW9uIC0tIHRydWUgd2hlcmUgYGhhc2AgaXMgdGhlIGxlYXN0IHJlbGF0aW9uIGNsb3NlZCB1bmRlciBpdHMgcnVsZXMgKG9ubHkKOyAidC1pbXAiIHR5cGVzIGBJbXBgKSwgYW4gYXNzdW1wdGlvbiBvZiB0aGUgc2FtZSBraW5kIGFzICJ0aG0taW5kIiwgc3RhdGVkIGhlcmUgYXMgb25lLgp1c2UgaGFzIChoSW1wKFAsIFEpKSBvICBpbXBsaWVzICBoYXMgUSBvICAgICAgICAgICAgICAgICAgICAgICAgICAgICAgICAgICAgICAgICAgICAidC1pbXAtaW52IgpzaG93IOKIgCBxICh0aG0gcSDih5IgaGFzIHEgbykgICAgICAgICAgICAgICAgICAgICAgICAgICAgICAgICAgICAgICAgICAgICAgICAgICAgICAgICAgInRobS1mb3JtdWxhIgpwcm9vZgogICAgbGV0IGEsIGIKICAgICAgICBhc3N1bWUgaGFzIGEgbyDiiKcgaGFzIGIgbwogICAgICAgICAgICBoYXMgKGhJbXAoYiwgYSkpIG8KICAgICAgICAgICAgaGFzIChoSW1wKGEsIGhJbXAoYiwgYSkpKSBvCiAgICDiiIAgYSDiiIAgYiAoaGFzIGEgbyDiiKcgaGFzIGIgbyDih5IgaGFzIChoSW1wKGEsIGhJbXAoYiwgYSkpKSBvKQogICAgbGV0IGEsIGIsIGMKICAgICAgICBhc3N1bWUgaGFzIGEgbyDiiKcgaGFzIGIgbyDiiKcgaGFzIGMgbwogICAgICAgICAgICBoYXMgKGhJbXAoYiwgYykpIG8KICAgICAgICAgICAgaGFzIChoSW1wKGEsIGhJbXAoYiwgYykpKSBvCiAgICAgICAgICAgIGhhcyAoaEltcChhLCBiKSkgbwogICAgICAgICAgICBoYXMgKGhJbXAoYSwgYykpIG8KICAgICAgICAgICAgaGFzIChoSW1wKGhJbXAoYSwgYiksIGhJbXAoYSwgYykpKSBvCiAgICAgICAgICAgIGhhcyAoaEltcChoSW1wKGEsIGhJbXAoYiwgYykpLCBoSW1wKGhJbXAoYSwgYiksIGhJbXAoYSwgYykpKSkgbwogICAg4oiAIGEg4oiAIGIg4oiAIGMgKGhhcyBhIG8g4oinIGhhcyBiIG8g4oinIGhhcyBjIG8g4oeSIGhhcyAoaEltcChoSW1wKGEsIGhJbXAoYiwgYykpLCBoSW1wKGhJbXAoYSwgYiksIGhJbXAoYSwgYykpKSkgbykKICAgIGxldCBhLCBiCiAgICAgICAgYXNzdW1lIGhhcyAoaEltcChhLCBiKSkgbyDiiKcgaGFzIGEgbwogICAgICAgICAgICBoYXMgKGhJbXAoYSwgYikpIG8KICAgICAgICAgICAgaGFzIGIgbwogICAg4oiAIGEg4oiAIGIgKGhhcyAoaEltcChhLCBiKSkgbyDiiKcgaGFzIGEgbyDih5IgaGFzIGIgbykKICAgIGxldCBmLCB0LCBuCiAgICAgICAgYXNzdW1lIGhhcyAoYXAgQWxsIGYpIG8g4oinIGhhcyBmIChmbiB0IG8pIOKIpyBoYXMgbiB0CiAgICAgICAgICAgIGhhcyAoYXAgZiBuKSBvCiAgICDiiIAgZiDiiIAgdCDiiIAgbiAoaGFzIChhcCBBbGwgZikgbyDiiKcgaGFzIGYgKGZuIHQgbykg4oinIGhhcyBuIHQg4oeSIGhhcyAoYXAgZiBuKSBvKQogICAgbGV0IHQsIGYKICAgICAgICBhc3N1bWUgaGFzIGYgKGZuIHQgbykg4oinIOKIgCBtIChoYXMgbSB0IOKHkiBoYXMgKGFwIGYgbSkgbykKICAgICAgICAgICAgaGFzIEFsbCAoZm4gKGZuIHQgbykgbykKICAgICAgICAgICAgaGFzIChhcCBBbGwgZikgbwogICAg4oiAIHQg4oiAIGYgKGhhcyBmIChmbiB0IG8pIOKIpyDiiIAgbSAoaGFzIG0gdCDih5IgaGFzIChhcCBmIG0pIG8pIOKHkiBoYXMgKGFwIEFsbCBmKSBvKQogICAg4oiAIHEgKHRobSBxIOKHkiBoYXMgcSBvKSAgICAgICAgICAgICAgICAgICAgICAgICAgICAgICAgICAgICAgICAgICAgICAgICAgICAgICAgICAgOyB0aG0taW5kCnFlZAo}
\begin{lstlisting}[firstnumber=36, basicstyle=\ttfamily\scriptsize]
use has Imp (fn o (fn o o))                                   "t-imp"
use has All (fn (fn A o) o)                                   "t-all"
use has K (fn A (fn B A))                                     "t-K"
use has S (fn (fn A (fn B C)) (fn (fn A B) (fn A C)))         "t-S"
use has I (fn A A)                                            "t-I"
use has M (fn A B) and has N A implies has (ap M N) B         "t-ap"

; the implication of the object logic, written hImp(P, Q)
inline hImp($P, $Q) = ap (ap Imp $P) $Q

; conversion: the reductions of the combinators are equations, Kurt's own equality rewrites with them
use ap I M = M                                                "red-I"
use ap (ap K M) N = M                                         "red-K"
use ap (ap (ap S F) G) M = ap (ap F M) (ap G M)               "red-S"

; derivability, Hilbert style
use has P o and has Q o implies thm (hImp(P, hImp(Q, P)))                                                  "ax-K"
use has P o and has Q o and has R o implies thm (hImp(hImp(P, hImp(Q, R)), hImp(hImp(P, Q), hImp(P, R))))   "ax-S"
use thm (hImp(P, Q)) and thm P implies thm Q                                                              "mp"
use thm (ap All F) and has F (fn A o) and has N A implies thm (ap F N)                                    "all-elim"
use has F (fn A o) and (forall (has M A) thm (ap F M)) implies thm (ap All F)                             "all-intro"
\end{lstlisting}

Every inference of the object logic is then one line of a Kurt proof. Kurt proves $\vdash p\to p$ from the axioms \texttt{K} and
\texttt{S} and modus ponens. It proves $\vdash\forall p.\,p\to p$ with the quantifier applied to the predicate
$\mathsf{S}\,\mathsf{Imp}\,\mathsf{I}$ (in the file \texttt{ap (ap S Imp) I}), whose application to an arbitrary $x$ of type $o$ reduces to $x\to x$. Lines 82--96 of the file are this proof:

\playgroundlink{https://www.kurt-lang.org/\#proof=OyBob2wua3VydCAtLSBzaW1wbGUgdHlwZSB0aGVvcnkgKGhpZ2hlci1vcmRlciBsb2dpYykgYXMgYW4gb2JqZWN0IHRoZW9yeSBpbiBLdXJ0Lgo7CjsgS3VydCBpcyB0aGUgbWV0YS1sYW5ndWFnZTogdHlwZXMgYW5kIHRlcm1zIG9mIHRoZSBvYmplY3QgbG9naWMgYXJlIEt1cnQgdGVybXMgKG9mIHRoZSBzb3J0cyBgdHlgIGFuZAo7IGB0bWApLCBgaGFzIE0gQWAgc2F5cyB0aGF0IHRoZSBvYmplY3QgdGVybSBNIGhhcyB0aGUgb2JqZWN0IHR5cGUgQSwgYW5kIGB0aG0gUGAgdGhhdCB0aGUgb2JqZWN0CjsgZm9ybXVsYSBQIGlzIGRlcml2YWJsZS4gVGhlIG9iamVjdCBsb2dpYyBpcyBDaHVyY2gncyBzaW1wbGUgdHlwZSB0aGVvcnkgaW4gYSBIaWxiZXJ0IHN0eWxlIHdpdGgKOyBjb21iaW5hdG9ycyAoUywgSywgSSksIHNvIGl0IG5lZWRzIG5vIGJpbmRlciBvZiBpdHMgb3duOiBgSW1wIDogbyAtPiBvIC0-IG9gIGFuZAo7IGBBbGwgOiAoQSAtPiBvKSAtPiBvYCBhcmUgY29uc3RhbnRzLCBgYXAgTSBOYCBpcyBhcHBsaWNhdGlvbi4gQ29udmVyc2lvbiBpcyBLdXJ0J3MgZXF1YWxpdHkuCjsKOyBXaGF0IHRoaXMgcHJvdG90eXBlIGlzIGFuZCBpcyBub3QgKDIwMjYtMTAtMzApLiBJdCBoYXMgdGhlIHR5cGluZyBvZiBzaW1wbGUgdHlwZSB0aGVvcnkgd2l0aCB0aGUKOyB0eXBlcyBhcyB0ZXJtcyAoYGhhc2ApLCB0aGUgY29ubmVjdGl2ZSBhbmQgdGhlIHF1YW50aWZpZXIgb2YgZXZlcnkgdHlwZSwgZGVyaXZhYmlsaXR5IGJ5IG1vZHVzIHBvbmVucywgdGhlCjsgYXhpb21zIEsgYW5kIFMsIGluc3RhbnRpYXRpb24gYW5kIGdlbmVyYWxpemF0aW9uLCBhbmQgY29tYmluYXRvcnMgaW4gcGxhY2Ugb2YgbGFtYmRhIHRlcm1zLCBzbyBubyBiaW5kZXIgb2YKOyB0aGUgb2JqZWN0IGxvZ2ljIGlzIG5lZWRlZCAoYSBuYW1lZCBsYW1iZGEgd291bGQgbmVlZCBpbmR1Y3Rpb24gb3ZlciBhIGJpbmRlciBib3Jyb3dlZCBmcm9tIEt1cnQsIHNlZQo7IGRvYy9rdXJ0LWN1cnJlbnQtbGltaXRzLm1kIHNlY3Rpb24gMikuIEl0IGxhY2tzIGVxdWFsaXR5LCBleHRlbnNpb25hbGl0eSwgaW5maW5pdHkgYW5kIGNob2ljZSwgYW5kIHRoZQo7IHJ1bGVzIGZvciB0aGUgb3RoZXIgY29ubmVjdGl2ZXMsIHdoaWNoIGFyZSBkZWZpbmVkIGFzIGluIENodXJjaCdzIHN5c3RlbS4gImFsbC1pbnRybyIgaGFzIEt1cnQncyBvd24KOyBxdWFudGlmaWVyIG92ZXIgdGhlIG9iamVjdCB0ZXJtcyBpbiBpdHMgcHJlbWlzZSAoYW4gb21lZ2EtcnVsZSk6IGEgS3VydCBwcm9vZiBvZiB0aGUgcHJlbWlzZSBpcyBhIGBsZXRgCjsgYmxvY2ssIHdoaWNoIGlzIHVuaWZvcm0gaW4gdGhlIGFyYml0cmFyeSB0ZXJtLCBzbyBldmVyeSB0aGVvcmVtIEt1cnQgZGVyaXZlcyBpcyBkZXJpdmFibGUgaW4gdGhlIG9iamVjdAo7IGxvZ2ljIC0tIHRoZSBjb252ZXJzZSBkaXJlY3Rpb24gKHRoYXQgYHRobWAgaXMgKmV4YWN0bHkqIGRlcml2YWJpbGl0eSkgd291bGQgbmVlZCB0aGUgbGVhc3QgcmVsYXRpb24KOyBjbG9zZWQgdW5kZXIgdGhlIHJ1bGVzLCB3aGljaCBLdXJ0IGNhbm5vdCBzdGF0ZSAobm8gaW5kdWN0aXZlIGRlZmluaXRpb25zKS4KbG9hZCBwcm9wb3NpdGlvbmFsLCBlcXVhbGl0eSwgbG9naWMKCnNvcnQgdHksIHRtCm5vdGF0aW9uIGZuX18sIGFwX18sIGhhc19fLCB0aG1fCnByb3AgaGFzX18gMCwgdGhtXyAwCmNvbnN0IG8sIGksIGZuLCBhcCwgSW1wLCBBbGwsIEssIFMsIEksIGhhcywgdGhtCnR5IG8sIGkKdHkgZm5fXyAwIDEgMgp0bSBhcF9fIDAgMSAyLCBJbXAsIEFsbCwgSywgUywgSQp0bSBoYXNfXyAxLCB0aG1fIDEKdHkgaGFzX18gMgp2YXIgQSwgQiwgQwp0eSBBLCBCLCBDCnZhciBQLCBRLCBSLCBNLCBOLCBGLCBHCnRtIFAsIFEsIFIsIE0sIE4sIEYsIEcKCjsgdGhlIHR5cGVzIG9mIHRoZSBjb25zdGFudHMgYW5kIG9mIGFuIGFwcGxpY2F0aW9uCnVzZSBoYXMgSW1wIChmbiBvIChmbiBvIG8pKSAgICAgICAgICAgICAgICAgICAgICAgICAgICAgICAgICAgInQtaW1wIgp1c2UgaGFzIEFsbCAoZm4gKGZuIEEgbykgbykgICAgICAgICAgICAgICAgICAgICAgICAgICAgICAgICAgICJ0LWFsbCIKdXNlIGhhcyBLIChmbiBBIChmbiBCIEEpKSAgICAgICAgICAgICAgICAgICAgICAgICAgICAgICAgICAgICAidC1LIgp1c2UgaGFzIFMgKGZuIChmbiBBIChmbiBCIEMpKSAoZm4gKGZuIEEgQikgKGZuIEEgQykpKSAgICAgICAgICJ0LVMiCnVzZSBoYXMgSSAoZm4gQSBBKSAgICAgICAgICAgICAgICAgICAgICAgICAgICAgICAgICAgICAgICAgICAgInQtSSIKdXNlIGhhcyBNIChmbiBBIEIpIGFuZCBoYXMgTiBBIGltcGxpZXMgaGFzIChhcCBNIE4pIEIgICAgICAgICAidC1hcCIKCjsgdGhlIGltcGxpY2F0aW9uIG9mIHRoZSBvYmplY3QgbG9naWMsIHdyaXR0ZW4gaEltcChQLCBRKQppbmxpbmUgaEltcCgkUCwgJFEpID0gYXAgKGFwIEltcCAkUCkgJFEKCjsgY29udmVyc2lvbjogdGhlIHJlZHVjdGlvbnMgb2YgdGhlIGNvbWJpbmF0b3JzIGFyZSBlcXVhdGlvbnMsIEt1cnQncyBvd24gZXF1YWxpdHkgcmV3cml0ZXMgd2l0aCB0aGVtCnVzZSBhcCBJIE0gPSBNICAgICAgICAgICAgICAgICAgICAgICAgICAgICAgICAgICAgICAgICAgICAgICAgInJlZC1JIgp1c2UgYXAgKGFwIEsgTSkgTiA9IE0gICAgICAgICAgICAgICAgICAgICAgICAgICAgICAgICAgICAgICAgICJyZWQtSyIKdXNlIGFwIChhcCAoYXAgUyBGKSBHKSBNID0gYXAgKGFwIEYgTSkgKGFwIEcgTSkgICAgICAgICAgICAgICAicmVkLVMiCgo7IGRlcml2YWJpbGl0eSwgSGlsYmVydCBzdHlsZQp1c2UgaGFzIFAgbyBhbmQgaGFzIFEgbyBpbXBsaWVzIHRobSAoaEltcChQLCBoSW1wKFEsIFApKSkgICAgICAgICAgICAgICAgICAgICAgICAgICAgICAgICAgICAgICAgICAgICAgICAgICJheC1LIgp1c2UgaGFzIFAgbyBhbmQgaGFzIFEgbyBhbmQgaGFzIFIgbyBpbXBsaWVzIHRobSAoaEltcChoSW1wKFAsIGhJbXAoUSwgUikpLCBoSW1wKGhJbXAoUCwgUSksIGhJbXAoUCwgUikpKSkgICAiYXgtUyIKdXNlIHRobSAoaEltcChQLCBRKSkgYW5kIHRobSBQIGltcGxpZXMgdGhtIFEgICAgICAgICAgICAgICAgICAgICAgICAgICAgICAgICAgICAgICAgICAgICAgICAgICAgICAgICAgICAgICJtcCIKdXNlIHRobSAoYXAgQWxsIEYpIGFuZCBoYXMgRiAoZm4gQSBvKSBhbmQgaGFzIE4gQSBpbXBsaWVzIHRobSAoYXAgRiBOKSAgICAgICAgICAgICAgICAgICAgICAgICAgICAgICAgICAgICJhbGwtZWxpbSIKdXNlIGhhcyBGIChmbiBBIG8pIGFuZCAoZm9yYWxsIChoYXMgTSBBKSB0aG0gKGFwIEYgTSkpIGltcGxpZXMgdGhtIChhcCBBbGwgRikgICAgICAgICAgICAgICAgICAgICAgICAgICAgICJhbGwtaW50cm8iCgo7IC0tLS0gZGVyaXZlZCBydWxlcyBhbmQgYSB0aGVvcmVtIC0tLS0KOyBhbiBpbXBsaWNhdGlvbiBvZiB0d28gZm9ybXVsYXMgaXMgYSBmb3JtdWxhCnNob3cgaGFzIFAgbyBhbmQgaGFzIFEgbyBpbXBsaWVzIGhhcyAoaEltcChQLCBRKSkgbyAgICAgICAgICAgICAgICAgICAgICAgICAgICAgICAgICAgICAgICAgInQtaEltcCIKcHJvb2YKICAgIGFzc3VtZSBoYXMgUCBvIGFuZCBoYXMgUSBvCiAgICAgICAgaGFzIEltcCAoZm4gbyAoZm4gbyBvKSkKICAgICAgICBoYXMgKGFwIEltcCBQKSAoZm4gbyBvKQogICAgICAgIGhhcyAoYXAgKGFwIEltcCBQKSBRKSBvCnFlZAoKOyB8LSBQIC0-IFAsIGZyb20gUyBhbmQgSwpzaG93IGhhcyBQIG8gaW1wbGllcyB0aG0gKGhJbXAoUCwgUCkpICAgICAgICAgICAgICAgICAgICAgICAgICAgICAgICAgICAgICAgICAgICAgICAgICAgICAgICJob2wtaWRlbnRpdHkiCnByb29mCiAgICBhc3N1bWUgaGFzIFAgbwogICAgICAgIGhhcyAoaEltcChQLCBQKSkgbwogICAgICAgIGhhcyAoaEltcChQLCBoSW1wKFAsIFApKSkgbwogICAgICAgIGhhcyAoaEltcChoSW1wKFAsIFApLCBQKSkgbwogICAgICAgIHRobSAoaEltcChoSW1wKFAsIGhJbXAoaEltcChQLCBQKSwgUCkpLCBoSW1wKGhJbXAoUCwgaEltcChQLCBQKSksIGhJbXAoUCwgUCkpKSkKICAgICAgICB0aG0gKGhJbXAoUCwgaEltcChoSW1wKFAsIFApLCBQKSkpCiAgICAgICAgdGhtIChoSW1wKGhJbXAoUCwgaEltcChQLCBQKSksIGhJbXAoUCwgUCkpKQogICAgICAgIHRobSAoaEltcChQLCBoSW1wKFAsIFApKSkKICAgICAgICB0aG0gKGhJbXAoUCwgUCkpCnFlZAoKOyB8LSBmb3JhbGwgcC4gcCAtPiBwLCB3aXRoIHRoZSBwcmVkaWNhdGUgKFMgSW1wKSBJLCB0aGF0IGlzICBwIHwtPiBJbXAgcCAoSSBwKTogIHRoZSBxdWFudGlmaWVyCnNob3cgdGhtIChhcCBBbGwgKGFwIChhcCBTIEltcCkgSSkpICAgICAgICAgICAgICAgICAgICAgICAgICAgICAgICAgICAgICAgICAgICAgICAgICAgICAgICAgImhvbC1mb3JhbGwtaWRlbnRpdHkiCnByb29mCiAgICBoYXMgUyAoZm4gKGZuIG8gKGZuIG8gbykpIChmbiAoZm4gbyBvKSAoZm4gbyBvKSkpCiAgICBoYXMgKGFwIFMgSW1wKSAoZm4gKGZuIG8gbykgKGZuIG8gbykpCiAgICBoYXMgSSAoZm4gbyBvKQogICAgaGFzIChhcCAoYXAgUyBJbXApIEkpIChmbiBvIG8pCiAgICBsZXQgeCB3aXRoIGhhcyB4IG8KICAgICAgICB0aG0gKGhJbXAoeCwgeCkpCiAgICAgICAgYXAgKGFwIChhcCBTIEltcCkgSSkgeCA9IGFwIChhcCBJbXAgeCkgKGFwIEkgeCkKICAgICAgICBhcCBJIHggPSB4CiAgICAgICAgYXAgKGFwIChhcCBTIEltcCkgSSkgeCA9IGFwIChhcCBJbXAgeCkgeAogICAgICAgIHRobSAoYXAgKGFwIChhcCBTIEltcCkgSSkgeCkKICAgIHRobSAoYXAgQWxsIChhcCAoYXAgUyBJbXApIEkpKQpxZWQKCjsgdGhlIHF1YW50aWZpZXIgaGFzIHRoZSB0eXBlIG9mIGV2ZXJ5IGtpbmQgb2YgcHJlZGljYXRlLCBhbHNvIG9mIHByZWRpY2F0ZXMgb2YgcHJlZGljYXRlcyAoc2Vjb25kIG9yZGVyKQpoYXMgQWxsIChmbiAoZm4gKGZuIGkgbykgbykgbykKaGFzIEFsbCAoZm4gKGZuIChmbiAoZm4gaSBvKSBvKSBvKSBvKQoKOyAtLS0tIGluZHVjdGlvbiBvdmVyIHRoZSB0aGVvcmVtcyAodG9kbyAxMTkpIC0tLS0KOyBgdGhtYCBpcyBkZXJpdmFiaWxpdHk6IHRoZSBsZWFzdCByZWxhdGlvbiBjbG9zZWQgdW5kZXIgdGhlIGZpdmUgcnVsZXMgYWJvdmUuIFNvIGEgcHJvcGVydHkgzqYgb2YKOyBvYmplY3QgZm9ybXVsYXMgKGEgc3RhdGVtZW50IHdpdGggdGhlIGhvbGUgYCRwYCkgdGhhdCBldmVyeSBheGlvbSBoYXMgYW5kIHRoYXQgZXZlcnkgcnVsZSBrZWVwcwo7IGhvbGRzIG9mIGV2ZXJ5IHRoZW9yZW0gLS0gb25lIHByZW1pc2UgcGVyIHJ1bGUsICJhbGwtaW50cm8iJ3Mgd2l0aCB0aGUgaHlwb3RoZXNpcyBmb3IgZXZlcnkgYGFwIEYgTWAuCjsgU291bmQgaW4gdGhlIG1vZGVsIHdoZXJlIGB0aG1gIGlzIGRlcml2YWJpbGl0eSAoYW4gaW5kdWN0aXZlIGRlZmluaXRpb24sIGFsc28gd2l0aCB0aGUgaW5maW5pdGFyeQo7ICJhbGwtaW50cm8iKTsgaXQgaXMgYSBgdXNlYCwgYW4gYXhpb20gYWJvdXQgYHRobWAsIGFzIHRoZSBydWxlcyB0aGVtc2VsdmVzIGFyZS4KdXNlICjiiIAgUCDiiIAgUSAoaGFzIFAgbyDiiKcgaGFzIFEgbyDih5Igc3ViICRwIChoSW1wKFAsIGhJbXAoUSwgUCkpKSAlzqYpKSDiiKcKICAgICjiiIAgUCDiiIAgUSDiiIAgUiAoaGFzIFAgbyDiiKcgaGFzIFEgbyDiiKcgaGFzIFIgbyDih5Igc3ViICRwIChoSW1wKGhJbXAoUCwgaEltcChRLCBSKSksIGhJbXAoaEltcChQLCBRKSwgaEltcChQLCBSKSkpKSAlzqYpKSDiiKcKICAgICjiiIAgUCDiiIAgUSAoKHN1YiAkcCAoaEltcChQLCBRKSkgJc6mKSDiiKcgKHN1YiAkcCBQICXOpikg4oeSIHN1YiAkcCBRICXOpikpIOKIpwogICAgKOKIgCBGIOKIgCBOIOKIgCBBICgoc3ViICRwIChhcCBBbGwgRikgJc6mKSDiiKcgaGFzIEYgKGZuIEEgbykg4oinIGhhcyBOIEEg4oeSIHN1YiAkcCAoYXAgRiBOKSAlzqYpKSDiiKcKICAgICjiiIAgRiDiiIAgQSAoaGFzIEYgKGZuIEEgbykg4oinICjiiIAgTSAoaGFzIE0gQSDih5Igc3ViICRwIChhcCBGIE0pICXOpikpIOKHkiBzdWIgJHAgKGFwIEFsbCBGKSAlzqYpKSAg4oeSCiAgICDiiIAgJHEgKHRobSAkcSDih5Igc3ViICRwICRxICXOpikgICAgICAgICAgICAgICAgICAgICAgICAgICAgICAgICAgICAgICAgICAgICAgICAgICAidGhtLWluZCIKCjsgQSB1c2U6IGV2ZXJ5IHRoZW9yZW0gaXMgYSBmb3JtdWxhLCBgdGhtIHEg4oeSIGhhcyBxIG9gLiBJdHMgIm1wIiBjYXNlIG5lZWRzIHRoZSBpbnZlcnNpb24gb2YgdGhlCjsgdHlwaW5nIG9mIGFuIGltcGxpY2F0aW9uIC0tIHRydWUgd2hlcmUgYGhhc2AgaXMgdGhlIGxlYXN0IHJlbGF0aW9uIGNsb3NlZCB1bmRlciBpdHMgcnVsZXMgKG9ubHkKOyAidC1pbXAiIHR5cGVzIGBJbXBgKSwgYW4gYXNzdW1wdGlvbiBvZiB0aGUgc2FtZSBraW5kIGFzICJ0aG0taW5kIiwgc3RhdGVkIGhlcmUgYXMgb25lLgp1c2UgaGFzIChoSW1wKFAsIFEpKSBvICBpbXBsaWVzICBoYXMgUSBvICAgICAgICAgICAgICAgICAgICAgICAgICAgICAgICAgICAgICAgICAgICAidC1pbXAtaW52IgpzaG93IOKIgCBxICh0aG0gcSDih5IgaGFzIHEgbykgICAgICAgICAgICAgICAgICAgICAgICAgICAgICAgICAgICAgICAgICAgICAgICAgICAgICAgICAgInRobS1mb3JtdWxhIgpwcm9vZgogICAgbGV0IGEsIGIKICAgICAgICBhc3N1bWUgaGFzIGEgbyDiiKcgaGFzIGIgbwogICAgICAgICAgICBoYXMgKGhJbXAoYiwgYSkpIG8KICAgICAgICAgICAgaGFzIChoSW1wKGEsIGhJbXAoYiwgYSkpKSBvCiAgICDiiIAgYSDiiIAgYiAoaGFzIGEgbyDiiKcgaGFzIGIgbyDih5IgaGFzIChoSW1wKGEsIGhJbXAoYiwgYSkpKSBvKQogICAgbGV0IGEsIGIsIGMKICAgICAgICBhc3N1bWUgaGFzIGEgbyDiiKcgaGFzIGIgbyDiiKcgaGFzIGMgbwogICAgICAgICAgICBoYXMgKGhJbXAoYiwgYykpIG8KICAgICAgICAgICAgaGFzIChoSW1wKGEsIGhJbXAoYiwgYykpKSBvCiAgICAgICAgICAgIGhhcyAoaEltcChhLCBiKSkgbwogICAgICAgICAgICBoYXMgKGhJbXAoYSwgYykpIG8KICAgICAgICAgICAgaGFzIChoSW1wKGhJbXAoYSwgYiksIGhJbXAoYSwgYykpKSBvCiAgICAgICAgICAgIGhhcyAoaEltcChoSW1wKGEsIGhJbXAoYiwgYykpLCBoSW1wKGhJbXAoYSwgYiksIGhJbXAoYSwgYykpKSkgbwogICAg4oiAIGEg4oiAIGIg4oiAIGMgKGhhcyBhIG8g4oinIGhhcyBiIG8g4oinIGhhcyBjIG8g4oeSIGhhcyAoaEltcChoSW1wKGEsIGhJbXAoYiwgYykpLCBoSW1wKGhJbXAoYSwgYiksIGhJbXAoYSwgYykpKSkgbykKICAgIGxldCBhLCBiCiAgICAgICAgYXNzdW1lIGhhcyAoaEltcChhLCBiKSkgbyDiiKcgaGFzIGEgbwogICAgICAgICAgICBoYXMgKGhJbXAoYSwgYikpIG8KICAgICAgICAgICAgaGFzIGIgbwogICAg4oiAIGEg4oiAIGIgKGhhcyAoaEltcChhLCBiKSkgbyDiiKcgaGFzIGEgbyDih5IgaGFzIGIgbykKICAgIGxldCBmLCB0LCBuCiAgICAgICAgYXNzdW1lIGhhcyAoYXAgQWxsIGYpIG8g4oinIGhhcyBmIChmbiB0IG8pIOKIpyBoYXMgbiB0CiAgICAgICAgICAgIGhhcyAoYXAgZiBuKSBvCiAgICDiiIAgZiDiiIAgdCDiiIAgbiAoaGFzIChhcCBBbGwgZikgbyDiiKcgaGFzIGYgKGZuIHQgbykg4oinIGhhcyBuIHQg4oeSIGhhcyAoYXAgZiBuKSBvKQogICAgbGV0IHQsIGYKICAgICAgICBhc3N1bWUgaGFzIGYgKGZuIHQgbykg4oinIOKIgCBtIChoYXMgbSB0IOKHkiBoYXMgKGFwIGYgbSkgbykKICAgICAgICAgICAgaGFzIEFsbCAoZm4gKGZuIHQgbykgbykKICAgICAgICAgICAgaGFzIChhcCBBbGwgZikgbwogICAg4oiAIHQg4oiAIGYgKGhhcyBmIChmbiB0IG8pIOKIpyDiiIAgbSAoaGFzIG0gdCDih5IgaGFzIChhcCBmIG0pIG8pIOKHkiBoYXMgKGFwIEFsbCBmKSBvKQogICAg4oiAIHEgKHRobSBxIOKHkiBoYXMgcSBvKSAgICAgICAgICAgICAgICAgICAgICAgICAgICAgICAgICAgICAgICAgICAgICAgICAgICAgICAgICAgOyB0aG0taW5kCnFlZAo}
\begin{lstlisting}[firstnumber=82, basicstyle=\ttfamily\scriptsize]
; |- forall p. p -> p, with the predicate (S Imp) I, that is  p |-> Imp p (I p):  the quantifier
show thm (ap All (ap (ap S Imp) I))  "hol-forall-identity"  (*\lsp{claim}*)
proof
    has S (fn (fn o (fn o o)) (fn (fn o o) (fn o o)))  (*\lsp{by t-S}*)
    has (ap S Imp) (fn (fn o o) (fn o o))         (*\lsp{by t-ap(85, t-imp)}*)
    has I (fn o o)                                (*\lsp{by t-I}*)
    has (ap (ap S Imp) I) (fn o o)                (*\lsp{by t-ap(86, 87)}*)
    let x with has x o  (*\lsp{open local scope with (possibly constrained) new constants}*)
        thm (hImp(x, x))                          (*\lsp{by hol-identity(let)}*)
        ap (ap (ap S Imp) I) x = ap (ap Imp x) (ap I x)  (*\lsp{by red-S}*)
        ap I x = x                                (*\lsp{by red-I}*)
        ap (ap (ap S Imp) I) x = ap (ap Imp x) x  (*\lsp{by equal-elim(92, 91)}*)
        thm (ap (ap (ap S Imp) I) x)              (*\lsp{by equal-elim(93, 90)}*)
    thm (ap All (ap (ap S Imp) I))                (*\lsp{by all-intro(89-94, 88)}*)
qed                                               (*\lsp{by 95}*)
\end{lstlisting}

The combinators make the terms longer, but the object logic does not need them. A named $\lambda$ can be declared as a
binder of Kurt. Then $\beta$-conversion is an equation with \texttt{sub}. The typing rule of $\lambda$ has the premise
\texttt{∀ y (has y A ⇒ has (sub x y M) B)}. The file \repofile{proofs/logic-encodings/hol-named-lambda.kurt} adds
these two axioms to the prototype. Its proof of $\vdash\forall p.\,p\to p$ quantifies over the predicate
$\lambda x.\,x\to x$ itself, so no combinator term has to be reduced:

\begin{lstlisting}[firstnumber=18, basicstyle=\ttfamily\scriptsize]
show thm (ap All (lam x (hImp(x, x))))   (*\lsp{claim}*)
proof
    let u                                (*\lsp{open local scope with (possibly constrained) new constants}*)
        assume has u o                   (*\lsp{open block with assumption}*)
            has (hImp(u, u)) o           (*\lsp{by t-hImp(21, 21)}*)
    has (lam x (hImp(x, x))) (fn o o)    (*\lsp{by t-lam(20-22)}*)
    let u with has u o                   (*\lsp{open local scope with (possibly constrained) new constants}*)
        thm (hImp(u, u))                 (*\lsp{by hol-identity(let)}*)
        thm (ap (lam x (hImp(x, x))) u)  (*\lsp{by equal-elim(beta, 25)}*)
    thm (ap All (lam x (hImp(x, x))))    (*\lsp{by all-intro(24-26, 23)}*)
qed                                      (*\lsp{by 27}*)
\end{lstlisting}

Kurt's own matching and \texttt{sub} rename the bound variables and substitute without capture. Two points of the
experiment need a comment:
\begin{enumerate}[leftmargin=1.5em]
\item \emph{Induction.} The rules make \texttt{thm} a relation that contains the theorems. That it contains
\emph{only} those needs \texttt{thm} to be the least relation closed under the rules. In Kurt such an inductive
definition is a set of axioms written with \texttt{use}. One axiom for each rule says that the relation is closed
under it. An induction schema says that the relation is the least one. The theory
\repofile{src/kurt/theories/natural.kurt} defines \texttt{Nat} in this way, with \texttt{0 in Nat},
\texttt{\$n in Nat implies \$n+1 in Nat} and the schema \texttt{induction}. Kurt does not generate the schema from the
rules, nor does it check it. The prototype states the schema for \texttt{thm} as the axiom \texttt{thm-ind}, lines
108--113: a property of object formulas that every axiom has and every rule keeps holds of every theorem. With it,
Kurt proves a statement about all theorems, that each of them has the type $o$ (lines 119--150). That a formula is
underivable still needs a model, in which every rule keeps a property that the formula lacks. Whether the object logic
is consistent is problem~8 of Section~\ref{sec:open}.

A theorem about all object terms needs an induction over the terms. With combinators it has one case for each
constructor. With the named $\lambda$, its obvious form is false. In it, the body \texttt{M} of \texttt{lam x M} occurs
also outside the binder, so Kurt reads \texttt{M} as a term in which \texttt{x} does not occur. So the case for $\lambda$ covers only the constant functions. With two
axioms that tell terms apart, Kurt derives \texttt{false} from the schema
(\repofile{doc/kurt-current-limits.md}, Section~2.5). A correct schema applies the induction hypothesis to the body
with a fresh name in place of the bound variable. Whether Kurt can state such a schema is open.
\item \emph{Generalization as an $\omega$-rule.} The premise of \texttt{all-intro} uses Kurt's own $\forall$ over all
object terms. So does the typing rule of $\lambda$. As an axiom, \texttt{all-intro} is therefore stronger than
generalization in the object logic. In the prototype, Kurt proves such a premise with a \texttt{let} block, uniform in
an arbitrary term. So each theorem Kurt derives is also derivable in the object logic. The argument is about the proofs
Kurt accepts. It holds only while nothing else proves such a premise. An induction over the object terms would prove it case
by case. Then \texttt{thm} could contain formulas that the object logic does not derive.
\end{enumerate}
The prototype checks derivations in a higher-order logic on Kurt's first-order, sorted kernel, with
combinators or with a named $\lambda$. Theorems about all derivations or all terms need induction schemas. Kurt lets a
theory state them with \texttt{use} but does not check them. For terms with a binder, the correct form is still open. We
look forward to more theories written in Kurt, by others and us, that show what else can be done this way.

\section{Search, Certificates and the Kernel}
\label{sec:trust}

Kurt checks a file (or the input of its shell) line by line. It parses each line with the declared
grammar, checks its sorts and its statement places, then evaluates the proof keywords. For a claim,
a \emph{search} looks for one step that justifies it. So that a bug in the search cannot make Kurt
accept a wrong step, Kurt separates finding a step from checking it. The search records each step it
finds as a \emph{certificate}. A separate \emph{kernel} checks the certificate without any search.
Only then is the line accepted.

\subsection{The Search}
\label{sec:search}

The search unifies the claim with the facts and the conclusions of rules, matches patterns with
\texttt{sub} by trying each place for the substituted term, strips quantifiers off with fresh names
and rewrites with equations, also with conditional ones. Most of the implementation's complexity is
in the search. It is heuristic: it looks for one step within a budget (Section~\ref{sec:cost}), so it
may miss a step that exists (Section~\ref{sec:accepted}). It cannot make Kurt accept a wrong one,
since the kernel checks each step it finds.

\subsection{Certificates}
\label{sec:certificates}

\marginnote{\texttt{cert}}The certificate of a line can be shown: the command \texttt{cert N} prints the one of line
\texttt{N}. The following file uses the induction rule of Section~\ref{sec:induction}. It states the
base case and the induction step as one fact about a property \texttt{P} of numbers (\texttt{real P
1} declares that the argument of \texttt{P} is a number, of the sort \texttt{real}). The
conclusion then follows in one step, \texttt{by induction(base-and-step)}. The last line,
\texttt{cert 5}, prints the certificate of that step:

\playgroundlink{https://www.kurt-lang.org/\#proof=bG9hZCBuYXR1cmFsCnJlYWwgUCAxCnVzZSBQKDApIGFuZCAoZm9yYWxsIG4gaW4gTmF0IChQKG4pIGltcGxpZXMgUChuICsgMSkpKSAgICJiYXNlLWFuZC1zdGVwIgoKZm9yYWxsIG4gaW4gTmF0IFAobikKY2VydCA1Cg}
\begin{lstlisting}[basicstyle=\ttfamily\scriptsize, commentstyle=\color{lsphint}, numbers=none]
This is Kurt, v0.14.1 (made by Stefan Harmeling, 2016-2026), 14764e12cfc6 (SHA-256 of kurt.py)
   1  load natural                              ; loaded
   2  real P 1                                  ; sort declared
      const P                                   ; added constant
      prop P 0                                  ; added statement places
   3  use (P 0) and (forall (n in Nat) ((P n) implies (P (n + 1)))) "base-and-step"; without proof "base-and-step"
   5  forall (n in Nat) (P n)                   ; by induction(base-and-step)
   6  cert 5
; line 5:
; goal:      `forall (n1 in Nat) (P n1)`
; rule:      `(((*\kc{1}{$\forall$}*) ($n (*\kc{2}{$\in$}*) Nat) ((sub $x $n %A) (*\kc{2}{$\Rightarrow$}*) (sub $x (1 + $n) %A))) (*\kc{2}{$\land$}*) (sub $x 0 %A)) (*\kc{2}{$\Rightarrow$}*) ((*\kc{1}{$\forall$}*) ($n in Nat) (sub $x $n %A))` (natural.kurt:48 "induction")
; read as:   premise (*\kc{2}{$\Rightarrow$}*) conclusion
; values:    %A := `P $x`
; premise:   `(P 0) and (forall (n2 in Nat) ((P n2) implies (P (1 + n2))))` (line 3 "base-and-step")
; kernel:    checked
Proof checked
\end{lstlisting}

A certificate holds what the kernel needs to check the step. It always begins with
the \texttt{goal} and ends with the \texttt{kernel}'s verdict. The entries between depend on the kind of
step. A step by a rule, as here, has the \texttt{rule} (\texttt{induction}, \theoryline{natural.kurt}{48}{line~48} of \theoryfile{natural.kurt}),
how it was \texttt{read as} (here premise $\Rightarrow$ conclusion, else as a fact), the \texttt{values} of its variables (\texttt{\%A := `P \$x`}, so \texttt{sub \$x \$n
\%A} is \texttt{P \$n}) and the facts covering the \texttt{premise} (line~3). The rule is printed in Kurt's normal
form (Section~\ref{sec:grammar}), with the conjuncts reordered and \texttt{1 + \$n} for \texttt{\$n+1}. A step by a
closed block has instead the block rule (\texttt{by}), the \texttt{last line} of the block and, for a \texttt{pick}, the
fact of the witness (\texttt{picked}). The other steps (\texttt{true}, the calculator's steps and admitted
\texttt{todo} steps) name only how they were made (\texttt{by}). An $n$-ary \texttt{case} also names the disjunction it splits.
Table~\ref{tab:kernel} lists what the kernel asks about each entry.

\begin{table}[htbp]
\centering\footnotesize\setlength{\tabcolsep}{4pt}\renewcommand{\arraystretch}{1.12}
\begin{tabular}{@{}>{\raggedright\arraybackslash}p{0.16\linewidth}>{\raggedright\arraybackslash}p{0.80\linewidth}@{}}
\toprule
entry & what the kernel asks \\
\midrule
\multicolumn{2}{@{}l}{\emph{a step by a rule}} \\
\texttt{goal} & Is the instance of the rule's conclusion (or of the rule, read as a fact) the goal? Do only the rule's
variables get values, none of the goal's? \\
\texttt{rule} & Is it in the theory? Is a rule for every sort (with \texttt{\$\$} variables) used at one sort? \\
\texttt{read as} & Do the quantifiers it strips get the recorded fresh names? Are they fresh, without a value, and does
no value depend on them (the eigenvariable condition)? \\
\texttt{values} & Does each have the right kind (a term for \texttt{\$x}, a formula for \texttt{\%A}) and fit its sort? Is it
filled in without capture, except where the dependency criterion of Section~\ref{sec:symbols} allows it? \\
\texttt{premise} & Are the facts in the theory? Do they cover the instance of the premise? \\
\midrule
\multicolumn{2}{@{}l}{\emph{a step by a closed block}} \\
\texttt{by} & Is the goal what the block rule prescribes (\texttt{A ⇒ L} for an \texttt{assume A} block whose last
line is \texttt{L}, \texttt{∀ x L} for a \texttt{let x} block, \ldots)? Does no constant of the block escape? \\
\texttt{last line} & Is it the block's last fact? \\
\texttt{picked} & Is the witness new? Does it have the sort of its existential? \\
\midrule
\texttt{kernel} & the answer: \texttt{checked}, or \texttt{REJECTED} with the reason \\
\bottomrule
\end{tabular}
\caption{The entries of a certificate, as \texttt{cert} prints them, and what the kernel asks about each.}
\label{tab:kernel}
\end{table}

\marginnote{\texttt{.kurtc}}The certificates of a checked file are stored as JSON in a
\texttt{.kurtc} file next to it. The next check rebuilds each stored certificate against the facts
as they are, passes it to the kernel and runs the search only where that fails. A \texttt{.kurtc}
can make a check faster, but never make Kurt accept more. A test (\repofile{tests/test_kurtc.py}) writes a \texttt{.kurtc} whose
source hash matches the file but whose certificate derives \texttt{B} from \texttt{A} and
\texttt{B ⇒ A}. The kernel rejects that certificate. The search then finds no step, so the claim
fails. This is the design rule that the \texttt{.kurt} file is the only
source of truth, applied to the cache. The standard theories ship with their certificates, which
makes loading them fast.

\subsection{The Kernel}
\label{sec:kernel}

From the search, the kernel takes only the certificate. It has its own $\alpha$-equivalence, its own
substitution and its own reading of the condition of a binder such as \texttt{∀ x > 0}. It does no
unification, since the certificate gives the values of the variables. It reads the knowledge base
through a read-only view (\texttt{KernelEnv}) that does not change during a check. A test
(\repofile{tests/test_kernel_boundary.py}) fails if the kernel calls a function of the search. Another
(\repofile{tests/test_kernel_differential.py}) compares the kernel's $\alpha$-equivalence and substitution
with those of the search on generated terms. When the kernel rejects a step that the search found, Kurt
raises a \texttt{KernelError} and stops the file. Either the search proposed a step that does not
follow or the kernel refused a correct one. The bug is then in Kurt, not in the proof.
Please open an issue on GitHub (\url{https://github.com/harmeling/kurt-lang/issues}) when that happens!

Two documents explain the kernel: \repofile{doc/kurt-kernel.md} step by step with examples and
\repofile{doc/kurt-kernel-code.md} as literate code, chunk by chunk. A script
(\repofile{scripts/kernel_doc.py}) copies the chunks of the latter from \repofileas{src/kurt/kurt.py}{kurt.py}. A test (\repofile{tests/test_kernel_literate.py}) fails when a copied chunk no longer is the code, so the explanation and the code cannot
differ unnoticed.

\subsection{Soundness and the Trusted Base}
\label{sec:soundness}

Every step the kernel accepts preserves truth in the models
of Section~\ref{sec:logic}: if the facts a step uses are true in a model, its result is true there
too. A rule for every sort (with \texttt{\$\$x}) is true if it is true at each single sort. The
proof is the standard one for order-sorted logic, with the usual substitution lemma. It needs what
Sections~\ref{sec:sort-rules} and~\ref{sec:sort-limits} say: operations are total, overloading is
regular and the reading of a formula does not change.
The argument assumes that each sort is non-empty, that each \texttt{\$\$} rule holds at every
sort (Lean proves this for \theoryfile{logic.kurt}, over an arbitrary type) and that the theories have
a model (Section~\ref{sec:theories}). The full argument is in \repofile{doc/kurt-kernel.md} (\S8)
and \repofile{doc/kurt-soundness.md} (\S10).

\marginnote{trusted base}Trusted are the kernel's own code, the parser, the reading of the sorts, the normal forms of
\texttt{flat}, \texttt{sym} and the calculator, the axioms of the theories and the roles they
assign, the conservativity check of \texttt{def} and small helper functions. The normal forms
define when two terms are the same, like the definitional equality of a type theory. Certifying
them would make certificates much bigger without taking them out of the kernel, which needs a
normal form to compare terms anyway. Kurt is therefore not a small-kernel system in the sense of the
de~Bruijn criterion~\cite{barendregt2005challenge} as met by Metamath~\cite{megill2019metamath} or
HOL~Light~\cite{harrison2009hollight}: the kernel shares the parser and the normal forms with the
search. \repofile{doc/kurt-soundness.md} documents what is trusted.

\section{Verification}
\label{sec:verification}

The kernel checks every step the search finds, but that does not show that the kernel itself is
right, nor that the theories are true. Kurt is therefore tested in layers, each of which covers
something the others do not. Every bug these layers have found is fixed in the current Kurt. Each
fix comes with a regression test that fails on the code before the fix. Table~\ref{tab:verification} gives an
overview.

\begin{table}[H]
\centering\footnotesize\setlength{\tabcolsep}{4pt}\renewcommand{\arraystretch}{1.12}
\begin{tabular}{@{}>{\raggedright\arraybackslash}p{0.19\linewidth}>{\raggedright\arraybackslash}p{0.44\linewidth}>{\raggedright\arraybackslash}p{0.33\linewidth}@{}}
\toprule
layer & what it checks & what it found \\
\midrule
test suite & every step of every proof file, lesson and theory, through the kernel & regressions, on every change \\
adversarial files & attempts that must be rejected & former bugs, kept fixed \\
forged certificates & the kernel alone rejects broken certificates & --- \\
differential run & under random sorts, the search never gives the kernel a step it rejects & 10 errors from three gaps in the search or the kernel, all fixed \\
semantic oracle & every instance of a rule of logic is valid in random models & no counterexample in 50\,940 steps. Run on the code before a fix, it finds a former bug of the sorts by itself \\
Lean & the axioms hold in a model and exported proofs check & a scoping bug of \texttt{let}, fixed \\
bug hunts & agents read and run the code, a mutation fuzzer & two crashes, a hole in the time budget, all fixed \\
\bottomrule
\end{tabular}
\caption{The layers of verification.}
\label{tab:verification}
\end{table}

\noindent The first three layers are part of the test suite, which runs on every change to Kurt.
The differential run, the oracle and Lean check Kurt from outside its own tests, against random
sorts, random models and a second prover. The bug hunts look for other kinds of error, such as
crashes and lines that run too long. The subsections describe the layers in this order.

\subsection{Tests}

\marginnote{test suite}The test suite has 907 test cases in 117 modules, at the public commit \texttt{\kurtcommit}.
One module checks every \texttt{.kurt} file under \repodir{proofs/} (397 files) and every standard
theory. Others check the tutorial and keyword lessons, the exercises, the parser, the language
server, the export to Lean and the kernel on its own. Every step of every one of these files is
checked by the kernel. The suite covers 87.8\% of the lines of \repofileas{src/kurt/kurt.py}{kurt.py}
(14\,811 of 16\,865 executable lines, measured 2026-12-12 with \repofile{scripts/line_coverage.py}).
The command-line entry points, which run in subprocesses, are not counted. Of the 2\,054 lines not
covered, 857 are in the export to Lean and about 500 in the command line, the shell and the language
server. Most of the others report errors that no test triggers. \emph{Every line of the kernel} is
covered: the test with forged certificates and direct tests of its helpers reach each of its checks.

\marginnote{adversarial files}\repodir{proofs/soundness/} holds 110 adversarial files: proof attempts that must
be rejected (or, for a former false rejection, accepted), mostly former bugs. A line that must be
rejected is wrapped in \texttt{expect}, with the kind of error (and optionally a part of its message). The file
then checks only if Kurt rejects that line with that error.

\marginnote{forged certificates}A test with forged certificates, \repofile{tests/test_kernel.py}, takes certificates of checked proofs
and breaks them (no facts, another goal, a rule not in the theory, a value for a goal variable, a
value depending on a fresh name, a capture, another sort, for blocks another result or an escaping
witness). It asserts that the kernel rejects each one, without the search.

\subsection{Independent Checks}

\marginnote{differential run}In a differential run of the search against the kernel, every proof file is checked again with random
sort declarations inserted after its \texttt{load}s. Since the search must never give the kernel a
step it rejects, a \texttt{KernelError} in any variant is a bug. Four runs found 1, 2, 7 and finally 0
such errors in about 1\,700, 3\,500, 3\,500 and 3\,500 variants (2026-10-19). Each run came after the
fixes of the one before. The ten errors came from three gaps: the kernel's reading of a binder's
condition, two forms of \emph{all objects} and the sort of a witness (\repofile{doc/kurt-soundness.md},
\S8.46--\S8.48).

\marginnote{semantic oracle}Every step the kernel accepts with a rule of logic (from
\theoryfile{propositional.kurt}, \theoryfile{logic.kurt}, \theoryfile{equality.kurt}) is an instance of a valid rule, so the
instance itself, as the kernel builds it, must be valid. A semantic oracle, the script
\repofile{scripts/oracle_sorts.py}, checks this in random small order-sorted models, independently of both the search
and the kernel. A model has 1 to 3 objects. Each sort is a non-empty subset of them that respects the
subsorts. The other symbols are interpreted at random. The oracle also checks the calculator's steps, in a model of exact arithmetic. Run over every
proof file, lesson and exercise with 40 models per step, it went through 50\,940 steps (2026-12-12) and
found no counterexample. Steps it cannot model (a quantifier over the numbers in a step with
arithmetic, other binders, \texttt{flat} or \texttt{sym} operators beyond those of logic and of the
calculator, vectors, matrices, complex numbers) it skips. On the code before the fix of
a bug in which a rule for every sort was used at two sorts at once (Section~\ref{sec:bugs}), it finds
that bug's counterexample by itself. Seven other
counterexamples it reported were modeling errors of the oracle itself. They were corrected in the oracle.

\marginnote{Lean}All axioms of the theories but one (380 of 381) are proved in Lean
(Section~\ref{sec:audit}). The one left is \texttt{integral-riemann} of \theoryfile{integral.kurt}:
for a function continuous on $[a, b]$, the Riemann sums over $n$ equal pieces converge to the
integral. It is a standard theorem of analysis, but Mathlib does not state it in this form, so its
Lean proof would have to be written first. Whole proofs are exported and checked by Lean (Section~\ref{sec:lean}). The
translation also found two soundness bugs, which are now fixed. A \texttt{let} constant counted as a variable
in nested blocks. A formula variable could contain a bound variable outside whose scope it also stood
(Section~\ref{sec:bugs}).

\subsection{Bug Hunts and the Bugs Found}
\label{sec:bugs}

Several times, groups of four to six AI agents were each given one area (the soundness of the
engine, of the kernel and of the theories' axioms, the documentation against the behavior,
robustness, the exercises) and told to read and run the code without changing it
(Appendix~\ref{sec:built}). The last round (2026-10-30) added a mutation fuzzer. It checked about
19\,000 mutated copies of the proofs and lessons (a token deleted, swapped or replaced, a line
inserted, an indentation changed) and 1.3 million random sequences of tokens, looking for Python
exceptions, internal errors, kernel errors and runs over 20 seconds. It found two crashes: a
\texttt{load} without the space after the keyword and an indentation that matched no open block. Both
now give an error message (\repofile{tests/test_fuzz_findings.py}). It also found a hole in the time budget of a
line: a mutated disjunction of 30 alternatives ran for minutes, since the time was checked only
between two search steps. The time is now also checked inside a match
(\repofile{tests/test_budgets.py}). The fuzzer found no soundness bug.

\repofile{doc/kurt-soundness.md} describes each soundness bug and false rejection found so far, in
about 50 entries with the mechanism, the fix and the regression file. The most severe let two
freshly declared, unrelated constants \texttt{f} and \texttt{g} be proved equal with only
\texttt{load logic, equality}, through an eigenvariable bug in \texttt{forall-elim}. The others were
of a few kinds:
\begin{itemize}[leftmargin=1.5em]
\item \emph{A missing check.} \texttt{calc} computed \texttt{3 ∉ S} for any set \texttt{S}. The
kernel did not check that the fresh names of a quantified premise are fresh.
\item \emph{The calculator.} \texttt{calc} proved \texttt{¬(0 \^{} 0 = 0 \^{} 0)} and from it \texttt{false}. One
evaluator called the negated comparison computable, another computed it as false. Now both questions use one
evaluator. It leaves \texttt{0 \^{} 0} open, as the theories do.
\item \emph{A symbol with a meaning beyond its declarations.} An \texttt{alias} before a
\texttt{load} changed a theory's symbol. The engine gave \texttt{iff}, \texttt{or}, \texttt{not}
and \texttt{=} their meaning by their spelling, so a file that declared its own \texttt{or} got the
built-in rules.
\item \emph{Wrong axioms.} The set theory was inconsistent and had an unsound axiom.
\item \emph{A capture.} In a definition \texttt{sep(\%F)} of separation, the formula \texttt{\%F}
stands on the left outside every binder and on the right in \texttt{sub \$p y \%F} under an \texttt{∃ B}.
It could take the value \texttt{¬(\$p ∈ B)}, whose \texttt{B} is free on the left but bound on the
right, so separation proved Russell's paradox.
\item \emph{The sorts.} A rule for every sort, used at two sorts at once, proved \texttt{false} from
consistent facts: unique existence among the numbers was taken for unique existence among all
objects. A binder without a sort had two readings, depending on where it
stood. A sort of \emph{the symbols without a sort}, disjoint from the others, was unsound together
with the narrowing of a constant's sort at a later use.
\item \emph{The kernel against the search.} Several times the kernel was too strict about steps
the search had correctly found, for instance an equation used in the other order.
\end{itemize}

\noindent Each of these kinds now has a layer aimed at it. The forged certificates test the checks
of the kernel. Lean tests the axioms. The differential run tests the sorts and the agreement of the
kernel with the search. The engine gives a symbol a role only when a \texttt{builtin} declaration
assigns it (Section~\ref{sec:grammar}).

\section{Theory Files, Axioms and Lean}
\label{sec:theories}

Apart from a small core, the rules of logic and mathematics are stated in Kurt's theory files. This
section lists these files, asks whether their axioms are true and shows how a checked proof is
exported to Lean.

\subsection{The Standard Theories}

Kurt ships 22 theory files (\repodir{src/kurt/theories}, 6\,275 lines of Kurt, 2026-12-12), including the core \theoryfile{minimal.kurt}. For logic,
there are \theoryfile{propositional.kurt} (propositional logic), \theoryfile{logic.kurt} (first-order logic) and \theoryfile{equality.kurt} (equality axioms). For
sets, there are \theoryfile{set.kurt} (with the sorts \texttt{set} and \texttt{real}) and \theoryfile{finite.kurt}
for finite sets. For numbers, \theoryfile{number.kurt} has the operators, the order and the field laws on
the sort \texttt{real} with the sets \texttt{Int}, \texttt{Rat} and \texttt{Real}. It is followed
by \theoryfile{natural.kurt} (\texttt{Nat}, induction, well-ordering), \theoryfile{divisibility.kurt},
\theoryfile{interval.kurt} and \theoryfile{complex.kurt}. For analysis, \theoryfile{analysis.kurt} has sums, limits, maxima
and suprema. It is followed by \theoryfile{continuity.kurt}, \theoryfile{sequences.kurt} with series,
\theoryfile{derivative.kurt} and \theoryfile{integral.kurt}. For algebra, there are \theoryfile{group.kurt}, \theoryfile{field.kurt},
\theoryfile{vectorspace.kurt} and \theoryfile{matrix.kurt}. The last two are the modal logic T (\theoryfile{modal.kurt}) and
the simply typed $\lambda$-calculus (\theoryfile{lambda.kurt}). The proofs under \repodir{proofs/} add logic
encodings, natural deduction, natural numbers (Peano arithmetic, the irrationality of $\sqrt{2}$)
and some proofs from a linear algebra lecture (\repodir{proofs/mafi1}).

\subsection{Are Axioms Always True?}
\label{sec:audit}

\marginnote{Russell's paradox}A kernel can check that each step follows from the facts, but it cannot check that the axioms,
on which every other fact rests, are true.
Russell's paradox is an example. Naive set theory has a set of the objects with any
property, $\{z \mid P(z)\}$. Stated as one axiom of a file, it gives \texttt{false} in a few lines
(\repofile{proofs/paradoxes/russell.kurt}):

\playgroundlink{https://www.kurt-lang.org/\#proof=OyBSdXNzZWxsJ3MgcGFyYWRveCwgd3JpdHRlbiBvdXQ6IG5haXZlIHNldCB0aGVvcnkgaXMgaW5jb25zaXN0ZW50LiBzZXQua3VydCBoYXMgb25seSBzZXBhcmF0aW9uCjsgKGB7IHgg4oiIIEEgfCBQIH1gOiBhIHN1YnNldCBvZiBhIGdpdmVuIHNldCksIGJlY2F1c2Ugb2YgZXhhY3RseSB0aGlzIGZpbGUuIEhlcmUgdGhlIHVucmVzdHJpY3RlZAo7IGNvbXByZWhlbnNpb24gaXMgYXNzdW1lZCBhcyBhbiBheGlvbSBvZiB0aGlzIGZpbGUgLS0gaXQgaXMgbm90IGluIHNldC5rdXJ0LCBubyBvdGhlciBmaWxlIGxvYWRzIHRoaXMgb25lIC0tCjsgYW5kIGBmYWxzZWAgZm9sbG93cyBpbiBhIGZldyBsaW5lcy4gKENvbXBhcmUgcHJvb2ZzL3NvdW5kbmVzcy9ydXNzZWxsLXNldC1jYW5ub3QtYmUtZm9ybWVkLmt1cnQ6IHdpdGgKOyBzZXBhcmF0aW9uIHRoZSBzYW1lIGFyZ3VtZW50IG9ubHkgc2hvd3MgdGhhdCB0aGUgUnVzc2VsbCBzZXQgYFJgIGlzIG5vdCBhbiBlbGVtZW50IG9mIGBBYC4pCmxvYWQgc2V0Cgo7IG5haXZlIGNvbXByZWhlbnNpb246IGV2ZXJ5IHByb3BlcnR5IGhhcyBhIHNldCBvZiBleGFjdGx5IHRoZSBvYmplY3RzIHRoYXQgaGF2ZSBpdAp1c2UgJGEg4oiIIHsgJCR6IHwgJUYgfSAg4omhICBzdWIgJCR6ICRhICVGICAgICAgICAgICAgICAgICAgICAgICAgICAibmFpdmUtY29tcHJlaGVuc2lvbiIKCjsgUiwgdGhlIHNldCBvZiBhbGwgc2V0cyB0aGF0IGFyZSBub3QgbWVtYmVycyBvZiB0aGVtc2VsdmVzCmRlZiBSID0geyAkeCB8IG5vdCAoJHgg4oiIICR4KSB9CjsgY29tcHJlaGVuc2lvbiwgZm9yIHRoZSBvYmplY3QgUgpSIOKIiCB7ICR4IHwgbm90ICgkeCDiiIggJHgpIH0gIOKJoSAgbm90IChSIOKIiCBSKQo7IGlzIFIgYSBtZW1iZXIgb2YgaXRzZWxmPyBpZmYgaXQgaXMgbm90ClIg4oiIIFIgIOKJoSAgbm90IChSIOKIiCBSKQoKOyB0aGF0IGlzIFJ1c3NlbGwncyBhcmd1bWVudCwgYXMgaW4gaGlzIGxldHRlciB0byBGcmVnZSBvZiAxNiBKdW5lIDE5MDIgKEouIHZhbiBIZWlqZW5vb3J0LCBGcm9tIEZyZWdlCjsgdG8gR8O2ZGVsLCAxOTY3LCBwcC4gMTI0LTEyNSk7IGEgc3RhdGVtZW50IGVxdWl2YWxlbnQgdG8gaXRzIG93biBuZWdhdGlvbiBnaXZlcyB0aGUgY29udHJhZGljdGlvbgo7IChwcm9wb3NpdGlvbmFsLmt1cnQncyAiaWZmLW5vdC1zZWxmIik6IG5haXZlIGNvbXByZWhlbnNpb24gaXMgaW5jb25zaXN0ZW50CmZhbHNlCg}
\begin{lstlisting}[firstnumber=6, basicstyle=\ttfamily\scriptsize]
load set                                          (*\lsp{loaded}*)

; naive comprehension: every property has a set of exactly the objects that have it
use $a (*\kc{2}{$\in$}*) { $$z | %F }  (*\kc{2}{$\equiv$}*)  sub $$z $a %F  "naive-comprehension"  (*\lsp{without proof}*)

; R, the set of all sets that are not members of themselves
def R = { $x | not ($x (*\kc{2}{$\in$}*) $x) }                   (*\lsp{defining `R`}*)
; comprehension, for the object R
R (*\kc{2}{$\in$}*) { $x | not ($x (*\kc{2}{$\in$}*) $x) }  (*\kc{2}{$\equiv$}*)  not (R (*\kc{2}{$\in$}*) R)    (*\lsp{by naive-comprehension}*)
; is R a member of itself? iff it is not
R (*\kc{2}{$\in$}*) R  (*\kc{2}{$\equiv$}*)  not (R (*\kc{2}{$\in$}*) R)                          (*\lsp{by equal-elim(12, 14)}*)

; that is Russell's argument, as in his letter to Frege of 16 June 1902 (J. van Heijenoort, From Frege
; to G(*\kc{1}{$\text{\"o}$}*)del, 1967, pp. 124-125); a statement equivalent to its own negation gives the contradiction
; (propositional.kurt's "iff-not-self"): naive comprehension is inconsistent
false                                             (*\lsp{by iff-not-self(16)}*)
\end{lstlisting}

Every step is checked by the kernel. Each is an instance of a valid rule. The axiom is what is
wrong. A checker that refused one of these steps would be wrong too. What a checker can do is say
where a result comes from: \texttt{kurt -{}-foundation 21} lists what line~21 rests on.

\begin{lstlisting}[basicstyle=\ttfamily\scriptsize, language={}, numbers=none]
line 21 `false` (theorem): established, relative to 3 axioms and 1 definition
    equality.kurt: "equal-elim" (line 24)
    propositional.kurt: "bottom-intro" (line 141)
    russell.kurt: "naive-comprehension" (line 9), def `R = { $x | not ($x (*\kc{2}{$\in$}*) $x) }` (line 12)
\end{lstlisting}

\marginnote{\texttt{-{}-foundation}}Of these three axioms and one definition, only \texttt{naive-comprehension} is a new axiom (the
definition of \texttt{R} is conservative). It is the source of the contradiction. A file checked with
\texttt{-{}-strict}, the mode for grading, could not state it: such a file contains no \texttt{use},
so its results rest only on the trusted theories (Section~\ref{sec:files},
\repofile{tests/test_strict_mode.py}). \theoryfile{set.kurt} has separation instead (Section~\ref{sec:sets}). With it,
the same argument proves a theorem. Let $A$ be any set and $R = \{x \in A \mid x \notin x\}$. If $R$ were an
element of $A$, then $R \in R$ would hold exactly when $R \notin R$. So $R \notin A$. Hence no set
contains all sets (\repofile{proofs/soundness/russell-set-cannot-be-formed.kurt}).

Other proof assistants accept such axioms too. In Lean, \texttt{axiom bad : (2 : $\mathbb N$) = 3} is
accepted and \texttt{False} follows from it. The command \texttt{\#print axioms} lists the axioms
that a theorem rests on, as \texttt{kurt -{}-foundation} does. The difference is how often a theory
needs an axiom at all. Lean introduces inductive types and recursive functions conservatively.
Mathlib rests on three axioms of the logic. Kurt's standard theories state their basic facts as
axioms, 381 in all. A recursive function, for instance, is given by a few \texttt{use}s
(Section~\ref{sec:left-out}). This is not necessarily a weakness. Each axiom states a fact as a
textbook does, in one line that a reader can check. The numbers, for example, need no construction
from sets. The price is that an axiom can be false, as \texttt{naive-comprehension} shows. This is
why these axioms are proved in Lean.

The axioms of the standard theories are their \texttt{use}s, the facts they state without a proof
in Kurt. The script \repofile{scripts/axiom_audit.py} lists every one of them, with its Lean proof
where there is one. Table~\ref{tab:audit} is its output of 2026-12-12, grouped:

\begin{table}[htbp]
\centering\footnotesize\setlength{\tabcolsep}{3pt}
\begin{tabular}{@{}>{\raggedright\arraybackslash}p{0.40\linewidth}rrrrl@{}}
\toprule
theory & \texttt{use} & in Lean & \texttt{def} & theorems & without a proof\\
\midrule
\theoryfile{propositional.kurt}, \theoryfile{logic.kurt}, \theoryfile{equality.kurt} & 17, 14, 2 & all & & 6 & --- \\
\theoryfile{set.kurt} & 18 & all & 5 & 11 & --- \\
\theoryfile{finite.kurt} & 1 & all & 8 & 34 & --- \\
\theoryfile{number.kurt}, \theoryfile{natural.kurt}, \theoryfile{interval.kurt}, \theoryfile{divisibility.kurt} & 89, 11, 14, 0 & all & 4 & 45 & --- \\
\theoryfile{complex.kurt} & 44 & all & & & --- \\
\theoryfile{analysis.kurt}, \theoryfile{continuity.kurt}, \theoryfile{derivative.kurt}, \theoryfile{sequences.kurt} & 41, 4, 22, 21 & all & & 2 & --- \\
\theoryfile{integral.kurt} & 15 & 14 & & & \texttt{integral-riemann} \\
\theoryfile{group.kurt} & 0 & & 7 & 15 & --- \\
\theoryfile{vectorspace.kurt} & 0 & & 4 & 20 & --- \\
\theoryfile{modal.kurt} & 27 & all & & 1 & --- \\
\theoryfile{field.kurt} & 17 & all & & 24 & --- \\
\theoryfile{lambda.kurt} & 24 & all & & & --- \\
\theoryfile{matrix.kurt} & 0 & & & & --- \\
\bottomrule
\end{tabular}
\caption{The axioms of the standard theories (\texttt{scripts/axiom\_audit.py}, 2026-12-12):
380 of 381 \texttt{use}s are proved as theorems in Lean.}
\label{tab:audit}
\end{table}

Each axiom proved in Lean is a theorem in one model. The axioms of \theoryfile{propositional.kurt},
\theoryfile{logic.kurt} and \theoryfile{equality.kurt} are proved in Lean's logic over an arbitrary type. Those of the sets
and the numbers are proved in Mathlib's model of ZF set theory (\texttt{ZFSet}) with the real
numbers embedded, so that a proof mixing sets and numbers is checked in one model of both. The
modal logic T is proved in Kripke semantics (truth in every world of every reflexive frame), the
field axioms in the reals. Group and vector space theory and
finite sets are \emph{defined} without axioms (\theoryfile{finite.kurt} has one axiom, that an element of
\texttt{Nat} is a number, which Lean proves). The 24 clauses of the five inductively defined relations of the $\lambda$-calculus (typing,
provability, $\beta$-reduction, evaluation and values) are the constructors of inductive definitions in Lean
(\texttt{lean has inductive}): the least relation closed under its clauses is a model, so each
clause is a theorem. What remains is one true fact about Riemann integrals, which is not in
Mathlib in that form. A test (\repofile{tests/test_export_lean.py}) fails if a rule loses its
Lean proof.

\subsection{Export to Lean}
\label{sec:lean}

An export to Lean serves two purposes. First, it checks a proof once more, with a kernel that
shares no code with Kurt. A step that Kurt's kernel accepts by mistake would fail there. Second,
the exported proof no longer rests on the axioms of Kurt's theories: where Lean proves a rule of
the theories (Section~\ref{sec:audit}), the export uses that theorem instead of an axiom.

\marginnote{\texttt{-{}-lean}}The command \texttt{kurt -{}-lean} (the function \texttt{export\_lean}) translates a checked proof into a Lean~4~\cite{lean4} file, step by step from
its certificates: each line becomes a \texttt{theorem} proved by applying the cited rule to the
cited facts. Each block becomes a nested \texttt{have}. The theories' rules become theorems where a
\texttt{lean "label" TACTIC} line of the theory proves them and axioms otherwise. A proof whose
theories give the objects a Lean type (\texttt{lean Obj}, as \theoryfile{set.kurt} and
\theoryfile{modal.kurt} do) imports Mathlib~\cite{mathlib2020}. It is checked in the Lean project
\repodir{scripts/lean} by \repofile{scripts/lean_check.py}. A step whose formulas Lean reads as
Kurt does becomes one application, \texttt{exact f0 f1} for modus ponens. Where Kurt's normal form
reorders a formula (Section~\ref{sec:grammar}), the export tries a few tactics in turn. For the
modus ponens example:

\begin{lstlisting}[basicstyle=\ttfamily\scriptsize, language={}, numbers=none]
-- modus-ponens.kurt, translated from Kurt by `kurt --lean` (a prototype); check with `lean`
namespace Kurt   -- Kurt's symbols, apart from Lean's own names (`Nat`, `Pow`, ...)

axiom Obj : Type

axiom A : Prop
axiom B : Prop

axiom f0 : (A (*\kc{2}{$\to$}*) B)   -- axiom modus-ponens.kurt:2
axiom f1 : A   -- axiom modus-ponens.kurt:3

-- line 4: B
theorem f2 : B := by
  exact f0 f1

end Kurt
\end{lstlisting}

Lean then checks the proof. In a run over the proof files of
2026-12-12, 120 files were exported this way. %
113 of them are checked completely, one needs a
\texttt{sorry} and six fail in Lean, since the translation does not handle them yet (three in
\repodir{proofs/linear-algebra}, the \texttt{sorry} too; two in \repodir{proofs/logic-encodings} and one in
\repodir{proofs/modal-logic}, where none of the tactics closes a step). The standard theories are exported as
well. Lean checks those of logic and of the $\lambda$-calculus without Mathlib and the others with
it (\repofile{tests/test_export_lean.py}). In the run of 2026-12-12, all but one check with no error. In
\theoryfile{finite.kurt}, Lean runs out of its time budget on some steps. The
export is a prototype. The Lean it writes is not meant to be read.

\section{Tooling and Teaching Material}
\label{sec:tooling}

Kurt runs on the command line, in the browser and in an editor. All three use the same checker, so
a proof gets the same reasons everywhere. The command line also turns a checked proof into a
document, a Lean file or a list of what it rests on. For teaching, there are a tutorial, lessons on
Kurt's keywords and exercises with a grader.

\subsection{Installation and the Playground}

\marginnote{one Python file}The implementation is a single Python file (\repofileas{src/kurt/kurt.py}{kurt.py},
22\,184 lines of release 0.14.1) that needs only the standard library of Python~3.10 or newer. This is on purpose: a student or a
teacher can copy the file into a course directory and has nothing else to install or keep up to date. It
is on PyPI as \texttt{kurt-lang}. A build step produces a self-contained variant with all theories
and their certificates embedded, so that one file is enough. \marginnote{playground}The playground,
\url{https://www.kurt-lang.org}, runs the same Kurt in the browser, with the tutorial, the lessons,
the exercises and the lecture's proofs (\repodir{proofs/mafi1}). A link can open a particular file, e.g.\ for an exercise
sheet. The command \texttt{kurt -{}-share} turns a proof into such a link (and \texttt{-{}-unshare}
back). The link carries the proof itself, so nothing is stored on a server. The check runs on the user's own device too,
with Pyodide. The site serves only static files, so a whole lecture hall can use the playground at
once as easily as a single student. For instance, this file
\begin{lstlisting}
; one half of De Morgan's law: if neither A nor B holds, then A does not
load propositional

show not (A or B) implies not A
proof
    assume not (A or B)
        assume A
            A or B
            false
qed
\end{lstlisting}

becomes the link
\par\medskip{\centering\href{https://www.kurt-lang.org/\#proof=OyBvbmUgaGFsZiBvZiBEZSBNb3JnYW4ncyBsYXc6IGlmIG5laXRoZXIgQSBub3IgQiBob2xkcywgdGhlbiBBIGRvZXMgbm90CmxvYWQgcHJvcG9zaXRpb25hbAoKc2hvdyBub3QgKEEgb3IgQikgaW1wbGllcyBub3QgQQpwcm9vZgogICAgYXNzdW1lIG5vdCAoQSBvciBCKQogICAgICAgIGFzc3VtZSBBCiAgICAgICAgICAgIEEgb3IgQgogICAgICAgICAgICBmYWxzZQpxZWQK}{\footnotesize\ttfamily\begin{tabular}{@{}l@{}}https://www.kurt-lang.org/\#proof=OyBvbmUgaGFsZiBvZiBEZSBNb3JnYW4ncyBsYXc6IGl\\
mIG5laXRoZXIgQSBub3IgQiBob2xkcywgdGhlbiBBIGRvZXMgbm90CmxvYWQgcHJvcG9zaXRpb25\\
hbAoKc2hvdyBub3QgKEEgb3IgQikgaW1wbGllcyBub3QgQQpwcm9vZgogICAgYXNzdW1lIG5vdCA\\
oQSBvciBCKQogICAgICAgIGFzc3VtZSBBCiAgICAgICAgICAgIEEgb3IgQgogICAgICAgICAgICB\\
mYWxzZQpxZWQK\end{tabular}}\par}\smallskip

\noindent which opens it in the playground.

\subsection{Editors}

\marginnote{language server}In an editor, the language server (\texttt{kurt -{}-lsp}) shows errors and open \texttt{todo}s at their
lines (all of them, as \texttt{kurt -a} does on the command line, which goes on after the first
error), the reason of each checked line at its end and on hover, grays out proof lines that nothing
cites and completes with the state at the cursor. Clients exist for VS~Code (an extension that bundles Kurt), Emacs and (Neo)Vim, in
VS~Code and Emacs with \LaTeX-style input of symbols (type \texttt{\textbackslash forall} then hit space to get
\texttt{∀}). In VS~Code, the lines already done turn green while a file is checked. The language
server also sends the time of each line to the editor and marks the lines slower than two seconds.
In VS~Code a heat map tints the lines by time (on by default). The clients for Emacs and (Neo)Vim
have not been tested extensively yet.

\subsection{Command-Line Tools}

\marginnote{\texttt{-{}-latex}, \texttt{-{}-foundation}}The commands \texttt{kurt -{}-latex} and \texttt{kurt -{}-markdown}
write the checked proof with its reasons in mathematical notation. Each theory says with
\texttt{tex} how its symbols are typeset, as in \texttt{tex \_/\_ \textbackslash frac\{\$1\}\{\$2\}}
(Section~\ref{sec:grammar}). The command \texttt{kurt -{}-lean} writes the Lean file
(Section~\ref{sec:lean}). For this, the theories say with \texttt{lean} what their symbols are in Lean,
as in \texttt{lean \_+\_ \$1 + \$2}.
\texttt{kurt -{}-annotate} writes a copy of the Kurt file with the reason of each line as a comment,
which Kurt checks again.
\texttt{kurt -{}-foundation} lists what each theorem rests on (which axioms, definitions,
\texttt{todo}s and calculator steps). The command \texttt{kurt -{}-deps} shows the tree of loaded
files with the state of their certificates. \texttt{kurt -{}-unused} lists the proof lines that
nothing cites. \texttt{kurt -{}-profile} prints the ten slowest lines with their time and search
steps. For other programs, \texttt{kurt -{}-json} prints the result as JSON. It says whether the file
checks, with the error and the open \texttt{todo}s. For each printed line it has a record with the
line number, the kind (a step, an axiom, a declaration, \ldots) and the reason. These records are the reasons of the
output, not the certificates, which are in the \texttt{.kurtc} file (Section~\ref{sec:certificates}). A Python API
(\texttt{kurt.check\_text}, sessions with their own options, \repofile{tests/test_api.py}) serves
graders and the editors.

\subsection{Teaching Material}
\label{sec:teaching}

The teaching material is part of the repository and is checked by
the test suite. The tutorial (\repodir{tutorial}) has 33 lessons, task by task (modus ponens, an implication,
contradiction, cases, equality, definitions, quantifiers, \texttt{calc}, induction, writing a
theory, diagnosing ``can not derive'', grading, common mistakes, a worked proof, tuples, groups,
matrices, $\lambda$-terms, modal logic, sorts, categories). Another 52 short lessons
(\repodir{keywords}) treat Kurt's keywords and core symbols, one each. Exercises (\repodir{exercises}) on
nine topics (knights and knaves, a family tree, sets,
functions, relations, groups, induction, limits, calculus) come in 30 exercise files. Each
loads the scene of its topic and leaves the proofs as \texttt{todo}s. A grader (\repofile{scripts/grade_exercise.py}) checks a student's
solution with \texttt{kurt -{}-strict} (Section~\ref{sec:files}), under a time budget per line. It
also looks up each statement of the exercise in the solution. A statement the student changed
counts as missing. The solutions are kept private. The test suite of the private repository grades each one with
the grader.

\section{A Position: Proofs People Can Read}
\label{sec:vision}

Automated and language-model-assisted theorem
proving is, at the time of writing, improving quickly at \emph{finding} proofs: filling in
tactic scripts, closing goals in Lean or Isabelle, producing proof terms at scale. That capability
does not by itself solve the problem a student, a reviewer or a collaborator has, which is not
``is this true'' but ``do I understand why and can I check it myself if I doubt it?'' A checker
that returns a single bit, \emph{accepted}, answers only the first question but not the second. A
large, machine-found tactic script in a system optimized for machine checking does not make a
human reader's job easier. The proof looks like evidence, but a person cannot follow it step by
step.

Readable in this sense means readable as a derivation, with every step visible. It does not mean
short. One rule per line forces steps that a paper proof skips. For the lecture of
Section~\ref{sec:linear-algebra}, we compared 33 proofs on the lecture slides with the Kurt proofs linked
from them: the median Kurt proof has
2.8 lines for each line of the proof on the slide and 2.7 lines for each relation sign
($=$, $\le$, $\Rightarrow$, \ldots) that a reader of the slide has to check. A Kurt proof is about
three times as long as the proof it formalizes. In exchange, every one of its lines is checked
and explained. The length comes from going down to the rules of the theories. A proof can also
stay at the level of the proof on paper (Section~\ref{sec:detail}).

Kurt's design choices (one claim per line, a reason attached to every line, theories that are
Kurt files a reader can open) serve the reader of a proof. They matter as much when a proof is produced, or partly
produced, by an agent. A form whose correctness is checked mechanically \emph{and} whose steps a
human can follow one at a time is a reasonable design target, whoever wrote the proof. A readable
proof makes the easy cases easy to verify. When a step is wrong or suspicious, it shows
where to look.

The same properties might also help an agent that searches for proofs. Almost all of
the larger proofs in the repository, the seven classic theorems (\repodir{proofs/classics}) and
most of the lecture's proofs (\repodir{proofs/mafi1}) among them, were written by AI coding agents.
Kurt's message for a failed line, with the rules that came closest and their missing premises,
told them what to add next.

\emph{Checked} means different things depending on what one
trusts. A proof format should make that visible. In Kurt, a line's reason says which rule and
which facts it used. The command \texttt{kurt -{}-foundation} says which axioms, definitions, admitted steps and computed steps a
theorem rests on. The kernel, the oracle and Lean each check something different. Whoever
writes \texttt{use} sees ``without proof''. A grader who runs \texttt{-{}-strict} knows that the submission
assumed nothing (Section~\ref{sec:files}). We think a proof checker for people should report not only
\emph{whether} a proof holds but also \emph{on what} it rests.

For teaching, a checker that only accepts or rejects can teach badly: a student can learn to satisfy the checker
instead of learning to prove. Kurt tries to avoid this by making the checker's rules visible (the
theories are readable), its behavior predictable (one rule per line) and its failures informative
(the missing premises, a counterexample by truth table for a propositional claim, what to
declare).

\section{Related Work}
\label{sec:related}

Kurt's logic is first-order, so everything it proves can be stated in Lean. If Kurt is sound, Lean
can also prove it from the same axioms. The export to Lean shows this for the 113 proof files that Lean checks completely
(Section~\ref{sec:lean}). In automation and in the size of its library, Kurt is far
weaker. Like a new programming language, it shares most of what it can do with existing systems. What it
offers is a different way of writing a proof, one that is meant to be easy to read. With several ways
of writing the same proof, one can also study which of them helps readers most. Table~\ref{tab:related} places some
systems along two questions: who justifies a step and what the reader sees of it. The levels are
qualitative.

\begin{table}[htbp]
\centering\footnotesize\setlength{\tabcolsep}{4pt}\renewcommand{\arraystretch}{1.12}
\begin{tabular}{@{}>{\raggedright\arraybackslash}p{0.24\linewidth}>{\raggedright\arraybackslash}p{0.17\linewidth}>{\raggedright\arraybackslash}p{0.18\linewidth}>{\raggedright\arraybackslash}p{0.17\linewidth}>{\raggedright\arraybackslash}p{0.16\linewidth}@{}}
\toprule
system & logic & who justifies a step & what the reader sees & mathematics covered \\
\midrule
Fitch~\cite{lpl2011}, Carnap~\cite{leachkrouse2018carnap}, Jape~\cite{jape} & the course's: propositional, first-order & the user names the rule & the rule & logic courses \\ \rowrule
Tutch~\cite{abel2001tutch} & intuitionistic first-order, with natural numbers and lists & the checker finds one rule & the rule, on request & a logic course \\ \rowrule
Lurch (desktop)~\cite{carter2015lurch} & the course's & the user names the rule & the rule & first proof courses \\ \rowrule
Lurch (web)~\cite{lurchweb} & the rules in the document & the checker finds the instances & a mark per step & first proof courses \\ \rowrule
Edukera~\cite{edukera}, D$\exists\forall$duction~\cite{deaduction} & type theory (Rocq, Lean) & the user chooses the rule from a menu & the rule & first proof courses \\ \rowrule
Mizar~\cite{grabowski2010mizarnutshell}, Isar~\cite{wenzel1999isar}, Naproche~\cite{cramer2013naproche}, Diproche~\cite{carl2022diproche} & first-order (set theory, elementary number theory), higher-order (Isar) & automation (\emph{obvious}, \texttt{by auto}, a prover) & that it worked & from first proofs to research \\ \rowrule
Lean, Rocq (formerly Coq), Isabelle tactics, Verbose Lean~\cite{massot2024verbose}, Waterproof~\cite{wemmenhove2023waterproof} & type theory, higher-order logic (Isabelle) & tactics written by the user & the tactic & all of mathematics \\ \rowrule
\rowcolor{kurtbackground}Kurt & order-sorted first-order & the checker finds one rule & the rule and the facts it used, for every line & all of mathematics? (let's find out!)\\
\bottomrule
\end{tabular}
\caption{The logic, who justifies a step and what the reader sees of it.}
\label{tab:related}
\end{table}

What sets Kurt apart is the combination of an
order-sorted first-order logic with steps of one rule, found by the checker and shown to the
reader, against rules and a grammar that are files of the language itself. Kurt sits between the systems in which the user names
the rule and those with automation. It
is as explicit as a Fitch-style checker, but a proof does not cite rule names. Like the systems
with automation, it finds the justification of a step itself, but for each line it looks for a
single rule that justifies it. Since Kurt reports the rule it found, a reader can check each line
against it, whether the rule is a law of logic or a theorem proved before.

\subsection{Proof Assistants and Proof Languages}
\label{sec:related-assistants}

Interactive proof assistants such as Rocq~\cite{bertot2004coqart}, Isabelle/HOL
\cite{nipkow2002isabelle} and Lean~\cite{lean4} check proofs expressed as tactic scripts
or terms against a trusted kernel and have large libraries of formalized mathematics behind them. Lean's 
Mathlib~\cite{mathlib2020} is the largest. Their proof scripts are optimized for the prover and are not
generally meant to be read on their own by someone unfamiliar with the system. Isabelle's Isar
\cite{wenzel1999isar} is a structured answer to this within a proof assistant: a
declarative proof language whose proofs read much like Kurt's (\texttt{assume}, \texttt{fix},
\texttt{obtain}, \texttt{show}, chains with \texttt{also}/\texttt{finally}). Its steps are justified
by named methods and strong automation, where Kurt justifies each line by one rule that it
finds and reports. Metamath~\cite{megill2019metamath} has a minimal kernel, at the cost of human
readability of the raw proof: proofs are sequences of substitutions
into schemas, checked by a single substitution rule. Kurt shares its view of rules
as schemas with substitution, but not its proof format. Mizar~\cite{grabowski2010mizarnutshell} is
the closest in its aim of readable mathematical text, with a large library and a checker that
accepts \emph{obvious} steps. Unlike
Mizar, Kurt makes the justification of every line explicit in its output and declares its grammar
in its own theories. Naproche~\cite{cramer2013naproche,koepke_naproche}
and its input language ForTheL~\cite{paskevich2007forthel} go further toward natural language,
parsing a controlled fragment of mathematical English and checking it with first-order automated
provers. Kurt keeps an explicit, line-oriented syntax and checks each line by a restricted, direct
search. This syntax is not only a concession to the checker. A proof is easier to follow at the
right level of formality. Once a reader knows the quantifiers, $\forall x\, \exists y\, P(x, y)$ might be 
clearer than ``for every $x$ there is a $y$ such that $P(x, y)$''. Kurt is designed for the level
between prose and full formality: formulas as in a textbook, one claim per line and the blocks of
natural deduction, shown by indentation. At this level a proof stays readable, while its structure and the patterns of its
argument become visible. Kurt gives up linguistic flexibility for this structure and for predictable
feedback on each line.

\subsection{Tools for Teaching}
\label{sec:related-teaching}

The survey of Tran Minh, Gonnord and Narboux~\cite{tranminh2025survey} gives an overview of proof
assistants for teaching. Tutch~\cite{abel2001tutch}, made for a logic course, is the closest to Kurt in how a step is
justified. Its proofs are plain-text natural deduction in intuitionistic logic. Each line is justified by one
inference from a fixed set of rules, which the checker finds and, on request, prints. Kurt justifies a line in the
same way, but its rules come from theories of ordinary mathematics. Among these tools, Lurch~\cite{carter2015lurch} shares Kurt's goal of feedback on each step: a word processor
with an embedded proof checker for natural-deduction-style proofs, annotating correct and incorrect
steps in the document. In its current web version the rules are part of the document. The checker
finds their instances itself, so a step cites no rule~\cite{lurchweb}. Waterproof~\cite{wemmenhove2023waterproof} offers a controlled natural
language for proofs on top of Rocq, for students. The Natural Number Game~\cite{nng} introduces
students to Lean through a sequence of levels. Verbose Lean~\cite{massot2024verbose} lets students
write Lean proofs in a controlled natural language whose steps have the size of a step on paper.
Diproche~\cite{carl2022diproche}, a didactic version of Naproche, checks exercises in a fragment
of German with an automated prover. Edukera~\cite{edukera} and
D$\exists\forall$duction~\cite{deaduction} let students build proofs by choosing the rule of each
step with a click, on top of Rocq and Lean. In Jape~\cite{jape} as well, the student chooses each
rule. Its logics are encodings that the program loads. Its proofs are shown in Fitch-style
boxes. In some of these tools the proof lives in the tool's own document or interface. A Kurt proof is a
plain text file, like a Lean file. That file is the only source of truth. It can be versioned,
diffed, graded and checked outside an editor. The checker is a command-line program with a language
server and a JSON output, so any interface can be built on top of it. The playground runs Kurt in
the browser with Pyodide. VS~Code, Emacs and (Neo)Vim use the language server
(Section~\ref{sec:tooling}). The rules a proof is checked against are files anyone can read.

\subsection{Logics and Frameworks}
\label{sec:related-logics}

Being first-order does not set Kurt apart: Mizar, Naproche, Diproche and the main library of
Metamath are first-order set theory too. Its sorts do. Kurt's logic is order-sorted first-order
logic in the sense of Goguen and Meseguer~\cite{goguen1992osa}. Kurt uses a small fragment of it
(overloading only on nested sorts, no retracts, no property subsorts) so that the sort of a term
follows from the term alone and the kernel's sort checks stay simple. Mizar's types go further: an
adjective such as \emph{finite} becomes part of the type of a term by a registration, which is
proved. In Kurt the sort of a symbol never comes from a proof (Section~\ref{sec:sort-limits}). Apart from a small core, Kurt's rules of logic are not
built into the checker but stated in theory files. This has precedents in the logical frameworks, Isabelle's
Pure~\cite{paulson1989} and the Edinburgh LF~\cite{harper1993lf}, as well as in Jape and Metamath, whose logic is stated as
axioms in its databases. With the rules in files, a theory
can also state a logic other than Kurt's own. Like Metamath, Kurt states higher-order logic as such
an object theory (Section~\ref{sec:hol-theory}).

\section{Status and Availability}
\label{sec:availability}

Kurt is released under the MIT license. The source, theories, tutorial, keyword lessons, exercises
and the test suite with the adversarial soundness cases are at
\url{https://github.com/harmeling/kurt-lang}. Only the tests of private files, such as the exercise
solutions, are not there. Table~\ref{tab:repo} shows how the repository is organized.
\begin{table}[htbp]
\centering\footnotesize\setlength{\tabcolsep}{4pt}\renewcommand{\arraystretch}{1.12}
\begin{tabular}{@{}>{\raggedright\arraybackslash}p{0.24\linewidth}>{\raggedright\arraybackslash}p{0.72\linewidth}@{}}
\toprule
path & contents \\
\midrule
\repofile{src/kurt/kurt.py} & the whole implementation: lexer, parser, search, kernel, export, language server \\
\repodir{src/kurt/theories/} & the standard theories (Section~\ref{sec:theories}), with the core \theoryfile{minimal.kurt} \\
\repodir{proofs/} & example proof files, each a test case: \texttt{classics/} (Section~\ref{sec:classics}),
\texttt{mafi1/} (the lecture's linear algebra), \texttt{logic-encodings/} and
\texttt{modal-logic/} (other logics), \texttt{soundness/} (adversarial cases),
\texttt{debug/} and \texttt{errors/} (regression cases) and more by topic \\
\repodir{tutorial/} & the tutorial, one lesson per task \\
\repodir{keywords/} & one short lesson per keyword and core symbol of Kurt \\
\repodir{exercises/} & exercises for students, by topic \\
\repodir{doc/} & the specification (\texttt{kurt-spec.md}), the reference (\texttt{kurt-ref.md}), the
soundness audit, the kernel explained in prose and as code and the current limits \\
\repodir{scripts/} & the tools: the axiom audit, the oracle, the benchmarks, the standalone bundle \\
\repodir{tests/} & the test suite \\
\bottomrule
\end{tabular}
\caption{The repository.}
\label{tab:repo}
\end{table}

The current release is version~0.14.1 (2026-12-12), a public beta: the language is not yet
frozen. A proof written for the current release may need small changes for 1.0. The library covers
topics of undergraduate courses in logic, sets, numbers, analysis and linear algebra. The
playground is at \url{https://www.kurt-lang.org} (Section~\ref{sec:tooling}).

\section{Open Problems}
\label{sec:open}

Trying Kurt on a hard problem is the best way to learn it, to find out what it can do and to push its limits. It
is also fun. We collect ten such problems here as challenges for readers, each with what is known and with what would count as a solution. Some are research
questions, others are larger projects. All of
them can be worked on by hand, with pen and paper, at the blackboard or in a text editor. Many of them can also be given to AI coding agents, as
much of Kurt itself was (Appendix~\ref{sec:built}). The checker gives an agent the same answer on each line that it
gives a person, so an agent can work on a proof or a theory until Kurt accepts it. The way to a solution matters
as much as the solution itself. Everyone interested in Kurt or in proof checkers can learn from how a problem is
approached, where an attempt gets stuck and what a theory needs on the way, even when the problem stays open. We
welcome reports of progress, partial results, failed attempts and solutions in the discussions of the repository (Section~\ref{sec:availability}), in the category
\emph{Open problems}, which has one discussion for each problem.
\begin{enumerate}[leftmargin=1.5em]
\item \emph{Zorn's lemma from the axiom of choice.} \theoryfile{set.kurt} defines the axiom of choice as \texttt{AC},
which a file assumes with \texttt{use AC}. Prove Zorn's lemma from it in Kurt: a partially ordered set in which every
chain has an upper bound has a maximal element. The usual proofs use ordinals and transfinite recursion, or a fixed-point
theorem for chains that needs no ordinals. Then go backwards and prove the axiom of choice from Zorn's lemma.
\item \emph{The numbers from the sets.} The standard theories state the laws of the numbers as axioms, each proved in
a model in Lean (Section~\ref{sec:audit}). Construct the numbers in Kurt from \theoryfile{set.kurt} instead: the
natural numbers as von Neumann ordinals, then the integers, the rationals and the reals. This needs an axiom of
infinity and perhaps replacement (Section~\ref{sec:hol-replace}). A first step is the Peano axioms of
\theoryfile{natural.kurt}.
\item \emph{Transfinite induction up to $\varepsilon_0$.} Define the ordinals below $\varepsilon_0$ in Cantor normal
form and prove in Kurt that transfinite induction holds for them. This is the induction on which Gentzen's proof of the
consistency of arithmetic rests.
\item \emph{Cut elimination.} Prove in Kurt that every derivation in a sequent calculus for propositional logic can
be turned into one without cuts. The proof is an induction over derivations, so it needs an inductive definition of
derivability as in Section~\ref{sec:hol-theory}.
\item \emph{Category theory up to the Yoneda lemma.} The repository proves the first lemmas about categories from
their axioms (\repodir{proofs/category-theory/}). Go on to functors, natural transformations and the Yoneda lemma. The
hom-functor goes into the category of all sets, which is not a set in \theoryfile{set.kurt}. A solution has to say how a
theory written in Kurt handles this, for example with locally small categories and the category of sets given by a
predicate.
\item \emph{Towards algebraic geometry.} Write a theory of commutative rings and their ideals. Define the prime
spectrum $\operatorname{Spec} R$ of a ring with its Zariski topology, and prove that it is quasi-compact. The proof
needs Zorn's lemma (problem~1).
\item \emph{Induction over terms with a binder.} The obvious induction schema over the terms built with a binder of
Kurt proves \texttt{false} (Section~\ref{sec:hol-theory}). State a sound schema in Kurt, for example one that opens the
body of a $\lambda$ with a fresh name, and prove a theorem about all terms with it. Or show that Kurt's schemas cannot
express one.
\item \emph{Consistency of the higher-order prototype.} The prototype of Section~\ref{sec:hol-theory} shows that a
formula is derivable. Its induction schema \texttt{thm-ind} proves statements about all theorems. Add an evaluation
of the object terms in a model with two truth values. Then prove in Kurt with \texttt{thm-ind} that every theorem is
true. A formula such as $\forall p.\,p$ is then not
derivable in the object logic.
\item \emph{A mechanized soundness proof of the kernel.} The argument that every step the kernel accepts preserves
truth is on paper (Section~\ref{sec:soundness} and \repofile{doc/kurt-kernel.md}, Section~8). Formalize the
order-sorted semantics and the checks of the kernel, for example in Lean, and prove the argument there.
\item \emph{A Lean importer.} The \texttt{lean} lines of a theory map its symbols to Lean
(Section~\ref{sec:lean}). Read them backwards. Turn statements of Mathlib into a Kurt theory file whose axioms
are proved in Lean by construction. Then translate the Lean proof of the Riemann
hypothesis\footnote{\url{https://leanprover-community.github.io/blog/posts/riemann-hypothesis/}} into Kurt. :-)
\end{enumerate}
We hope that you enjoy using Kurt to solve these problems or completely different ones. Whatever you try, we are
happy to receive bug reports in the issues of the repository. A false statement that Kurt accepts, a correct proof
that it rejects and an error message that does not say what is wrong are all worth reporting.
If you notice rough edges or have other comments on Kurt, please tell us on GitHub
(\url{https://github.com/harmeling/kurt-lang/issues}).

\section{Conclusion}

Kurt checks a proof the way a test suite checks a program. Each line gets an answer at once.
An accepted line comes with the rule that justifies it. The proof stays close to the
proof on paper. It states one claim per line in the notation of a textbook. Its blocks
of natural deduction are shown by indentation. The checker looks for a single rule for each
line, a law of logic or a theorem proved before, so the step a reader has to follow is never
larger than one rule.

Behind this surface, the search that finds a justification is separated from a small kernel
that checks it again. Apart from a small core, the rules of logic and mathematics are not part
of the checker but theory files written in Kurt, in an order-sorted first-order logic. A reader
can open these files and see on which axioms a theorem rests. The \texttt{.kurt} file is the only source of truth.

That each line needs a single rule is Kurt's choice, not a limit of its search. A step that needs more is
split into several lines, which makes a Kurt proof longer than a proof on paper but leaves no step
to the reader's trust. The standard theories cover the mathematics of the first semesters so far.
How far this style carries is an open question that only more proofs can answer. The ten problems of
Section~\ref{sec:open} are a place to start. Kurt is meant
as a proof language for everyone who enjoys writing or reading proofs. Its feedback on each line also makes
it useful for teaching. As more of the proofs people need to trust are written at least
partly by AI agents, a proof that a person can read line by line, with a reason for each line,
becomes more valuable. We hope that many such proofs will be written in Kurt.

\section*{Acknowledgments}

First of all, I thank my PhD students Marc Höftmann, Sebastian Konietzny, Tobias Lotz and in particular Jan Robine for useful feedback. I also thank my colleagues at TU Dortmund University, in particular Prof. Dr. Jakob Rehof, Prof. Dr. Jean Jung and Dr. Andrej Dudenhefner, for feedback and encouragement. I thank the GitHub user leander-ow for the report of the bug of the calculator
(Section~\ref{sec:bugs}), with a reproduction and a diagnosis of its cause.

Appendix~\ref{sec:built} describes how AI coding agents were used in building Kurt. The
design of the language and responsibility for it remain the author's.
The paper itself was written together with Claude (Anthropic) as well. Claude drafted the text from the
author's outline and the documentation of the repository. Claude also reviewed and edited it, in
several rounds together with the author, who struggled quite hard to enforce the style, level of detail, and flow he wanted and who finally finalized it. Of course, the author takes responsibility for its content and claims.

\appendix

\section{How Kurt Was Built}
\label{sec:built}

The author has worked on Kurt since 2016. Many early design notes weigh which foundation to
choose (higher-order type theory as in Automath, Isabelle, Rocq and Lean, or first-order logic
as in Mizar and Metamath). Others are on matching against substitutions, on variables and
constants and on how blocks should work. The author chose a Pratt parser and wrote a first
prototype. The plan to keep it below 1\,000 lines was soon given up. This
implementation, written by hand, already checked simple proofs. The first help from AI came
from ChatGPT in chat, for details of the search procedure, in particular how to generate all
possible matches. Its code was copied from the chat by hand. On 2026-09-02, just before the
coding agents started, Kurt had a working checker of 4\,352 lines (\repofileas{src/kurt/kurt.py}{kurt.py}). The repository had 63 proof files, 9
test modules and 11 theories, but no search/kernel split with certificates, no sorts, no language server and
no export beyond a rudimentary \LaTeX{} output.

Since September 2026, AI coding agents (Anthropic's Claude via Claude Code and, for a smaller
part, OpenAI's Codex) have implemented most of the additions, under the author's
review. The first commit with an agent as co-author is from 2026-09-04. Of the 1\,106 commits of the
repository on 2026-10-31, 858 are from September and October 2026 (by author date). In all, 703 carry a
\texttt{Co-Authored-By: Claude} line and 3 a Codex line. Some early agent commits have no such line, so these
counts are lower bounds. In those eight
weeks \repofileas{src/kurt/kurt.py}{kurt.py} grew to 19\,172 lines, the proof files to 340, the test modules to 107. The
kernel (released in 0.7.0 on 2026-10-02, the first public version), the language server and the
editor clients, the export to \LaTeX, Markdown and Lean, the playground, the order-sorted logic, the
specification and the soundness documentation were written in that time.

The agents ran in terminal sessions on a shared login
node. Typically one session worked with the author and orchestrated several agents. Each agent worked in its own
git worktree on one item of the backlog. That session merged their branches one by one after running the
full suite. Heavy computation, such as the Lean and Mathlib checks, the differential runs and the
oracle, went through the cluster's scheduler.

The design decisions stayed with the
author. They are recorded in the specification (\repofile{doc/kurt-spec.md}), which is changed first
when the logic changes. The questions on the sorts were settled one by one by the author. The
agents implemented, tested and documented. They also \emph{reviewed}: the bug hunts of
Section~\ref{sec:verification} (four agents on 2026-10-14, six on 2026-10-15 and a round with a mutation fuzzer on 2026-10-30), an audit of the test
suite that fixed 39 bugs in the tests themselves (2026-10-17) and the reviews that led to most
entries of \repofile{doc/kurt-soundness.md}. The independent review by Codex was written up as a
backlog with implementation briefs, which another pass of Claude filtered and verified.

In our experience, the work relied on three things:
\begin{enumerate}[leftmargin=2em]
\item \emph{The checks} of Section~\ref{sec:verification} catch an agent's change that breaks
soundness, a proof or a lesson. A soundness fix without a regression that fails on the old code is
not accepted.
\item \emph{A single source of truth} (the \texttt{.kurt} files, the specification, the soundness
document) can be read by humans and agents alike. What Kurt writes is never trusted on its own.
\item \emph{The logs} record decisions, sessions and jobs when they happen, so a new session
(human or agent) can continue from the recorded state.
\end{enumerate}
The author has not read every line the agents
wrote. He has reviewed the changes for what they do. The tests, the kernel, the oracle and Lean
are there because reviewing is not enough. We think that this division of labor (people decide what
is true and what the language means, machines search and other machines check) is a good one for
building proof checkers.

\section{Proofs in Full}
\label{app:full}

These files prove the lemmas of the proofs in the main text, down to the rules of the standard
theories. The algebra of the induction step of Gauss's summation formula
(Section~\ref{sec:induction}), \repofile{proofs/natural-numbers/gauss-lemmas.kurt}:

\playgroundlink{https://www.kurt-lang.org/\#file=proofs/natural-numbers/gauss-lemmas.kurt\&line=3}
\begin{lstlisting}[firstnumber=3, basicstyle=\ttfamily\scriptsize]
load analysis                                     (*\lsp{loaded}*)
calc on

var k
show (k + 1) + k * (k + 1) / 2 = (k + 1) * (k + 2) / 2  "gauss-algebra"  (*\lsp{claim}*)
proof
    ((k + 1) * 2) / 2 = k + 1                     (*\lsp{by mul-div-pos(calc)}*)
    ((k + 1) * 2) / 2 + k * (k + 1) / 2 = ((k + 1) * 2 + k * (k + 1)) / 2  (*\lsp{by div-add-pos(calc)}*)
    (k + 1) + k * (k + 1) / 2 = ((k + 1) * 2) / 2 + k * (k + 1) / 2  (*\lsp{by add-eq(9)}*)
        = ((k + 1) * 2 + k * (k + 1)) / 2         (*\lsp{by chain-trans-=/=(11, 10)}*)
        = ((2 + k) * (k + 1)) / 2                 (*\lsp{by equal-elim(distrib-add, 12)}*)
qed                                               (*\lsp{by 13}*)
\end{lstlisting}

\noindent The five lemmas of Euclid's proof (Section~\ref{sec:intro}) are the end of the file
\repofileas{proofs/classics/euclid-lemmas.kurt}{euclid-lemmas.kurt} in \repodir{proofs/classics/}. In the lemma
\texttt{factorial-divisors}, the premise \texttt{p ∈ Nat} is needed, since the definition of
\texttt{prime} does not require a prime to be a natural number:

\playgroundlink{https://www.kurt-lang.org/\#file=proofs/classics/euclid-lemmas.kurt\&line=210}
\begin{lstlisting}[firstnumber=210, basicstyle=\ttfamily\scriptsize]
; the five lemmas of Euclid's proof
var n, N, p, a, b

; n! + 1 is a natural number of at least 2
show n (*\kc{2}{$\in$}*) Nat  (*\kc{2}{$\Rightarrow$}*)  n! + 1 (*\kc{2}{$\in$}*) Nat (*\kc{2}{$\land$}*) 2 <= n! + 1  "factorial-plus-one"  (*\lsp{claim}*)
proof
    assume n (*\kc{2}{$\in$}*) Nat                               (*\lsp{open block with assumption}*)
        n! (*\kc{2}{$\in$}*) Nat (*\kc{2}{$\land$}*) 1 <= n!  ; factorial-nat     (*\lsp{by forall-cond-elim(factorial-nat, 216)}*)
        n! (*\kc{2}{$\in$}*) Nat                                 (*\lsp{by and-elim(217)}*)
        1 <= n!                                   (*\lsp{by and-elim(217)}*)
        n! + 1 (*\kc{2}{$\in$}*) Nat                             (*\lsp{by nat-add(nat-one, 218)}*)
        1 + 1 <= n! + 1                           (*\lsp{by ge-add(219)}*)
        2 <= n! + 1                               (*\lsp{by calc(221)}*)
        n! + 1 (*\kc{2}{$\in$}*) Nat (*\kc{2}{$\land$}*) 2 <= n! + 1              (*\lsp{by and-intro(222, 220)}*)
qed                                               (*\lsp{by 216-223}*)

; the divisors of N of at least 2
def bigdivisors(N) = {x (*\kc{2}{$\in$}*) Nat | 2 <= x (*\kc{2}{$\land$}*) x divides N}  "bigdivisors"  (*\lsp{defining}*)

; every natural number of at least 2 has a prime divisor: the least of its divisors of at least 2
show N (*\kc{2}{$\in$}*) Nat (*\kc{2}{$\land$}*) 2 <= N  (*\kc{2}{$\Rightarrow$}*)  (*\kc{1}{$\exists$}*) p (p (*\kc{2}{$\in$}*) Nat (*\kc{2}{$\land$}*) prime p (*\kc{2}{$\land$}*) p divides N)  "prime-divisor"  (*\lsp{claim}*)
proof
    assume N (*\kc{2}{$\in$}*) Nat (*\kc{2}{$\land$}*) 2 <= N                     (*\lsp{open block with assumption}*)
        N (*\kc{2}{$\in$}*) Nat                                  (*\lsp{by 232b}*)
        2 <= N                                    (*\lsp{by 232a}*)
        ; S = bigdivisors(N) is a set of natural numbers with the element N -- a subset of `Nat`
        ; for every object, not only the numbers: `c` of the sort `any` (`default real` would make it a number)
        any c
        let c  (*\lsp{open local scope with (possibly constrained) new constants}*)
            assume c (*\kc{2}{$\in$}*) bigdivisors(N)            (*\lsp{open block with assumption}*)
                c (*\kc{2}{$\in$}*) {x (*\kc{2}{$\in$}*) Nat | 2 <= x (*\kc{2}{$\land$}*) x divides N}  (*\lsp{by equal-elim(bigdivisors, 239)}*)
                c (*\kc{2}{$\in$}*) Nat  ; separation-in         (*\lsp{by separation-in(240)}*)
        bigdivisors(N) (*\kc{2}{$\subset$}*) Nat                     (*\lsp{by subset(238-241)}*)
        N divides N  ; divides-refl               (*\lsp{by divides-refl(233)}*)
        N (*\kc{2}{$\in$}*) Nat (*\kc{2}{$\land$}*) 2 <= N (*\kc{2}{$\land$}*) N divides N         (*\lsp{by and-intro(234, 243, 233)}*)
        N (*\kc{2}{$\in$}*) {x (*\kc{2}{$\in$}*) Nat | 2 <= x (*\kc{2}{$\land$}*) x divides N}  ; separation  (*\lsp{by separation(244)}*)
        N (*\kc{2}{$\in$}*) bigdivisors(N)                       (*\lsp{by equal-elim(bigdivisors, 245)}*)
        (*\kc{1}{$\exists$}*) $x ($x (*\kc{2}{$\in$}*) bigdivisors(N))               (*\lsp{by exists-intro(246)}*)
        (*\kc{1}{$\exists$}*) $m ($m (*\kc{2}{$\in$}*) bigdivisors(N) (*\kc{2}{$\land$}*) (*\kc{1}{$\forall$}*) $y (*\kc{2}{$\in$}*) bigdivisors(N) ($m <= $y))  ; well-ordering  (*\lsp{by well-ordering(247, 242)}*)
        pick m with m (*\kc{2}{$\in$}*) bigdivisors(N) (*\kc{2}{$\land$}*) (*\kc{1}{$\forall$}*) $y (*\kc{2}{$\in$}*) bigdivisors(N) (m <= $y)  (*\lsp{open local scope with new constant `m`, by 248}*)
            m (*\kc{2}{$\in$}*) {x (*\kc{2}{$\in$}*) Nat | 2 <= x (*\kc{2}{$\land$}*) x divides N}  (*\lsp{by equal-elim(bigdivisors, 249b)}*)
            m (*\kc{2}{$\in$}*) Nat (*\kc{2}{$\land$}*) 2 <= m (*\kc{2}{$\land$}*) m divides N  ; separation  (*\lsp{by separation(250)}*)
            m (*\kc{2}{$\in$}*) Nat                              (*\lsp{by 238-241(249b)}*)
            2 <= m                                (*\lsp{by and-elim(251)}*)
            m divides N                           (*\lsp{by and-elim(251)}*)
            0 < 2                                 (*\lsp{by calc}*)
            0 < m                                 (*\lsp{by chain-trans->=/>(255, 253)}*)
            m (*\kc{2}{$\neq$}*) 0                                (*\lsp{by gt-ne(256)}*)
            ; m is prime: a divisor d of m is 1, or at least 2 and then m
            let d (*\kc{2}{$\in$}*) Nat  (*\lsp{open local scope with (possibly constrained) new constants}*)
                assume d divides m                (*\lsp{open block with assumption}*)
                    d = 1 (*\kc{2}{$\lor$}*) (*\kc{1}{\textlnot}*)(d = 1)  ; excluded-middle  (*\lsp{by excluded-middle}*)
                    case d = 1                    (*\lsp{open block with assumption}*)
                        d = 1 (*\kc{2}{$\lor$}*) d = m            (*\lsp{by or-intro(262)}*)
                    case (*\kc{1}{\textlnot}*)(d = 1)                 (*\lsp{open block with assumption}*)
                        (*\kc{1}{$\exists$}*) $k ($k (*\kc{2}{$\in$}*) Nat (*\kc{2}{$\land$}*) m = d * $k)  (*\lsp{by divides(260)}*)
                        assume d = 0              (*\lsp{open block with assumption}*)
                            pick k with k (*\kc{2}{$\in$}*) Nat (*\kc{2}{$\land$}*) m = d * k  (*\lsp{open local scope with new constant `k`, by 265}*)
                                m = 0 * k         (*\lsp{by equal-elim(266, 267a)}*)
                                m = 0             (*\lsp{by calc(268)}*)
                                false             (*\lsp{by bottom-intro(257, 269)}*)
                            false                 (*\lsp{by 267-270}*)
                        d (*\kc{2}{$\neq$}*) 0                    (*\lsp{by 266-271}*)
                        2 <= d  ; nat-ge-two      (*\lsp{by nat-ge-two(let, 266-271, 264)}*)
                        d divides N  ; divides-trans  (*\lsp{by divides-trans(260, 254)}*)
                        d (*\kc{2}{$\in$}*) Nat (*\kc{2}{$\land$}*) 2 <= d (*\kc{2}{$\land$}*) d divides N  (*\lsp{by and-intro(273, 274, let)}*)
                        d (*\kc{2}{$\in$}*) {x (*\kc{2}{$\in$}*) Nat | 2 <= x (*\kc{2}{$\land$}*) x divides N}  (*\lsp{by separation(275)}*)
                        d (*\kc{2}{$\in$}*) bigdivisors(N)       (*\lsp{by equal-elim(bigdivisors, 276)}*)
                        m <= d                    (*\lsp{by forall-cond-elim(249a, 277)}*)
                        d <= m  ; divides-le      (*\lsp{by divides-le(260, let, 252, 257)}*)
                        d = m                     (*\lsp{by le-ge-antisym(279, 278)}*)
                        d = 1 (*\kc{2}{$\lor$}*) d = m            (*\lsp{by or-intro(280)}*)
                    d = 1 (*\kc{2}{$\lor$}*) d = m                (*\lsp{by case-elim(261, 262-263, 264-281)}*)
            (*\kc{1}{$\forall$}*) $d (*\kc{2}{$\in$}*) Nat ($d divides m  (*\kc{2}{$\Rightarrow$}*)  $d = 1 (*\kc{2}{$\lor$}*) $d = m)  (*\lsp{by 259-282}*)
            2 <= m (*\kc{2}{$\land$}*) (*\kc{1}{$\forall$}*) $d (*\kc{2}{$\in$}*) Nat ($d divides m  (*\kc{2}{$\Rightarrow$}*)  $d = 1 (*\kc{2}{$\lor$}*) $d = m)  (*\lsp{by and-intro(253, 259-282)}*)
            prime m                               (*\lsp{by prime(284)}*)
            m (*\kc{2}{$\in$}*) Nat (*\kc{2}{$\land$}*) prime m (*\kc{2}{$\land$}*) m divides N    (*\lsp{by and-intro(254, 252, 285)}*)
            (*\kc{1}{$\exists$}*) p (p (*\kc{2}{$\in$}*) Nat (*\kc{2}{$\land$}*) prime p (*\kc{2}{$\land$}*) p divides N)  (*\lsp{by exists-intro(286)}*)
qed                                               (*\lsp{by 232-287}*)

; a prime p <= n divides n!
show n (*\kc{2}{$\in$}*) Nat (*\kc{2}{$\land$}*) p (*\kc{2}{$\in$}*) Nat (*\kc{2}{$\land$}*) prime p (*\kc{2}{$\land$}*) p <= n  (*\kc{2}{$\Rightarrow$}*)  p divides n!  "factorial-divisors"  (*\lsp{claim}*)
proof
    assume n (*\kc{2}{$\in$}*) Nat (*\kc{2}{$\land$}*) p (*\kc{2}{$\in$}*) Nat (*\kc{2}{$\land$}*) prime p (*\kc{2}{$\land$}*) p <= n  (*\lsp{open block with assumption}*)
        2 <= p (*\kc{2}{$\land$}*) (*\kc{1}{$\forall$}*) d (*\kc{2}{$\in$}*) Nat (d divides p  (*\kc{2}{$\Rightarrow$}*)  d = 1 (*\kc{2}{$\lor$}*) d = p)  (*\lsp{by prime(293d)}*)
        2 <= p                                    (*\lsp{by and-elim(294)}*)
        1 <= 2                                    (*\lsp{by calc}*)
        1 <= p                                    (*\lsp{by chain-trans->=/>=(295, 296)}*)
        (*\kc{1}{$\forall$}*) k (*\kc{2}{$\in$}*) Nat (1 <= k (*\kc{2}{$\land$}*) k <= n  (*\kc{2}{$\Rightarrow$}*)  k divides n!)  ; factorial-divisors-all  (*\lsp{by forall-cond-elim(factorial-divisors-all, 293b)}*)
        1 <= p (*\kc{2}{$\land$}*) p <= n  (*\kc{2}{$\Rightarrow$}*)  p divides n!        (*\lsp{by forall-cond-elim(298, 293c)}*)
        p divides n!                              (*\lsp{by 299(297, 293a)}*)
qed                                               (*\lsp{by 293-300}*)

; a prime that divides n! does not divide n! + 1
show n (*\kc{2}{$\in$}*) Nat (*\kc{2}{$\land$}*) prime p (*\kc{2}{$\land$}*) p divides n!  (*\kc{2}{$\Rightarrow$}*)  (*\kc{1}{\textlnot}*)(p divides n! + 1)  "no-common-divisor"  (*\lsp{claim}*)
proof
    assume n (*\kc{2}{$\in$}*) Nat (*\kc{2}{$\land$}*) prime p (*\kc{2}{$\land$}*) p divides n!    (*\lsp{open block with assumption}*)
        2 <= p (*\kc{2}{$\land$}*) (*\kc{1}{$\forall$}*) d (*\kc{2}{$\in$}*) Nat (d divides p  (*\kc{2}{$\Rightarrow$}*)  d = 1 (*\kc{2}{$\lor$}*) d = p)  (*\lsp{by prime(306c)}*)
        2 <= p                                    (*\lsp{by and-elim(307)}*)
        n! (*\kc{2}{$\in$}*) Nat (*\kc{2}{$\land$}*) 1 <= n!  ; factorial-nat     (*\lsp{by forall-cond-elim(factorial-nat, 306b)}*)
        n! (*\kc{2}{$\in$}*) Nat                                 (*\lsp{by and-elim(309)}*)
        assume p divides n! + 1                   (*\lsp{open block with assumption}*)
            n! (*\kc{2}{$\in$}*) Nat (*\kc{2}{$\land$}*) 2 <= p (*\kc{2}{$\land$}*) p divides n! (*\kc{2}{$\land$}*) p divides n! + 1  (*\lsp{by and-intro(308, 306a, 311, 310)}*)
            false  ; no-divisor-of-successive     (*\lsp{by no-divisor-of-successive(312)}*)
        (*\kc{1}{\textlnot}*)(p divides n! + 1)                       (*\lsp{by 311-313}*)
qed                                               (*\lsp{by 306-314}*)

; the order is total
show (*\kc{1}{\textlnot}*)(a <= b)  (*\kc{2}{$\Rightarrow$}*)  b < a  "not-le"               (*\lsp{claim}*)
proof
    assume (*\kc{1}{\textlnot}*)(a <= b)                              (*\lsp{open block with assumption}*)
        b < a (*\kc{2}{$\lor$}*) b = a (*\kc{2}{$\lor$}*) b > a  ; trichotomy     (*\lsp{by trichotomy}*)
        case b < a                                (*\lsp{open block with assumption}*)
            b < a                                 (*\lsp{by 322}*)
        case b = a                                (*\lsp{open block with assumption}*)
            a <= a                                (*\lsp{by le-refl}*)
            a <= b                                (*\lsp{by chain-trans->=/=(le-refl, 324)}*)
            false                                 (*\lsp{by bottom-intro(320, 326)}*)
            b < a                                 (*\lsp{by bottom-elim(327)}*)
        case b > a                                (*\lsp{open block with assumption}*)
            a <= b                                (*\lsp{by lt-le(329)}*)
            false                                 (*\lsp{by bottom-intro(320, 330)}*)
            b < a                                 (*\lsp{by bottom-elim(331)}*)
        b < a                                     (*\lsp{by case-elim(321, 329-332, 322-323, 324-328)}*)
qed                                               (*\lsp{by 320-333}*)
\end{lstlisting}

\noindent The lemmas of Cantor's theorem (Section~\ref{sec:classics}),
\repofile{proofs/classics/cantor-lemmas.kurt}:

\playgroundlink{https://www.kurt-lang.org/\#file=proofs/classics/cantor-lemmas.kurt\&line=4}
\begin{lstlisting}[firstnumber=4, basicstyle=\ttfamily\scriptsize]
load set                                          (*\lsp{loaded}*)
var A, h, a    ; the set, the mapping and an element: the lemmas hold for all of them
set h          ; a mapping is a set (a fact gives no sort, doc/kurt-ref.md (*\kc{1}{$\text{\S}$}*)5.3)
set h(_)       ; and its values are sets (the value of a mapping has no sort of its own, todo 103)

; the diagonal set of a mapping h on A: the elements a of A with a (*\kc{2}{$\notin$}*) h(a) -- a `def`, conservative
def diag(A, h) = {x (*\kc{2}{$\in$}*) A | (*\kc{1}{\textlnot}*)(x (*\kc{2}{$\in$}*) h(x))}  "diag"  (*\lsp{defining}*)

; the diagonal set is a subset of A, an element of its power set
show diag(A, h) (*\kc{2}{$\in$}*) Pow(A)  "diag-in-pow"          (*\lsp{claim}*)
proof
    let c (*\kc{2}{$\in$}*) diag(A, h)  (*\lsp{open local scope with (possibly constrained) new constants}*)
        c (*\kc{2}{$\in$}*) {x (*\kc{2}{$\in$}*) A | (*\kc{1}{\textlnot}*)(x (*\kc{2}{$\in$}*) h(x))}              (*\lsp{by equal-elim(diag, let)}*)
        c (*\kc{2}{$\in$}*) A                                    (*\lsp{by separation-in(16)}*)
    diag(A, h) (*\kc{2}{$\subset$}*) A                               (*\lsp{by subset-cond(15-17)}*)
qed                                               (*\lsp{by power-set(18)}*)

; an element a of A is in the diagonal set exactly if it is not in h(a)
show a (*\kc{2}{$\in$}*) A  (*\kc{2}{$\Rightarrow$}*)  (a (*\kc{2}{$\in$}*) diag(A, h)  (*\kc{2}{$\Leftrightarrow$}*)  (*\kc{1}{\textlnot}*)(a (*\kc{2}{$\in$}*) h(a)))  "diag-member"  (*\lsp{claim}*)
proof
    assume a (*\kc{2}{$\in$}*) A                                 (*\lsp{open block with assumption}*)
        a (*\kc{2}{$\in$}*) {x (*\kc{2}{$\in$}*) A | (*\kc{1}{\textlnot}*)(x (*\kc{2}{$\in$}*) h(x))}  (*\kc{2}{$\Leftrightarrow$}*)  a (*\kc{2}{$\in$}*) A (*\kc{2}{$\land$}*) (*\kc{1}{\textlnot}*)(a (*\kc{2}{$\in$}*) h(a))  ; separation  (*\lsp{by separation}*)
        a (*\kc{2}{$\in$}*) diag(A, h)  (*\kc{2}{$\Leftrightarrow$}*)  a (*\kc{2}{$\in$}*) A (*\kc{2}{$\land$}*) (*\kc{1}{\textlnot}*)(a (*\kc{2}{$\in$}*) h(a))  (*\lsp{by equal-elim(diag, 25)}*)
        assume a (*\kc{2}{$\in$}*) diag(A, h)                    (*\lsp{open block with assumption}*)
            a (*\kc{2}{$\in$}*) A (*\kc{2}{$\land$}*) (*\kc{1}{\textlnot}*)(a (*\kc{2}{$\in$}*) h(a))                (*\lsp{by 26(27)}*)
            (*\kc{1}{\textlnot}*)(a (*\kc{2}{$\in$}*) h(a))                          (*\lsp{by and-elim(28)}*)
        assume (*\kc{1}{\textlnot}*)(a (*\kc{2}{$\in$}*) h(a))                       (*\lsp{open block with assumption}*)
            a (*\kc{2}{$\in$}*) diag(A, h)                       (*\lsp{by 26(24, 30)}*)
        a (*\kc{2}{$\in$}*) diag(A, h)  (*\kc{2}{$\Leftrightarrow$}*)  (*\kc{1}{\textlnot}*)(a (*\kc{2}{$\in$}*) h(a))         (*\lsp{by iff-intro(27-29, 30-31)}*)
qed                                               (*\lsp{by 24-32}*)
\end{lstlisting}

\noindent The lemmas of the three proofs about sequences (Section~\ref{sec:detail}) are
the beginning of the file \repofileas{proofs/analysis/sequence-lemmas.kurt}{sequence-lemmas.kurt} in \repodir{proofs/analysis/}. The facts marked \texttt{local} are
steps on the way, which the file does not export. The lemma \texttt{harmonic-block} rests on the
local lemma \texttt{harmonic-terms}, an induction on the number of terms:

\playgroundlink{https://www.kurt-lang.org/\#file=proofs/analysis/sequence-lemmas.kurt\&line=5}
\begin{lstlisting}[firstnumber=5, basicstyle=\ttfamily\scriptsize]
load sequences                                    (*\lsp{loaded}*)
calc on

var x, y, z, e, m

; there are natural numbers beyond any two numbers: one beyond the larger of the two (the cases
; are about `let a, b`, since a `case` doesn't close for a schema variable `$a`)
show (*\kc{1}{$\exists$}*) m (*\kc{2}{$\in$}*) Nat (m > $a (*\kc{2}{$\land$}*) m > $b)  "nat-beyond"  (*\lsp{claim}*)
proof
    let a, b  (*\lsp{open local scope with (possibly constrained) new constants}*)
        a < b (*\kc{2}{$\lor$}*) a = b (*\kc{2}{$\lor$}*) a > b  ; trichotomy     (*\lsp{by trichotomy}*)
        case a < b  ; b is the larger             (*\lsp{open block with assumption}*)
            (*\kc{1}{$\exists$}*) n (*\kc{2}{$\in$}*) Nat (n > b)  ; archimedes      (*\lsp{by archimedes}*)
            pick n (*\kc{2}{$\in$}*) Nat (*\kc{2}{$\land$}*) n > b                (*\lsp{open local scope with new constant `n`, by 17}*)
                n > a                             (*\lsp{by chain-trans->/>(18a, 16)}*)
                (*\kc{1}{$\exists$}*) m (*\kc{2}{$\in$}*) Nat (m > a (*\kc{2}{$\land$}*) m > b)       (*\lsp{by exists-cond-intro(19, 18a, 18b)}*)
        case a = b                                (*\lsp{open block with assumption}*)
            (*\kc{1}{$\exists$}*) n (*\kc{2}{$\in$}*) Nat (n > b)                    (*\lsp{by archimedes}*)
            pick n (*\kc{2}{$\in$}*) Nat (*\kc{2}{$\land$}*) n > b                (*\lsp{open local scope with new constant `n`, by 22}*)
                n > a                             (*\lsp{by chain-trans->/=(23a, 21)}*)
                (*\kc{1}{$\exists$}*) m (*\kc{2}{$\in$}*) Nat (m > a (*\kc{2}{$\land$}*) m > b)       (*\lsp{by exists-cond-intro(24, 23a, 23b)}*)
        case a > b  ; a is the larger             (*\lsp{open block with assumption}*)
            (*\kc{1}{$\exists$}*) n (*\kc{2}{$\in$}*) Nat (n > a)                    (*\lsp{by archimedes}*)
            pick n (*\kc{2}{$\in$}*) Nat (*\kc{2}{$\land$}*) n > a                (*\lsp{open local scope with new constant `n`, by 27}*)
                n > b                             (*\lsp{by chain-trans->/>(28a, 26)}*)
                (*\kc{1}{$\exists$}*) m (*\kc{2}{$\in$}*) Nat (m > a (*\kc{2}{$\land$}*) m > b)       (*\lsp{by exists-cond-intro(28a, 29, 28b)}*)
        (*\kc{1}{$\exists$}*) m (*\kc{2}{$\in$}*) Nat (m > a (*\kc{2}{$\land$}*) m > b)               (*\lsp{by case-elim(15, 16-20, 26-30, 21-25)}*)
    (*\kc{1}{$\exists$}*) m (*\kc{2}{$\in$}*) Nat (m > $a (*\kc{2}{$\land$}*) m > $b)                 (*\lsp{by 14-31}*)
qed                                               (*\lsp{by 32}*)

; a number close to y is below y plus the distance
show abs(x - y) < e  (*\kc{2}{$\Rightarrow$}*)  x < y + e  "abs-lt-bound"  (*\lsp{claim}*)
proof
    assume abs(x - y) < e                         (*\lsp{open block with assumption}*)
        abs(x - y) >= x - y  ; abs-ge-self        (*\lsp{by abs-ge-self}*)
        x - y < e                                 (*\lsp{by chain-trans->/>=(38, 39)}*)
        (x - y) + y < e + y                       (*\lsp{by gt-add(40)}*)
        x < y + e                                 (*\lsp{by chain-trans->/=(41, sub-add-cancel)}*)
qed                                               (*\lsp{by 38-42}*)

; two numbers close to the same z are close to each other
show abs(x - z) < e (*\kc{2}{$\land$}*) abs(y - z) < e  (*\kc{2}{$\Rightarrow$}*)  y - x < 2 * e  "close-to-same"  (*\lsp{claim}*)
proof
    assume abs(x - z) < e (*\kc{2}{$\land$}*) abs(y - z) < e       (*\lsp{open block with assumption}*)
        abs(y - z) >= y - z  ; abs-ge-self        (*\lsp{by abs-ge-self}*)
        y - z < e                                 (*\lsp{by chain-trans->/>=(48b, 49)}*)
        abs(x - z) = abs(z - x)  ; abs-sub-sym    (*\lsp{by abs-sub-sym}*)
                   >= z - x  ; abs-ge-self        (*\lsp{by chain-trans-=/>=(abs-ge-self, 51)}*)
        z - x < e                                 (*\lsp{by chain-trans->/>=(48a, 52)}*)
        (y - z) + (z - x) < e + e  ; lt-add-lt    (*\lsp{by gt-add-gt(50, 53)}*)
        y - x < 2 * e                             (*\lsp{by chain-trans-=/>(55a, double)}*)
qed                                               (*\lsp{by 48-55}*)

; if m is beyond 1/e, then 1/m is below e
show e > 0 (*\kc{2}{$\land$}*) m > 1 / e  (*\kc{2}{$\Rightarrow$}*)  abs(1 / m) < e  "recip-small"  (*\lsp{claim}*)
proof
    assume e > 0 (*\kc{2}{$\land$}*) m > 1 / e                     (*\lsp{open block with assumption}*)
        1 / e > 0  ; div-pos                      (*\lsp{by div-pos(61a, calc)}*)
        m > 0                                     (*\lsp{by chain-trans->/>(61b, 62)}*)
        1 / m > 0                                 (*\lsp{by div-pos(63, calc)}*)
        1 / m >= 0                                (*\lsp{by lt-le(64)}*)
        abs(1 / m) = 1 / m  ; abs-nonneg          (*\lsp{by abs-nonneg(65)}*)
        m * e > (1 / e) * e  ; gt-mul-pos         (*\lsp{by gt-mul-pos(61)}*)
        m * e > 1                                 (*\lsp{by equal-elim(div-mul-pos(61a), 67)}*)
        (m * e) / m > 1 / m  ; gt-div-pos         (*\lsp{by gt-div-pos(63, 68)}*)
        e > 1 / m                                 (*\lsp{by equal-elim(mul-div-pos(63), 69)}*)
        abs(1 / m) < e                            (*\lsp{by chain-trans->/=(70, 66)}*)
qed                                               (*\lsp{by 61-71}*)

; three small facts of the order, for the steps of the inductions below
show x < x + 1  local "lt-succ"                   (*\lsp{claim}*)
proof
    0 < 1                                         (*\lsp{by calc}*)
    0 + x < 1 + x  ; lt-add                       (*\lsp{by gt-add(77)}*)
qed                                               (*\lsp{by 78}*)

show x (*\kc{2}{$\in$}*) Nat  (*\kc{2}{$\Rightarrow$}*)  1 <= x + 1  local "succ-ge-one"  (*\lsp{claim}*)
proof
    assume x (*\kc{2}{$\in$}*) Nat                               (*\lsp{open block with assumption}*)
        0 <= x  ; nat-nonneg                      (*\lsp{by nat-nonneg(83)}*)
        0 + 1 <= x + 1  ; le-add                  (*\lsp{by ge-add(84)}*)
qed                                               (*\lsp{by 83-85}*)

show x > 0  (*\kc{2}{$\Rightarrow$}*)  x + y > y  local "add-pos"        (*\lsp{claim}*)
proof
    assume x > 0                                  (*\lsp{open block with assumption}*)
        x + y > 0 + y  ; gt-add                   (*\lsp{by gt-add(90)}*)
qed                                               (*\lsp{by 90-91}*)

; the smaller of two positive numbers has the larger reciprocal
show 0 < x (*\kc{2}{$\land$}*) x <= y  (*\kc{2}{$\Rightarrow$}*)  1 / y <= 1 / x  local "recip-le"  (*\lsp{claim}*)
proof
    assume 0 < x (*\kc{2}{$\land$}*) x <= y                        (*\lsp{open block with assumption}*)
        y > 0                                     (*\lsp{by chain-trans->=/>(97)}*)
        1 / y > 0  ; div-pos                      (*\lsp{by div-pos(98, calc)}*)
        x * (1 / y) <= y * (1 / y)  ; le-mul-pos  (*\lsp{by ge-mul-pos(99, 97b)}*)
        y * (1 / y) = 1                           (*\lsp{by div-mul-pos(98)}*)
        x * (1 / y) <= 1                          (*\lsp{by chain-trans-=/>=(100, 101)}*)
        (x * (1 / y)) / x <= 1 / x  ; le-div-pos  (*\lsp{by ge-div-pos(97a, 102)}*)
        (x * (1 / y)) / x = 1 / y                 (*\lsp{by mul-div-pos(97a)}*)
        1 / y <= 1 / x                            (*\lsp{by chain-trans->=/=(103, 104)}*)
qed                                               (*\lsp{by 97-105}*)

; the k terms 1/(m+1), ..., 1/(m+k) after the m-th partial sum, for k <= m: each is at least
; 1/(2m), so together at least k/(2m) (by induction on k)
show m (*\kc{2}{$\in$}*) Nat (*\kc{2}{$\land$}*) m > 0  (*\kc{2}{$\Rightarrow$}*)  (*\kc{1}{$\forall$}*) k (*\kc{2}{$\in$}*) Nat (k <= m  (*\kc{2}{$\Rightarrow$}*)  (sum i (1, m + k) (1 / i)) >= (sum i (1, m) (1 / i)) + k / (2 * m))  local "harmonic-terms"  (*\lsp{claim}*)
proof
    assume m (*\kc{2}{$\in$}*) Nat (*\kc{2}{$\land$}*) m > 0                      (*\lsp{open block with assumption}*)
        2 * m > 0                                 (*\lsp{by mul-pos(112a, calc)}*)
        ; no term: nothing is added
        assume 0 <= m                             (*\lsp{open block with assumption}*)
            0 / (2 * m) = 0                       (*\lsp{by zero-div-pos(113)}*)
            (sum i (1, m) (1 / i)) + 0 / (2 * m) = (sum i (1, m) (1 / i))  (*\lsp{by equal-elim(116, add-identity)}*)
                = (sum i (1, m + 0) (1 / i))      (*\lsp{by calc(117)}*)
            (sum i (1, m + 0) (1 / i)) >= (sum i (1, m) (1 / i)) + 0 / (2 * m)  (*\lsp{by chain-trans->=/=(le-refl, 118)}*)
        ; one term more: 1/(m+k+1) is at least 1/(2m)
        let k (*\kc{2}{$\in$}*) Nat  (*\lsp{open local scope with (possibly constrained) new constants}*)
            assume k <= m  (*\kc{2}{$\Rightarrow$}*)  (sum i (1, m + k) (1 / i)) >= (sum i (1, m) (1 / i)) + k / (2 * m)  (*\lsp{open block with assumption}*)
                assume k + 1 <= m                 (*\lsp{open block with assumption}*)
                    k < k + 1  ; lt-succ          (*\lsp{by lt-succ}*)
                    k < m                         (*\lsp{by chain-trans->=/>(124, 123)}*)
                    k <= m                        (*\lsp{by lt-le(125)}*)
                    (sum i (1, m + k) (1 / i)) >= (sum i (1, m) (1 / i)) + k / (2 * m)  (*\lsp{by 122(126)}*)
                    m + k (*\kc{2}{$\in$}*) Nat  ; nat-add       (*\lsp{by nat-add(let, 112b)}*)
                    1 <= (m + k) + 1  ; succ-ge-one  (*\lsp{by succ-ge-one(128)}*)
                    0 < (m + k) + 1               (*\lsp{by chain-trans->=/>(lt-succ, 129)}*)
                    m + (k + 1) <= m + m  ; le-add  (*\lsp{by ge-add(123)}*)
                    m + m = 2 * m  ; two-times    (*\lsp{by double}*)
                    (m + k) + 1 <= 2 * m          (*\lsp{by chain-trans-=/>=(131, 132)}*)
                    1 / (2 * m) <= 1 / ((m + k) + 1)  ; recip-le  (*\lsp{by recip-le(130, 133)}*)
                    (sum i (1, (m + k) + 1) (1 / i)) = 1 / ((m + k) + 1) + (sum i (1, m + k) (1 / i))  ; sum-last  (*\lsp{by sum-last(129)}*)
                    1 / ((m + k) + 1) + (sum i (1, m + k) (1 / i)) >= 1 / (2 * m) + (sum i (1, m + k) (1 / i))  ; ge-add  (*\lsp{by ge-add(134)}*)
                    (sum i (1, m + k) (1 / i)) + 1 / (2 * m) >= ((sum i (1, m) (1 / i)) + k / (2 * m)) + 1 / (2 * m)  ; ge-add  (*\lsp{by ge-add(127)}*)
                    k / (2 * m) + 1 / (2 * m) = (k + 1) / (2 * m)  ; div-add-pos  (*\lsp{by div-add-pos(113)}*)
                    (sum i (1, m + (k + 1)) (1 / i)) = 1 / ((m + k) + 1) + (sum i (1, m + k) (1 / i))  (*\lsp{by 135}*)
                        >= 1 / (2 * m) + (sum i (1, m + k) (1 / i))  (*\lsp{by chain-trans-=/>=(136, 139)}*)
                        >= ((sum i (1, m) (1 / i)) + k / (2 * m)) + 1 / (2 * m)  (*\lsp{by chain-trans->=/>=(140, 137)}*)
                        = (sum i (1, m) (1 / i)) + (k + 1) / (2 * m)  (*\lsp{by equal-elim(138, 141)}*)
        (*\kc{1}{$\forall$}*) k (*\kc{2}{$\in$}*) Nat (k <= m  (*\kc{2}{$\Rightarrow$}*)  (sum i (1, m + k) (1 / i)) >= (sum i (1, m) (1 / i)) + k / (2 * m))  ; induction  (*\lsp{by induction(121-142, 115-119)}*)
qed                                               (*\lsp{by 112-143}*)

; a number at least y + e is at least e beyond y
show x >= y + e  (*\kc{2}{$\Rightarrow$}*)  x - y >= e  local "sub-bound"  (*\lsp{claim}*)
proof
    assume x >= y + e                             (*\lsp{open block with assumption}*)
        x - y >= (y + e) - y  ; ge-sub            (*\lsp{by ge-sub(149)}*)
        (y + e) - y = e - (y - y)  ; add-sub      (*\lsp{by add-sub}*)
            = e - 0                               (*\lsp{by equal-elim(sub-inverse, 151)}*)
            = e                                   (*\lsp{by chain-trans-=/=(152, sub-identity)}*)
        x - y >= e                                (*\lsp{by chain-trans->=/=(150, 153)}*)
qed                                               (*\lsp{by 149-154}*)

; the m terms 1/(m+1), ..., 1/(2m) add at least 1/2: harmonic-terms with k = m
show m (*\kc{2}{$\in$}*) Nat (*\kc{2}{$\land$}*) m > 0  (*\kc{2}{$\Rightarrow$}*)  (sum i (1, 2 * m) (1 / i)) - (sum i (1, m) (1 / i)) >= 1 / 2  "harmonic-block"  (*\lsp{claim}*)
proof
    assume m (*\kc{2}{$\in$}*) Nat (*\kc{2}{$\land$}*) m > 0                      (*\lsp{open block with assumption}*)
        (*\kc{1}{$\forall$}*) k (*\kc{2}{$\in$}*) Nat (k <= m  (*\kc{2}{$\Rightarrow$}*)  (sum i (1, m + k) (1 / i)) >= (sum i (1, m) (1 / i)) + k / (2 * m))  ; harmonic-terms  (*\lsp{by harmonic-terms(160)}*)
        m (*\kc{2}{$\in$}*) Nat                                  (*\lsp{by 160b}*)
        m <= m                                    (*\lsp{by le-refl}*)
        m <= m  (*\kc{2}{$\Rightarrow$}*)  (sum i (1, m + m) (1 / i)) >= (sum i (1, m) (1 / i)) + m / (2 * m)  (*\lsp{by forall-cond-elim(161, 162)}*)
        (sum i (1, m + m) (1 / i)) >= (sum i (1, m) (1 / i)) + m / (2 * m)  (*\lsp{by 164(163)}*)
        2 * m > 0                                 (*\lsp{by mul-pos(160a, calc)}*)
        m / (2 * m) = ((1 / 2) * (2 * m)) / (2 * m)  (*\lsp{by add-identity}*)
            = 1 / 2  ; mul-div-pos                (*\lsp{by equal-elim(mul-div-pos(166), 167)}*)
        m + m = 2 * m  ; two-times                (*\lsp{by double}*)
        (sum i (1, 2 * m) (1 / i)) = (sum i (1, m + m) (1 / i))  (*\lsp{by equal-elim(169, add-identity)}*)
            >= (sum i (1, m) (1 / i)) + m / (2 * m)  (*\lsp{by chain-trans-=/>=(165, 170)}*)
            = (sum i (1, m) (1 / i)) + 1 / 2      (*\lsp{by equal-elim(168, 171)}*)
        (sum i (1, 2 * m) (1 / i)) - (sum i (1, m) (1 / i)) >= 1 / 2  ; sub-bound  (*\lsp{by sub-bound(172)}*)
qed                                               (*\lsp{by 160-173}*)
\end{lstlisting}

\noindent Like every file in \repodir{proofs}, these files are part of the test suite. Each of
their lines is checked by the search and again by the kernel, so the proofs of the main text rest
on nothing but the axioms of the standard theories that they load.

\end{document}